\documentclass[aps,pra,reprint,10pt,nobalancelastpage,floatfix]{revtex4-2}
\usepackage[pass]{geometry}
\usepackage{bm,mathrsfs}
\usepackage{microtype}
\usepackage{amsmath,amssymb,amsthm,mathtools,graphicx,booktabs,array,longtable,float,placeins,hyperref}
\hypersetup{bookmarksnumbered=true,colorlinks=true,citecolor=blue,linkcolor=blue,urlcolor=blue,
 pdftitle={Near-optimality and exact optimality of thermal encoding over bosonic thermal-loss channels},
 pdfauthor={Quntao Zhuang}}
\makeatletter
\newcommand{\supplementstyle}{%
 \setcounter{secnumdepth}{3}%
 \def\section{\@startsection{section}{1}{\z@}%
  {-3.5ex plus -1ex minus -0.2ex}{2.3ex plus 0.2ex}%
  {\normalfont\Large\bfseries}}%
 \def\subsection{\@startsection{subsection}{2}{\z@}%
  {-3.25ex plus -1ex minus -0.2ex}{1.5ex plus 0.2ex}%
  {\normalfont\large\bfseries}}%
 \def\subsubsection{\@startsection{subsubsection}{3}{\z@}%
  {-3.25ex plus -1ex minus -0.2ex}{1.5ex plus 0.2ex}%
  {\normalfont\normalsize\bfseries}}%
 \def\paragraph{\@startsection{paragraph}{4}{\z@}%
  {3.25ex plus 1ex minus 0.2ex}{-1em}%
  {\normalfont\normalsize\bfseries}}%
 \def\@hangfrom@section##1##2##3{\@hangfrom{##1##2}##3}%
 \def\@hangfroms@section##1##2{##1##2}%
 \let\@hangfrom@subsection\@hangfrom@section
 \let\@hangfroms@subsection\@hangfroms@section
 \let\@hangfrom@subsubsection\@hangfrom@section
 \let\@hangfroms@subsubsection\@hangfroms@section
 \def\@sectioncntformat##1{\csname the##1\endcsname\quad}%
 \let\@subsectioncntformat\@sectioncntformat
 \let\@subsubsectioncntformat\@sectioncntformat
 \def\thesubsection{\thesection.\arabic{subsection}}%
 \def\thesubsubsection{\thesubsection.\arabic{subsubsection}}%
 \def\p@subsection{}\def\p@subsubsection{}%
 \setlength{\parskip}{2pt}%
 \setlength{\emergencystretch}{0pt}}
\makeatother
\newcommand{\Tr}{\operatorname{Tr}}
\newcommand{\diag}{\operatorname{diag}}
\newcommand{\id}{\operatorname{id}}

\newtheorem{theorem}{Theorem}
\newtheorem{proposition}{Proposition}
\newtheorem{lemma}{Lemma}
\newtheorem{corollary}{Corollary}

\begin{document}
\title{Near-optimality and exact optimality of thermal encoding\texorpdfstring{\\}{ }over bosonic thermal-loss channels}
\author{Quntao Zhuang}
\email{qzhuang@usc.edu}
\affiliation{Ming Hsieh Department of Electrical and Computer Engineering,
University of Southern California, Los Angeles, CA 90089, USA}
\affiliation{Department of Physics and Astronomy, University of Southern California, Los Angeles, CA 90089, USA}
\begin{abstract}
Thermal encoding is nearly optimal for quantum and private communication
over low-noise optical links. For a bosonic thermal-loss channel with
transmissivity $1/2<\eta<1$ and bath occupation $0<\nu\le1$, we prove
that the gap between thermal coherent information and either capacity
is less than
$\nu g((1-\eta)^2/(2\eta-1))$, where $g(x)$ is the entropy in bits
of a thermal state with mean photon number $x$.
The bound holds at every photon budget $E$, including the unconstrained
limit. At fixed $E>0$, thermal encoding thus captures the leading
$\nu\log_2(1/\nu)$ loss in both capacities as $\nu\to0^+$.
We also give a sufficient condition for thermal encoding to attain
quantum capacity. For finite $E>0$ and $\nu>0$, set $d=(1-\eta)/\eta$,
$\varphi=(1+\sqrt5)/2$ and $H_\varphi=1+[\varphi+(1+\varphi)\nu]d$.
If \mbox{$d(2H_\varphi-1+H_\varphi^2/E)\le(\sqrt{1+\nu}+\sqrt{\nu E/(1+E)})^{-2}$},
thermal products maximize coherent information at every block length,
uniquely when the inequality is strict. Here private capacity strictly
exceeds quantum capacity. Our degradable Gaussian extensions also tighten
previous upper bounds at selected points near the antidegradability
threshold. For sufficiently small $\nu>0$, we determine the optimal
Gaussian rate at every energy. For each fixed
$\eta\in(\eta_\varphi,4/5]$ with $\eta_\varphi\simeq0.703009$,
thermal products attain quantum capacity at all sufficiently high
finite energies, yet at $E=\nu$ one non-Gaussian mode outperforms
every Gaussian block on the same link. For $0<E\le\nu$, time sharing
a thermal state with vacuum still attains the leading rate per photon.
\end{abstract}
\maketitle
\raggedbottom
\setlength{\emergencystretch}{1.5em}

\section{Introduction}\label{sec:introduction}
How closely can independent thermal inputs approach the quantum
and private capacities of an optical link at a given photon budget? At a mean energy
of $E$ photons per use, the Lloyd--Shor--Devetak theorem expresses
quantum capacity $Q_E$ as regularized coherent
information~\cite{Lloyd,Shor,Devetak,WQ}. Private capacity $P_E$
measures the rate of secure classical communication~\cite{Devetak}.
For degradable channels $Q_E=P_E$~\cite{WQ}.

A bosonic thermal-loss channel models a link of transmissivity
$\eta$ coupled to a bath of mean occupation $\nu$. For pure loss
and $1/2<\eta<1$, thermal products attain both capacities at
every energy~\cite{WQ,WPG}. At angular frequency $\omega$ and
temperature $T$, the Bose--Einstein distribution gives
$\nu=[e^{\hbar\omega/(k_{\rm B}T)}-1]^{-1}$.
At room temperature ($300\,\mathrm{K}$) and the telecom wavelength
$1550\,\mathrm{nm}$, this is just $3.65\times10^{-14}$ photons per mode.
We therefore study weak thermal noise at fixed signal energy.

Sharma et al.~\cite[Theorem~26]{SWAT} bounded the gap between
$Q_E$ and the positive part of thermal coherent information
by $1/\ln 2$ at every energy. Without an energy constraint,
Rosati et al.~\cite[after Eq.~(33)]{RMG} reported a gap of
$2g(\nu)$ for their extension, where $g(\nu)$ is the entropy
in bits of a thermal state with mean energy $\nu$ in units of
$\hbar\omega$. Their twisted decomposition gives
a tighter bound~\cite{RMG,NAJ}. Mele et al.\ derived the
first-order loss correction as $\eta\to1^-$ at fixed
$\nu>0$~\cite[Theorem~4]{Mele} and later determined the
unconstrained quantum capacity in a low-noise
region~\cite[Theorem~1]{MeleVthree}.

We show that thermal coherent information lies within
$O_\eta(\nu)$ of both capacities uniformly over all photon
budgets, including infinite energy (Theorem~\ref{thm:mainlownoise}).
For every fixed $E>0$, thermal encoding therefore captures
the leading $\nu\log_2(1/\nu)$ loss in both rates. The coefficient
of this loss tends to one as $E\to\infty$ (Corollary~\ref{cor:mainlownoise}).

When does thermal encoding attain quantum capacity exactly?
At fixed finite $E,\nu>0$, it does so precisely when
$\eta\ge\eta_Q(E,\nu)$ (Proposition~\ref{prop:boundaries}).
Theorem~\ref{thm:exact} gives an explicit sufficient condition.
Let $\varphi=(1+\sqrt5)/2$ and
$\eta_\varphi=(1+\sqrt{1+8\varphi})/(3+\sqrt{1+8\varphi})
\simeq0.703009$. For each $\eta>\eta_\varphi$ and
$E_0>E_\varphi(\eta)$ [Eq.~\eqref{eq:limiting-energies}],
a single positive noise cutoff guarantees exact thermal
optimality at all finite $E\ge E_0$. In this region private
capacity strictly exceeds quantum capacity for $\nu>0$.
Theorem~\ref{thm:exact} improves on Pirandola's concurrent
result~\cite{Pirandola26} by replacing the factor $2$ in his
sufficient condition with the golden ratio $\varphi$, certifying
exact thermal optimality at lower transmissivities.

Our Gaussian extensions also tighten the optimized bounds
of Mele et al.~\cite{Mele}. At $\nu=0.01$ the certified reductions
round to $49.7\%$ at $(\eta,E)=(0.51,0.01)$ and $33.0\%$ at
$(0.5053,\infty)$ [Fig.~\ref{fig:mainbounds}(b,c)].
We evaluate the finite-energy benchmark from their proof and
the unconstrained one from their stated formula.

The optimal input can change as the budget falls.
Noh, Pirandola and Jiang~\cite{NPJ} improved thermal rates by
redistributing energy. Mele et al.~\cite{Mele} and
Ahmed et al.~\cite{Ahmed} obtained non-Gaussian lower bounds.
We determine the optimal Gaussian rate at every energy for
sufficiently small noise (Proposition~\ref{prop:envelope}).
For $\eta_\varphi<\eta\le4/5$, thermal products attain $Q_E$
at high energy, yet at $E=\nu$ one non-Gaussian mode outperforms
every Gaussian block on the same link (Theorem~\ref{thm:contrast}).
For $0<E\le\nu$, time sharing a thermal state with vacuum
still attains the leading rate per photon
(Corollary~\ref{cor:weak-energy}).

\section{Preliminaries}\label{sec:preliminaries}
The operator $\hat a_X$ annihilates a photon in mode $X$.
We measure $S(\hat\rho)=-\operatorname{Tr}[\hat\rho\log_2\hat\rho]$
in bits, $Q_E$ in qubits per use and $P_E$ in bits per use.

A Stinespring isometry $\hat W_\Phi:A\to BZ$ defines a completely
positive, trace-preserving (CPTP) channel
$\Phi(\hat\rho)=\allowbreak\operatorname{Tr}_Z[\hat W_\Phi\hat\rho\hat W_\Phi^\dagger]$
and its complement
$\Phi^c(\hat\rho)=\allowbreak\operatorname{Tr}_B[\hat W_\Phi\hat\rho\hat W_\Phi^\dagger]$.
The coherent information is~\cite{WQ,SWAT}
\begin{equation}
 I_c(\hat\rho,\Phi)=S(\Phi(\hat\rho))-S(\Phi^c(\hat\rho)).
 \label{eq:maincoherentinformation}
\end{equation}
The environment $Z$ includes the bath purifier.
Degradability means $\Phi^c=\mathcal D\circ\Phi$ and antidegradability
means $\Phi=\mathcal A\circ\Phi^c$, for CPTP maps $\mathcal D$ and
$\mathcal A$, respectively.

In $Q_E=\lim_{n\to\infty}\max_{\hat\rho}I_c(\hat\rho,\Phi^{\otimes n})/n$,
the block input satisfies
$\operatorname{Tr}[\hat\rho_{A^n}\sum_{j=1}^{n}
\hat a_{A_j}^\dagger\hat a_{A_j}]\le nE$.
For $P_E$, each codeword obeys the same bound and secrecy is required
against $Z^n$~\cite{WQ}. Write $Q=\sup_{E\ge0}Q_E$ and $P=\sup_{E\ge0}P_E$.

Write $\hat\tau_E$ for a thermal state of mean photon number $E$.
The channel $\Phi_{\eta,\nu}$ mixes the input with $\hat\tau_\nu$
on a beam splitter of transmissivity $\eta$.
The entropy of $\hat\tau_E$ is $g(E)=(1+E)\log_2(1+E)-E\log_2E$ with $g(0)=0$.
We write $I_{\rm th}(E)=I_c(\hat\tau_E,\Phi_{\eta,\nu})$ and
$[x]_+=\max\{x,0\}$.

\begingroup
\flushbottom

\begin{samepage}
\section{Low-noise capacity}\label{sec:low-noise}
\subsection{Uniform gap to thermal encoding}\label{sec:mainlow}
Our first result bounds the gain over a single thermal input
for arbitrary block codes.

\begin{theorem}[Uniform gap to thermal encoding]
\label{thm:mainlownoise}
For $1/2<\eta<1$, $0<\nu\le1$ and every $E\in[0,\infty]$,
\begin{equation}
 0\le Q_E-I_{\rm th}(E)\le P_E-I_{\rm th}(E)<\nu\,g\!\left(\frac{(1-\eta)^2}{2\eta-1}\right).
 \label{eq:mainuniformgap}
\end{equation}
Here $E=\infty$ denotes the unconstrained case, with
$Q_\infty=Q$, $P_\infty=P$ and
$I_{\rm th}(\infty)=\log_2[\eta/(1-\eta)]-g(\nu)$~\cite{HW}.
\end{theorem}
\par\end{samepage}

The same bound holds for $P_E-Q_E$ and for both gaps to
$[I_{\rm th}(E)]_+$, even when $E$ varies with $\nu$.
The noise restriction matters (Appendix~\ref{app:range-scope}).

For finite $E$ and $\eta>1/2$, write the pure-loss capacity as
$Q_0(E)=g(\eta E)-g((1-\eta)E)$~\cite{WQ,WPG} and set
$\alpha_{\eta,E}=(1-\eta)(1+E)/[1+(1-\eta)E]$.
By continuity, $Q_0(\infty)=\log_2[\eta/(1-\eta)]$ and
$\alpha_{\eta,\infty}=1$.

\begin{corollary}[Low-noise capacity asymptotics]
\label{cor:mainlownoise}
Fix $1/2<\eta<1$ and $E\in(0,\infty]$. As $\nu\to0^+$,
each capacity $C_E\in\{Q_E,P_E\}$ satisfies
\begin{equation}
 C_E=Q_0(E)-\alpha_{\eta,E}\nu\log_2(1/\nu)+O_{\eta,E}(\nu).
 \label{eq:mainlownoise}
\end{equation}
\end{corollary}

\pagebreak[3]
The leading noise penalty comes from one environmental
mode whose occupation grows from zero as
$\alpha_{\eta,E}\nu+O_{\eta,E}(\nu^2)$ at finite $E>0$.
Its entropy accounts for the logarithm in
Eq.~\eqref{eq:mainlownoise} (Appendix~\ref{app:thermal-expansion}).
At fixed energy, even optimal coding can recover at most an
$O_{\eta,E}(1/\log(1/\nu))$ fraction of this penalty.

\begin{figure}[t]
 \centering
 \includegraphics[width=\columnwidth]{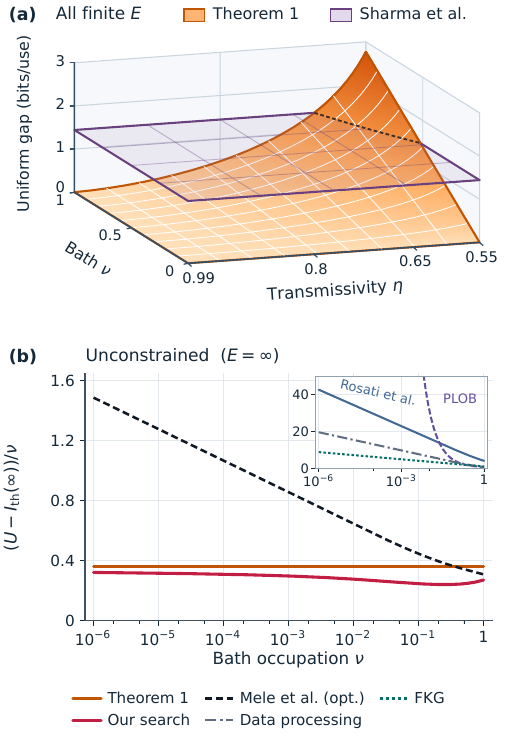}
 \caption{Gap to thermal encoding. (a) Uniform bounds on
 $Q_E-[I_{\rm th}(E)]_+$ at finite $E$. The plane $1/\ln 2$ of Sharma
 et al.~\cite[Theorem~26]{SWAT} meets the surface of
 Theorem~\ref{thm:mainlownoise} along the dashed curve.
 (b) Unconstrained gaps divided by $\nu$ at $\eta=0.8$.
 Orange gives $g(1/15)$. We numerically optimize the bound of
 Mele et al.~\cite[Eq.~(S177)]{Mele} (black) and our extension
 (red). Appendix~\ref{app:small-noise-comparisons} derives the scaling
 of the black curve. The inset shows Rosati et
 al.~\cite{RMG}, data processing~\cite{RMG,NAJ}, FKG~\cite{FKG}
 and PLOB~\cite{PLOB}. Panel (b) compares upper bounds. The
 quantum gap itself vanishes for $\nu\le0.09958$ by
 Refs.~\cite{MeleVthree,Pirandola26} and through $\nu=0.12916$
 by Appendix~\ref{ex:thresholds}.}
 \label{fig:mainlownoise}
\end{figure}

Theorem~\ref{thm:mainlownoise} improves on the constant of
Sharma et al.\ throughout the non-antidegradable region for
$0<\nu\le1$ [Fig.~\ref{fig:mainlownoise}(a),
Appendix~\ref{app:figone-benchmarks}]. For the optimized
extension bound of Mele et al.~\cite{Mele}, we derive at fixed
$\eta$ that $\tfrac{U_{\rm M}(\infty)-I_{\rm th}(\infty)}{\nu}
=\bigl(\tfrac{1-\eta}{\eta}\bigr)^2\log_2\tfrac1\nu+O_\eta(1)$.
Thus it grows logarithmically on the scale of
Fig.~\ref{fig:mainlownoise}(b), with coefficient $1/16$ at
$\eta=0.8$. Figure~\ref{fig:low-noise-numerics} adds the finite-energy comparison.

\subsection{Capacity per photon for weak signals}\label{sec:weak}
The fixed-energy expansion need not be accurate when $E$
falls below $\nu$. The following estimate controls the error
even as the budget tends to zero.

\begin{samepage}
\begin{corollary}[Capacity across signal energies]\label{cor:weak-energy}
Fix $1/2<\eta<1$ and write $k=2\eta-1$. As $\nu\to0^+$,
uniformly over $0<E<\infty$, both $C_E\in\{Q_E,P_E\}$ satisfy
\begin{equation}
 \begin{aligned}
 Q_0(E)-C_E
 &=\alpha_{\eta,E}\nu\log_2\!\left(1+\frac{E}{\nu(1+E)}\right)\\
 &\quad+kE\log_2(1+\nu/E)+O_\eta(\min\{E,\nu\}).
 \end{aligned}
 \label{eq:weak-all}
\end{equation}
In particular, uniformly for $0<E\le\nu$,
\begin{equation}
 \frac{C_E}{E}=(2\eta-1)\log_2(1/\nu)+O_\eta(1).
 \label{eq:weak-photon}
\end{equation}
\end{corollary}
\end{samepage}

For pure loss the rate per photon grows as $k\log_2(1/E)$ near
vacuum. With a weak thermal bath the leading term depends
on $\nu$ once $E\le\nu$. For example, if $E=\nu^a$ with $a>1$,
then $C_E/Q_0(E)\to1/a$. The same expansion for both
capacities gives $P_E-Q_E=O_\eta(\min\{E,\nu\})$ uniformly
in $E$. Thus at very low energies the private advantage is
at most a constant number of bits per photon.

To achieve Eq.~\eqref{eq:weak-photon}, send a thermal state of
energy $\nu$ on a fraction $E/\nu$ of the uses and vacuum
elsewhere. The rate per photon is $I_{\rm th}(\nu)/\nu$.
For the converse, the explicit amplifier extension has two
initially empty modes, one on each side of the dilation,
whose occupations grow at the same rate.
Their singular entropy derivatives cancel, leaving a finite
slope at vacuum that matches the leading term
(Appendix~\ref{app:weak-energy}).

\section{Exact thermal optimality}\label{sec:optimality}
\subsection{Quantum capacity at finite energy}\label{sec:exact}
For finite positive energy, the gap in Theorem~\ref{thm:mainlownoise}
can vanish identically for quantum communication.
Write $d=(1-\eta)/\eta$, $\varphi=(1+\sqrt5)/2$ and
$H_r=1+[r+(1+r)\nu]d$.

\begin{samepage}
\begin{theorem}[Exact thermal optimality]\label{thm:exact}
Let $1/2<\eta<1$, $\nu>0$ and $0<E<\infty$. If
\begin{equation}
 d\left(2H_\varphi-1+\frac{H_\varphi^2}{E}\right)
 \le \left(\sqrt{1+\nu}+\sqrt{\frac{\nu E}{1+E}}\right)^{-2},
 \label{eq:exacttest}
\end{equation}
then $Q_E=I_{\rm th}(E)$. The thermal product
$\hat\tau_E^{\otimes n}$ maximizes coherent information for every
$n$, uniquely if the inequality is strict.
\end{theorem}
\end{samepage}

Replacing $\varphi$ by $2$ recovers the thermal-loss criterion
in Ref.~\cite[Eq.~(3)]{Pirandola26}. For $r=\varphi$ or $2$, define
\begin{equation}
 E_r(\eta)=\frac{d(1+rd)^2}{1-d-2rd^2}
 \quad\text{when }d+2rd^2<1.
 \label{eq:limiting-energies}
\end{equation}
For any $E_0>E_r(\eta)$ a single positive noise cutoff suffices
for every $E\ge E_0$ (Appendix~\ref{ex:thresholds}).
As $\nu\to0^+$, the sufficient transmissivity at $E=1$
falls from $0.80606$ to $0.79403$. At infinite energy the limits
are $0.71922$ and $0.70301$. Figure~\ref{fig:threshold} illustrates
the gain. Failure of either test leaves optimality undecided.

\begin{figure}[H]
 \centering
 \includegraphics[width=.98\columnwidth]{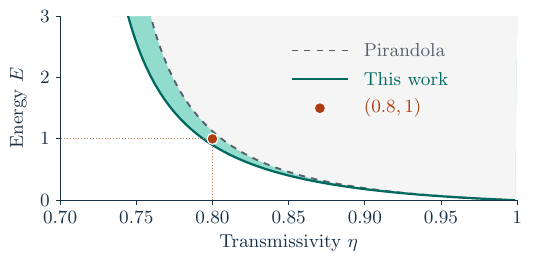}
 \caption{Strictly above each curve, the corresponding test
 certifies thermal optimality for sufficiently small $\nu>0$.
 At $\eta=0.8$, Theorem~\ref{thm:exact} lowers Pirandola's
 sufficient energy threshold~\cite{Pirandola26} from $1.125$ to
 about $0.90035$, placing $(0.8,1)$ in the teal band. For
 $0<\nu\le0.00146888$, Theorem~\ref{thm:contrast} gives
 $Q_1=I_{\rm th}(1)$, yet at $E=\nu$ one non-Gaussian mode
 outperforms every Gaussian block on the same link.}
 \label{fig:threshold}
\end{figure}

The converse compares the receiver and environment outputs
with their respective thermal references. Following
Refs.~\cite{Bhalerao26,MeleVthree,Pirandola26}, we reduce
the comparison to a quadratic inequality. Keeping a quantum
observable at the receiver allows us to bound its square root
by complex interpolation along a Gaussian random walk.
The constant $\varphi$ is sharp for this step
(Appendix~\ref{app:exact}).

\subsection{Strict private advantage}\label{sec:privacy}
When $Q_E=I_{\rm th}(E)$ at finite $E>0$ and $\nu>0$,
a private sender can strictly outperform the quantum rate.
Modulate the displacement of $\hat\tau_x$ by a circular Gaussian
of variance $E-x$. The average input is $\hat\tau_E$, so
for sufficiently small $0<x<E$,
\begin{equation}
 P_E\ge I_{\rm th}(E)-I_{\rm th}(x)>Q_E .
 \label{eq:private-main}
\end{equation}
The first inequality uses the ensemble of Sharma et al.~\cite[Eq.~(8.9)]{SWAT}. The second follows because a nearly
empty environmental mode contributes a negative term of order
$x\log_2(1/x)$ to $I_{\rm th}(x)$. For $\eta>\eta_\varphi$ and fixed
$E>E_\varphi(\eta)$, taking $p=1-\eta$ and $x=(p\nu)^{\eta/p}/p$ gives
\begin{equation}
 \liminf_{\nu\to0^+}\frac{P_E-Q_E}{(p\nu)^{\eta/p}}
 \ge\frac1{\ln2}.
 \label{eq:methods-private}
\end{equation}
Theorem~\ref{thm:mainlownoise} gives an $O_\eta(\nu)$ upper bound.
The exact order remains open (\hyperref[methods:private]{Methods}).

\section{Gaussian and non-Gaussian inputs}\label{sec:inputs}
\subsection{Optimal Gaussian inputs at every energy}\label{sec:gauss}
Let $G_E$ be the supremum of coherent information per use over
jointly Gaussian inputs at all block lengths with total energy at
most $nE$. This includes arbitrary squeezing, entanglement and
unequal allocations. We can optimize over this entire class
with a single noise cutoff at each fixed transmissivity.

\raggedbottom
\setlength{\abovedisplayskip}{4pt}
\setlength{\belowdisplayskip}{4pt}
\setlength{\abovedisplayshortskip}{3pt}
\setlength{\belowdisplayshortskip}{3pt}

\begin{proposition}[Gaussian optimum]\label{prop:envelope}
Fix $1/2<\eta<1$. For all sufficiently small $\nu>0$,
$I_{\rm th}(e)/e$ has a unique maximizer $e_\nu>0$ and,
simultaneously for all finite $E\ge0$,
\begin{equation}
 G_E=\begin{cases}
 (E/e_\nu)I_{\rm th}(e_\nu),&0\le E<e_\nu,\\
 I_{\rm th}(E),& E\ge e_\nu .
 \end{cases}
 \label{eq:mr-gauss}
\end{equation}
Here $e_\nu=x_*\nu+O_\eta(\nu^2\ln(1/\nu))$, where $x_*$ is
the unique positive solution of
\begin{equation}
 (1-\eta)\ln\!\left(1+\frac{\eta x_*}{1-\eta}\right)
 =(2\eta-1)x_* .
 \label{eq:active-energy}
\end{equation}
\end{proposition}

Below $e_\nu$, time sharing a thermal state with vacuum achieves
the optimum. Above it, a thermal product uses the full budget on
every mode. The converse proves optimality of this allocation
from Ref.~\cite{NPJ} even with arbitrary Gaussian correlations.
Away from vacuum a tangent to the thermal rate bounds every
Gaussian block. Near vacuum its large slope makes allocating
energy to thermal modes more efficient than squeezing
(Appendix~\ref{app:envelope}).

This transition also shows that Theorem~\ref{thm:mainlownoise}
has the sharp order uniformly in energy. At any fixed $0<y<x_*$
and $E=y\nu$, thermal time sharing alone gives
\begin{equation}
 Q_{y\nu}-I_{\rm th}(y\nu)=\Theta_{\eta,y}(\nu)
 \label{eq:sharp-main}
\end{equation}
even though $I_{\rm th}(y\nu)>0$ for small $\nu$
[Appendix~\ref{app:weak-energy}, Eq.~\eqref{eq:methods-sharp}].

\subsection{Non-Gaussian advantage at low energy}\label{sec:contrast}
Is a Gaussian input optimal whenever $G_E>0$?
Let $Q_E^{(1)}$ be the maximum coherent information over
one-mode inputs of energy at most~$E$.

\begin{theorem}[Energy-dependent separation]\label{thm:contrast}
Fix $1/2<\eta\le4/5$ with $d+2\varphi d^2<1$ and
$E_0>E_\varphi(\eta)$. For sufficiently small $\nu>0$,
\begin{equation}
 \begin{aligned}
 Q_E&=G_E=I_{\rm th}(E) &&(E_0\le E<\infty),\\
 Q_\nu^{(1)}&>G_\nu=I_{\rm th}(\nu)>0 .
 \end{aligned}
 \label{eq:contrast}
\end{equation}
The improving input has the photon-number probabilities of
$\hat\tau_\nu$. At $\eta=4/5$ and $E_0=1$, the conclusions hold
for every $0<\nu\le0.00146888$.
\end{theorem}

The lower endpoint $\eta_\varphi\simeq0.703009$ comes from
the high-energy test in Theorem~\ref{thm:exact}. At $\eta=0.8$,
$E_\varphi\simeq0.90035$ and $E_2=1.125$, so one photon lies
between the two thresholds in Fig.~\ref{fig:threshold}.
The low-energy advantage extends to smaller $\eta$.

The two environmental normal modes have equal occupation at
$E=\nu$. An input coherence between photon numbers separated by
an even integer $j$ can shift their occupations by $(j/2,-j/2)$,
connecting states of equal thermal weight. At the receiver the
same coherence connects levels of very different thermal weights.
For large enough $j$, the environment's relative entropy increases
more than the receiver's, reversing the comparison. The gain is
very small. Its significance is that the best Gaussian rate is
positive and still strictly suboptimal.

\subsection{Gaps and thresholds in transmissivity}\label{sec:boundary}
As transmissivity increases, thermal coherent information
grows at least as fast as either optimized rate.

\begin{samepage}
\begin{proposition}[Monotonicity of the gaps]\label{prop:boundaries}
For fixed finite $E,\nu>0$, both $G_E-I_{\rm th}(E)$ and
$Q_E-I_{\rm th}(E)$ are continuous and nonincreasing in
$\eta\in(1/2,1)$. Consequently, there are thresholds
$1/2<\eta_{\rm g}\le\eta_Q<1$ such that
\begin{equation}
 \begin{aligned}
 G_E=I_{\rm th}(E)&\ \Longleftrightarrow\ \eta\ge\eta_{\rm g},\\
 Q_E=I_{\rm th}(E)&\ \Longleftrightarrow\ \eta\ge\eta_Q .
 \end{aligned}
 \label{eq:mr-thresholds}
\end{equation}
\end{proposition}
\end{samepage}
\begin{figure}[H]
 \centering
 \includegraphics[width=\columnwidth]{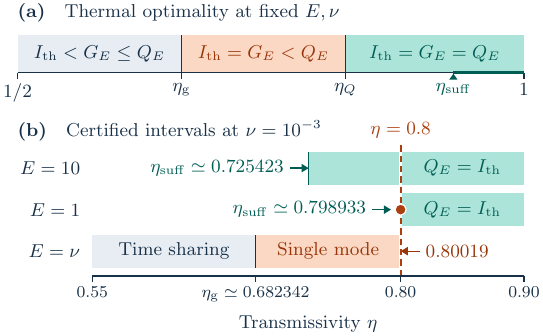}
 \caption{Thermal optimality and non-Gaussian advantage.
 (a) The middle interval in Proposition~\ref{prop:boundaries}
 may be empty. The smallest $\eta$ satisfying
 Eq.~\eqref{eq:exacttest} is $\eta_{\rm suff}\ge\eta_Q$.
 (b) Green certifies thermal optimality. At $E=\nu$, non-Gaussian inputs
 certify $Q_\nu>G_\nu$ by time sharing with vacuum below
 $\eta_{\rm g}$ and by a single mode from $\eta_{\rm g}$
 through $0.80019$. The dashed line connects
 the dot in Fig.~\ref{fig:threshold} to the low-energy case of
 Theorem~\ref{thm:contrast}. Unshaded regions remain undecided
 by these tests.}
 \label{fig:optimality-intervals}
\end{figure}

Displacements can exhaust the budget without changing
coherent information or Gaussianity. Take an input $\hat\rho$
of total energy $nE$. Let $D_B,D_Z$ denote the relative
entropies in bits of its two outputs with respect to those
of $\hat\tau_E^{\otimes n}$. The thermal cross-entropy
identity~\cite[Eq.~(B3)]{Pirandola26} gives
\begin{equation}
 I_c(\hat\rho,\Phi_{\eta,\nu}^{\otimes n})-n I_{\rm th}(E)
 =D_Z-D_B .
 \label{eq:main-order}
\end{equation}
By data processing, increasing $\eta$ can only increase
$D_B$ at the receiver and decrease $D_Z$ at the environment.
The ordering survives optimization at every block length and
regularization (Appendix~\ref{ct:support}).

At $E=\nu$ and $0<\nu\le10^{-3}$ we identify $\eta_{\rm g}$
exactly as the unique solution of
$I_{\rm th}(\nu)=\nu I_{\rm th}'(\nu)$, differentiating in
signal energy at fixed bath occupation. The thermal tangent
then passes through vacuum. For
$0.55\le\eta<\eta_{\rm g}$, we perturb the active thermal mode
in the optimal Gaussian allocation. For
$\eta_{\rm g}\le\eta\le0.8+0.19\nu$ we perturb $\hat\tau_\nu$
directly. Both constructions exceed the Gaussian optimum
[Fig.~\ref{fig:optimality-intervals}(b), Appendix~\ref{app:contrast}].
The exact value of $\eta_Q$ remains open.

\begin{figure*}[t]
 \centering
 \includegraphics[width=\textwidth]{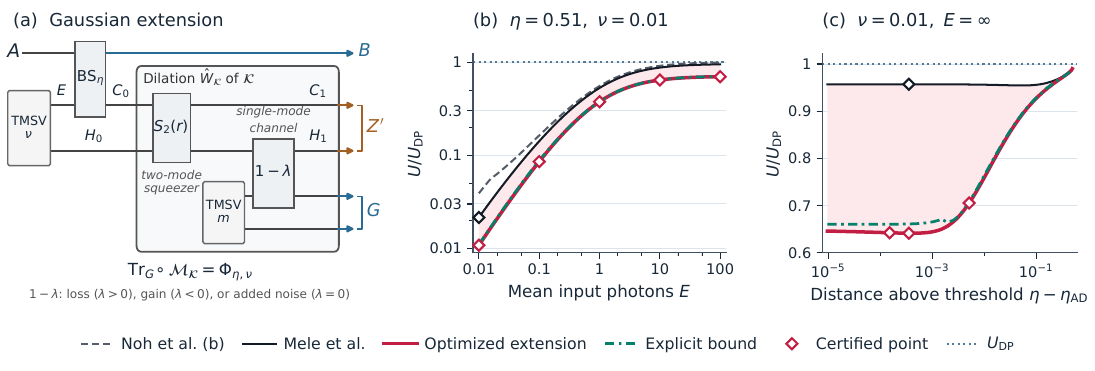}
 \caption{\small (a) After squeezing $C_0H_0$, one mode passes through a channel of transmissivity or gain
 $1-\lambda$ with thermal ancilla $m$. The outputs are $BG$ (receiver, blue)
 and $C_1H_1$ (complement). At $\lambda=0$ the noisy channel is a limit.
 (b,c) Bounds at $\nu=0.01$. Black curves show
 our numerical evaluations of the finite-energy bound that follows directly
 from the proof of Mele et al.~\cite[Eqs.~(S185)--(S190)]{Mele} in (b)
 and their unconstrained bound~\cite[Eq.~(S177)]{Mele} in (c).
 Gray dashes in (b) show the bound of Noh et al.~\cite[Theorem~12]{NAJ}.
 Red shows our local optimization. Shading marks the reduction from black to red. Green shows
 $U_{\rm explicit}$ [Eq.~\eqref{eq:mainexplicitdominance}]. Diamonds mark certified
 witnesses (red) and certified infima (black).}
 \label{fig:mainbounds}
\end{figure*}

\section{Gaussian extension bounds}\label{sec:mainconverse}
Outside the region of exact thermal capacity, Gaussian extensions
serve two purposes. Explicit choices control
the gap to thermal encoding at every energy. Optimizing the
extension at the available budget gives tighter upper bounds
near the antidegradability threshold, where the thermal rate
can be negative.

\subsection{Degradable extensions}\label{sec:degradable}
For $\eta>\eta_{\rm AD}:=(2\nu+1)/(2\nu+2)$, data processing
gives $Q_E\le Q\le U_{\rm DP}(\eta,\nu)$~\cite{NAJ}, with
\begin{equation}
 U_{\rm DP}(\eta,\nu):=\log_2\frac{(1+\nu)\eta-\nu}{(1+\nu)(1-\eta)}.
 \label{eq:maindp}
\end{equation}
For $\eta\le\eta_{\rm AD}$ the channel is antidegradable~\cite{LKAW} and $Q_E=P_E=0$.
Figure~\ref{fig:mainbounds} normalizes by $U_{\rm DP}\sim
4(1+\nu)(\eta-\eta_{\rm AD})/\ln 2$ to resolve the bounds as
they vanish at threshold.

\begin{samepage}
Let $\Phi^c:A\to Z$ be the two-mode complement of thermal loss.
Apply a Gaussian channel $\mathcal K:Z\to Z'$ and give its entire
Stinespring environment $G$ to the receiver $B$
[Fig.~\ref{fig:mainbounds}(a)]. The resulting extension
$\mathcal M_{\mathcal K}:A\to BG$ recovers $\Phi$ by discarding $G$.
Let $\mathfrak G_{\rm ad}$ consist of finite-mode Gaussian postprocessors for which
$\mathcal K\circ\Phi^c$ is antidegradable and phase covariant.
\par\end{samepage}

\begin{samepage}
\begin{proposition}[Degradable-extension framework {\cite{WQ,SWAT,FKG,Mele}}]
\label{prop:mainunifiedconverse}
For $\mathcal K\in\mathfrak G_{\rm ad}$ the extension is degradable, with
$P_E(\mathcal M_{\mathcal K})=Q_E(\mathcal M_{\mathcal K})
=I_c(\hat\tau_E,\mathcal M_{\mathcal K})$ for every $E\ge0$.
Let $\hat\psi_E$ purify $\hat\tau_E$ on $RA$ and set
$\hat\omega_E=(\mathrm{id}_R\otimes(\mathcal K\circ\Phi^c))(\hat\psi_E)$. Then
\begin{equation}
 Q_E\le P_E\le U_{\rm G}(E):=\inf_{\mathcal K\in\mathfrak G_{\rm ad}}
 S(R|Z')_{\hat\omega_E}.
 \label{eq:mainconversecompact}
\end{equation}
\end{proposition}
\end{samepage}
By purity, $S(R|Z')=S(RZ')-S(Z')=S(BG)-S(Z')$.
The receiver can discard $G$, while the eavesdropper sees only
$Z'$. Thus any private code for $\Phi$ works on the extension
(Appendix~\ref{app:unifiedgaussian}).

The choice of $G$ determines the gap to the thermal rate.
For a fixed extension this gap equals
$S(G|B)+S(G|Z')$ and is largest at infinite energy.
At the opposite extreme, the slope of the amplifier bound at
vacuum controls the rate per photon. These two limits underlie
Theorem~\ref{thm:mainlownoise} and Corollary~\ref{cor:weak-energy},
respectively (Appendices~\ref{app:thermal-gap} and~\ref{app:weak-energy}).

\subsection{Minimum ancillary noise}\label{sec:choose-extension}
The postprocessor jointly squeezes the reflected mode $C_0$
and bath purifier $H_0$. It attenuates or amplifies the second
output and adds noise with quadrature variance $n$. In the real phase-covariant
representation (\hyperref[methods:gaussian]{Methods}), its signal and noise matrices are
\begin{equation}
 \begin{gathered}
 K_{r,\lambda}=\begin{pmatrix}1&0\\0&-\sqrt{1-\lambda}\end{pmatrix}
 \begin{pmatrix}\cosh r&-\sinh r\\-\sinh r&\cosh r\end{pmatrix},
 \\
 N=n e_2e_2^{\mathsf T},\quad
 \lambda\le1,\ n\ge|\lambda|.
 \end{gathered}
 \label{eq:mainunifiedprimitive}
\end{equation}
Here $e_2=(0,1)^{\mathsf T}$ and $r\in\mathbb R$.
The minus sign represents a phase flip.
For $\lambda>0$ the transmissivity is $1-\lambda$, while
$\lambda<0$ gives gain $1-\lambda$. At $\lambda=0$ the
channel adds noise if $n>0$.
A thermal ancillary mode of mean occupation $m$ gives
$n=|\lambda|(2m+1)$ for $\lambda\ne0$, with its purifier retained.
This includes the vacuum construction of Ref.~\cite{Mele}.
Amplification can reduce the signed signal
$\ell=(1-\eta)[1+\lambda\sinh^2r]$ below $1-\eta$,
including $\ell\le0$, beyond attenuation-only cascades
(Appendix~\ref{app:cascade-optimality}).

The physical minimum $|\lambda|$ need not suffice for
degradability. Once degradability holds, extra noise amounts to
further processing the complementary output. Data processing
then makes $S(R|Z')$ nondecreasing in $n$, eliminating one
optimization variable.
\begin{samepage}
\begin{theorem}[Unified family and minimum-noise optimality]
\label{thm:mainunifiedbound}
Let $\nu>0$ and $\eta_{\rm AD}<\eta<1$. For each
$r\in\mathbb R,\lambda\le1$, let
$n_*(r,\lambda)$ be the least $n\ge|\lambda|$ satisfying
Eq.~\eqref{eq:mainunifiedbroadcast}. It is finite. Writing
$F_{r,\lambda,n}(E)=I_c(\hat\tau_E,\mathcal M_{r,\lambda,n})$, for $E\ge0$,
\begin{equation}
 \begin{gathered}
 Q_E\le P_E\le U_{\rm G}(E)\le U_{\rm LA}(E),\\
 U_{\rm LA}(E):=\inf_{r\in\mathbb R,\,\lambda\le1}
 F_{r,\lambda,n_*(r,\lambda)}(E).
 \end{gathered}
 \label{eq:mainunifiedfamilybound}
\end{equation}
At fixed $(r,\lambda)$, the feasible noises are exactly $n\ge n_*$ and
$F_{r,\lambda,n}(E)$ is nondecreasing in $n$. Thus $n=n_*$ minimizes the
bound for every $E$, also in the infinite-energy limit. If $n_*>|\lambda|$,
all four matrices in Eq.~\eqref{eq:mainunifiedbroadcast} have rank one
at the minimum. A quartic equation with feasibility tests determines
$n_*$. The result holds for every sign of $\ell$.
\end{theorem}
\end{samepage}
Appendix~\ref{app:saturation-reduction} gives the proof.
The amplifier and symmetric shear in Corollary~\ref{cor:mainexplicitbounds}
suffice for Theorem~\ref{thm:mainlownoise}.

\subsection{Certified comparisons}\label{sec:comparisons}
In Fig.~\ref{fig:mainbounds}(b,c) we optimize $(r,\lambda)$ locally
at each point of the red curves. Each feasible choice gives a
valid upper bound. Certifying a reduction also requires a lower
bound on the infimum of the reference family.

At $\nu=0.01$ we certify reductions of $49.7\%$ at
$(\eta,E)=(0.51,0.01)$ and $33.0\%$ at $(0.5053,\infty)$,
rounded to the nearest tenth of a percentage point.
Appendix~\ref{app:melepointwise} bounds the infimum over the
full admissible squeezing range of Mele et al.
At the first point the reduction from the optimized
data-processing bound~\cite{NAJ} exceeds $72.29\%$
(Appendix~\ref{app:endpoint-proof}).

\begingroup
\widowpenalty=10000
These improvements leave the zero-capacity boundary unchanged.
Even joint degradable extensions of \mbox{arbitrarily} many uses cannot
extend it beyond $\eta_{\rm AD}$ (Lemma~\ref{lem:methodszeroboundary},
Appendix~\ref{app:zeroboundary}).
\par\endgroup

\endgroup

\section{Conclusion}\label{sec:conclusion}
\begin{samepage}
For $1/2<\eta<1$, thermal coherent information lies within
$O_\eta(\nu)$ of the quantum and private capacities at every energy.
At fixed $E>0$, it captures the leading $\nu\log_2(1/\nu)$ loss in both.
Our finite-energy criterion guarantees that thermal products
attain quantum capacity while private capacity is strictly larger.
At lower energy on the same link, one non-Gaussian mode can
outperform every Gaussian block. The exact optimality boundary
and the scaling of the private advantage remain open.
\par\end{samepage}

\smallskip
\pdfbookmark[2]{Concurrent work}{main.concurrent}
\paragraph*{Concurrent work.}
Pirandola~\cite[Theorem~1]{Pirandola26} proved that thermal products
attain quantum capacity at every block length under an explicit
finite-energy condition. His thermal-loss criterion is
Eq.~\eqref{eq:exacttest} with $2$ in place of $\varphi$.
By strengthening the comparison at the receiver, we obtain
$\varphi=(1+\sqrt{5})/2$ in Theorem~\ref{thm:exact}, which
enlarges the sufficient region for exact thermal optimality
(Fig.~\ref{fig:threshold}). The uniform gap in Theorem~\ref{thm:mainlownoise}
also covers private capacity and applies outside both regions.

\begin{acknowledgments}\label{sec:acknowledgments}
Under the author's direction, OpenAI's ChatGPT (GPT-6 Astra) and
Anthropic's Claude (Opus 5.5) were used to generate and develop candidate
mathematical derivations and proofs and to improve the manuscript's
presentation. The author takes full responsibility for the accuracy
and scientific content of the work.
Q.Z. acknowledges support from NSF (OMA-2326746, 2350153, CCF-2240641), AFOSR MURI FA9550-24-1-0349, ONR MURI N000142612102 and DOE ARPA-E DE-AR0002067.
\end{acknowledgments}
\par\label{main:lastpage}
\FloatBarrier
\typeout{MAIN_TEXT_PAGES=\getpagerefnumber{main:lastpage}}
\onecolumngrid
\newgeometry{margin=0.85in,twocolumn=false}
\makeatletter
\set@column@hsize\@ne
\set@colht
\makeatother
\supplementstyle
\setcounter{section}{0}
\setcounter{subsection}{0}
\renewcommand{\thesection}{\arabic{section}}
\renewcommand{\thesubsection}{\arabic{subsection}}
\renewcommand{\theHsection}{methods.\arabic{section}}
\renewcommand{\theHsubsection}{methods.\arabic{subsection}}
\raggedbottom
\setcounter{equation}{0}
\renewcommand{\theequation}{M\arabic{equation}}
\renewcommand{\theHequation}{methods.\arabic{equation}}
\setcounter{figure}{0}
\renewcommand{\thefigure}{M\arabic{figure}}
\renewcommand{\theHfigure}{methods.\arabic{figure}}
\section*{Methods}
\label{sec:methods}
\subsection{Gaussian conventions and the receiver extension}\label{methods:gaussian}
We use the quadratures $\hat q_j=\hat a_{X_j}+\hat a_{X_j}^\dagger$,
$\hat p_j=(\hat a_{X_j}-\hat a_{X_j}^\dagger)/i$, and
$\hat{\mathbf R}=(\hat q_1,\ldots,\hat q_m,\hat p_1,\ldots,\hat p_m)^{\mathsf T}$,
so $[\hat R_j,\hat R_k]=2i(\Omega_m)_{jk}$ with
$\Omega_m=\left(\begin{smallmatrix}0&I_m\\-I_m&0\end{smallmatrix}\right)$.
A Gaussian state is specified by its mean
$\bar{\mathbf R}=\langle\hat{\mathbf R}\rangle$ and covariance
$\Gamma_{jk}=\langle\{\Delta\hat R_j,\Delta\hat R_k\}\rangle/2$,
where $\Delta\hat{\mathbf R}=\hat{\mathbf R}-\bar{\mathbf R}$.
Then $\Gamma+i\Omega_m\succeq0$ and vacuum has $\Gamma=I_{2m}$.
A centered Gaussian channel acts as
$\bar{\mathbf R}\mapsto X\bar{\mathbf R}$ and
$\Gamma\mapsto X\Gamma X^{\mathsf T}+Y$, with real signal matrix $X$
and symmetric noise matrix $Y$. Complete positivity requires~\cite{HW,SWAT}
\begin{equation}
 Y+i(\Omega_{\rm out}-X\Omega_{\rm in}X^{\mathsf T})\succeq0.
 \label{eq:maingaussianchannel}
\end{equation}
For $\Phi_{\eta,\nu}$, $X=\sqrt\eta I_2$ and
$Y=(1-\eta)(2\nu+1)I_2$. The thermal state $\hat\tau_E$ has
$\Gamma=(2E+1)I_2$ and zero mean.

\paragraph{Physical modes.}
To realize Fig.~\ref{fig:mainbounds}(a), prepare a pure two-mode squeezed
vacuum on bath mode $E$ and purifier $H_0$, each of mean photon number
$\nu$. The beam splitter acts as
\[
 \begin{aligned}
 \hat a_B&=\sqrt\eta\,\hat a_A+\sqrt{1-\eta}\,\hat a_E,\\
 \hat a_{C_0}&=-\sqrt{1-\eta}\,\hat a_A+\sqrt\eta\,\hat a_E.
 \end{aligned}
\]
The environment $Z=C_0H_0$ consists of the unused splitter output
$C_0$ and the bath purifier $H_0$, which bypasses the splitter.
Under the input phase rotation $\hat a_A\mapsto e^{-i\phi}\hat a_A$,
covariance is implemented by
$\hat a_{C_0}\mapsto e^{-i\phi}\hat a_{C_0}$ and
$\hat a_{H_0}\mapsto e^{i\phi}\hat a_{H_0}$.
The bath purification is invariant under the corresponding opposite
rotations of $E,H_0$. Thus the entries of
$\hat{\mathbf z}=(\hat a_{C_0},\hat a_{H_0}^\dagger)^{\mathsf T}$
rotate with the same phase, while
$[\hat z_i,\hat z_j^\dagger]=S_{ij}$ with $S=\operatorname{diag}(1,-1)$.
The minus sign records $[\hat a_{H_0}^\dagger,\hat a_{H_0}]=-1$.

In our real, phase-covariant family, the Gaussian postprocessor has
$q$-quadrature signal and noise blocks $K,N$. It maps the blocks
$x_0,Y_0$ of $Z$ to $x=Kx_0$ and $Y=KY_0K^{\mathsf T}+N$ of
$Z'=C_1H_1$ [Eq.~\eqref{eq:methods-initial-matrices}]. Phase symmetry
fixes the $p$ blocks. The receiver keeps $BG$, including any ancillary purifier.

In this representation, Proposition~\ref{prop:mainunifiedconverse} requires
\begin{align}
 N\pm(S-KSK^{\mathsf T})&\succeq0,\label{eq:mainunifiedcp}\\
 V\pm S&\succeq0,\nonumber\\
 2Y-V\pm(S-2xx^{\mathsf T})&\succeq0,
 \label{eq:mainunifiedbroadcast}
\end{align}
for some real symmetric $V$, with both signs imposed.
Equation~\eqref{eq:mainunifiedcp} is the complete-positivity condition
\eqref{eq:maingaussianchannel} reduced by phase symmetry. The remaining
inequalities ensure that the processed complement admits a symmetric
broadcast channel with two identical marginals~\cite{LKAW}. This is
equivalent to degradability of the receiver extension.

\begin{corollary}[Explicit parameter choices]
\label{cor:mainexplicitbounds}
Under the hypotheses of Theorem~\ref{thm:mainunifiedbound}, the following
choices define degradable extensions.
\begin{equation}
 \begin{aligned}
 (r,\lambda,n)_{\rm A}&=(r_0,-d_0,d_0),\\
 (r,\lambda,n)_{\rm sym}&=(r_{\rm s},0,n_{\rm s}),\\
 (r,\lambda,n)_{\rm ref}&=(r_{\rm ref},1-\gamma^2,n_\theta(\gamma)),
 \end{aligned}
 \label{eq:mainexplicitchoices}
\end{equation}
where
\[
 \begin{aligned}
 \tanh r_0&=\sqrt{\frac{\nu}{\eta(\nu+1)}},\qquad
 \tanh r_{\rm s}=\sqrt\eta,\\
 n_{\rm s}&=(1-\eta)[B_{\rm s}-(2\nu+1)],\\
 r_{\rm ref}&=\operatorname{arsinh}
 \sqrt{\frac{\nu}{(1-\eta)(\nu+1)}}.
 \end{aligned}
\]
Equations~\eqref{eq:mainexplicitamp} and~\eqref{eq:mainsymparameters}
give $d_0$ and $B_{\rm s}$. Appendix~\ref{app:reflected-explicit}
specifies the finite set of admissible pairs
$(\gamma,n_\theta(\gamma))$ for $\theta\in\{1,15/16,7/8\}$.
Denote the respective bounds by $F_{\rm A}(E)$, $U_{\rm sym}(E)$ and
$U_{\rm ref}(E)$, taking the finite minimum for the last row. Then
\begin{equation}
 \begin{gathered}
 Q_E\le P_E\le U_{\rm G}(E)\le U_{\rm LA}(E)\le U_{\rm explicit}(E),\\
 U_{\rm explicit}(E):=\min\{F_{\rm A}(E),U_{\rm sym}(E),U_{\rm ref}(E)\}.
 \end{gathered}
 \label{eq:mainexplicitdominance}
\end{equation}
\end{corollary}
\subsection{Evaluating a Gaussian extension}
\label{methods:finite-evaluation}
Proposition~\ref{prop:mainunifiedconverse} reduces the upper bound to
$S(R|Z')$. This lets us evaluate every channel in
Eq.~\eqref{eq:mainunifiedprimitive} using matrices of order at most three,
even when the receiver retains an ancillary purification. For fixed
$(\eta,\nu)$, the two environmental modes $C_0H_0$ give
\begin{equation}
 x_0=\binom{-\sqrt{1-\eta}}{0},\qquad
 Y_0=\begin{pmatrix}
 \eta(2\nu+1)&2\sqrt{\eta\nu(\nu+1)}\\
 2\sqrt{\eta\nu(\nu+1)}&2\nu+1
 \end{pmatrix},\qquad
 x=Kx_0,\quad Y=KY_0K^{\mathsf T}+N.
 \label{eq:methods-initial-matrices}
\end{equation}
Put $t=2E+1$, $z_E=\sqrt{t^2-1}$, and
\begin{equation}
 Q_{Z'}=txx^{\mathsf T}+Y,\quad S_{Z'}=\operatorname{diag}(1,-1),\qquad
 Q_{RZ'}=\begin{pmatrix}t&z_Ex^{\mathsf T}\\z_Ex&Q_{Z'}\end{pmatrix},\quad
 S_{RZ'}=\operatorname{diag}(-1,1,-1).
 \label{eq:methods-finite-covariances}
\end{equation}
Here $Q_{Z'}$ and $Q_{RZ'}$ are the $q$-quadrature covariance blocks.
There are no $q$--$p$ correlations, and the corresponding $p$ blocks
are $S_{Z'}Q_{Z'}S_{Z'}$ and $S_{RZ'}Q_{RZ'}S_{RZ'}$, respectively.
Write $h(v)=g((v-1)/2)$. For a positive covariance block $Q$ and
its sign matrix $S$, define
$\mathsf H(Q,S)=\sum_jh(|\zeta_j|)$, where $\zeta_j$ are the real
eigenvalues of $Q^{1/2}SQ^{1/2}$. Their absolute values are the
symplectic eigenvalues. Then
\begin{equation}
 F_{r,\lambda,n}(E)=\mathsf H(Q_{RZ'},S_{RZ'})-\mathsf H(Q_{Z'},S_{Z'}).
 \label{eq:methods-finite-objective}
\end{equation}
Purity of the joint output identifies the first term with the receiver entropy.

\paragraph{Explicit choices.}
\label{methods:explicit-parameters}
For $\nu>0$ and $\eta_{\rm AD}<\eta<1$, the first two rows of
Eq.~\eqref{eq:mainexplicitchoices} give the amplifier and shear used
in Theorem~\ref{thm:mainlownoise}. Appendix~\ref{app:explicit-proofs} proves
Corollary~\ref{cor:mainexplicitbounds}. For the amplifier, set
$\tau=\eta-(1-\eta)\nu$ and use
\begin{equation}
 u_0=\frac{2(1-\eta)^2\nu(\nu+1)\tau}{\eta(2\tau-1)},\qquad
 d_0=\frac{u_0+\sqrt{1+u_0^2}-1}{2},\qquad
 F_{\rm A}(E)=F_{r_0,-d_0,d_0}(E).
 \label{eq:mainexplicitamp}
\end{equation}
For the shear, put $\delta=(\sqrt{\nu+1}-\sqrt\nu)^2$ and
$\kappa_{\rm s}=(1-\sqrt{2\eta-1})^2/(4\eta)$. Then
\begin{equation}
 B_{\rm s}=\frac{\delta^2+1-\kappa_{\rm s}}
 {\delta+\sqrt{(1-\kappa_{\rm s})(\delta^2-\kappa_{\rm s})}},\quad
 \mu_{\rm s}=\sqrt{1+\kappa_{\rm s}(B_{\rm s}^2-1)},\qquad
 U_{\rm sym}(E)=F_{r_{\rm s},0,n_{\rm s}}(E).
 \label{eq:mainsymparameters}
\end{equation}
For the third row Appendix~\ref{app:reflected-explicit} gives at most five
gain and noise pairs. The green curve in Fig.~\ref{fig:mainbounds} takes
the minimum over the three rows at each energy.

\paragraph{Numerical optimization.}
To obtain the red upper bounds, we impose the minimum feasible noise
of Theorem~\ref{thm:mainunifiedbound} at each $(r,\lambda)$ and search
locally over these two parameters. We repeat the search at each channel
and energy. For $E=\infty$ we evaluate the limit for each fixed extension
before optimizing (Appendices~\ref{app:extension} and~\ref{app:explicit-proofs}).
We denote the smallest feasible value found at each point by
$U_{\rm ours}$. It bounds the capacities from above even if the
search misses the global minimum.

\subsection{Comparisons with earlier bounds}
\label{methods:mele-comparison}
For the extension of Mele et al.\ we use the equation numbers
of version 2~\cite{Mele}. With the ancillary mode in vacuum, set $\lambda=\lambda(r)$ by their balance condition
[Eq.~\eqref{eq:melebalanceroot}]. Write $F_{\rm M}(E;r)$ for
the resulting thermal coherent information. Their proof of thermal
optimality for the extension~\cite[Eqs.~(S185)--(S190)]{Mele} gives the finite-energy
bound directly. With $r_\nu=2\operatorname{arsinh}\sqrt\nu$, we compare
\begin{equation}
 U_{\rm M}^{\rm exp}(E)=F_{\rm M}(E;r_\nu),
 \qquad
 U_{\rm M}(E)=\inf_{r\in\mathcal A_{\eta,\nu}}F_{\rm M}(E;r).
 \label{eq:methods-mele-choices}
\end{equation}
When their explicit squeezing~\cite[Eq.~(S193)]{Mele} is admissible,
$Q_E\le P_E\le U_{\rm M}(E)\le U_{\rm M}^{\rm exp}(E)$.
We evaluate $U_{\rm M}$ by scanning $\tanh r$ over the admissible
range and refining the candidate minima. Appendix~\ref{app:melesummary}
gives the domain and entropy formulas. At $E=\infty$, $U_{\rm M}$
is their unconstrained bound~\cite[Eq.~(S177)]{Mele}.

\begin{figure}[H]
 \centering
 \includegraphics[width=.98\textwidth]{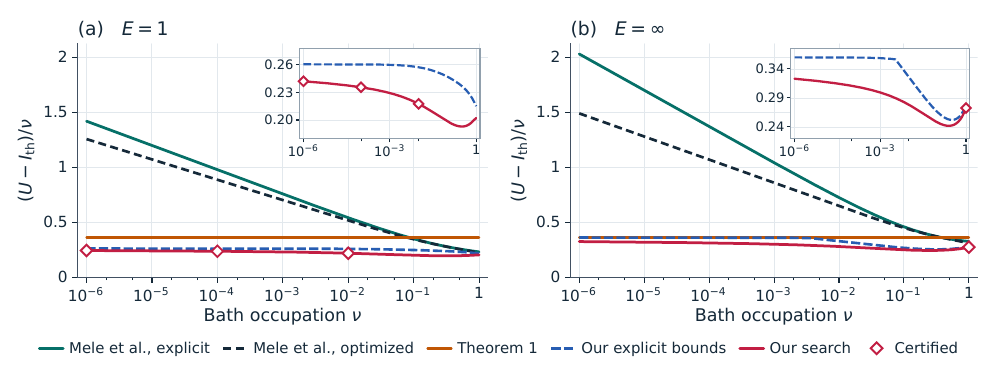}
 \caption{Gap bounds divided by $\nu$ for $E=1$ and $E=\infty$
 at $\eta=0.8$. Teal and black show the explicit and numerically
 optimized choices of Mele et al.\ in Eq.~\eqref{eq:methods-mele-choices}.
 Orange gives Theorem~\ref{thm:mainlownoise}. The insets compare our
 local optimization (red) with (a) $F_{\rm A}$ at $E=1$ and
 (b) the smaller of the amplifier and shear limits at $E=\infty$
 (blue, Appendix~\ref{app:explicit-proofs}).
 Diamonds mark interval-certified witnesses. The curves compare
 bounds from extensions. The quantum gap itself is zero
 in (a) for $\nu\le0.00146888$ by Theorem~\ref{thm:exact}
 and in (b) for $\nu\le0.12916$ by Appendix~\ref{ex:thresholds}.}
 \label{fig:low-noise-numerics}
\end{figure}

For the low-noise comparison we subtract the same thermal rate
from each upper bound $U$. At finite $E$, the two environmental
occupations are $n_\pm=[D_E-1\pm(1-\eta)(E-\nu)]/2$ with
$D_E^2=[1+(1-\eta)(E+\nu)]^2+4\eta(1-\eta)E\nu$ and $D_E>0$.
Thus
\begin{equation}
 \Delta=U-I_{\rm th}(E),\qquad
 I_{\rm th}(E)=g(\eta E+(1-\eta)\nu)-g(n_+)-g(n_-).
 \label{eq:methods-thermal-benchmark}
\end{equation}
Figure~\ref{fig:low-noise-numerics} plots $\Delta/\nu$ at $\eta=0.8$.
For the optimized bound of Mele et al.\ we obtain logarithmic growth
with coefficient $1/18$ at $E=1$ and $1/16$ at $E=\infty$
(Appendix~\ref{app:small-noise-comparisons}).
Theorem~\ref{thm:mainlownoise} gives $g(1/15)$ at both energies.

At $\nu=10^{-6}$ our local optimization reduces the gap relative
to $U_{\rm M}-I_{\rm th}$ by $80.7\%$ at $E=1$ and $78.3\%$ at
$E=\infty$. These are numerical comparisons. For Fig.~\ref{fig:mainbounds}, where
$I_{\rm th}$ can be negative, we compare the bounds themselves.
The reduction $1-U_{\rm ours}/U$ is unchanged by normalizing both
curves by $U_{\rm DP}$ (Appendix~\ref{app:benchmark}).
\subsection{Strict private advantage at finite energy}
\label{methods:private}
Let $p=1-\eta$. For $0<x<E$, Gaussian modulation of displacements of $\hat\tau_x$
with variance $E-x$ gives average state $\hat\tau_E$.
The two conditional output entropies are invariant under displacement,
so the difference of the two Holevo informations is
$I_{\rm th}(E)-I_{\rm th}(x)$~\cite[Eq.~(8.9)]{SWAT}.
To enforce the cost on every codeword, first use variance $E'-x$
with $x<E'<E$ and apply Ref.~\cite[Theorem~2]{FreyWiretap}.
The cost $x+|z|^2$ has mean $E'$ and a finite exponential moment.
Average and conditional Gaussian outputs have trace-class square
roots. The conditional square roots vary continuously in trace norm
under displacement, with constant norm, so they are integrable.
Discarding the half of messages with highest error gives vanishing
maximal error while preserving the cost and secrecy bounds.
Letting $E'\to E^-$ gives $P_E\ge I_{\rm th}(E)-I_{\rm th}(x)$.

At fixed $\nu>0$ the receiver and one environmental mode have
positive occupation at $x=0$. The other has occupation
$p(1+\nu)x/(1+p\nu)+O_{\eta,\nu}(x^2)$ by Eq.~\eqref{ct:occupations}.
Consequently
\begin{equation}
 I_{\rm th}(x)=-\frac{p(1+\nu)}{1+p\nu}\,x\log_2(1/x)+O_{\eta,\nu}(x)<0
 \quad\text{for sufficiently small }x>0 .
 \label{eq:methods-negative}
\end{equation}
This proves $P_E>Q_E$ whenever $Q_E=I_{\rm th}(E)$ at positive
finite $E$ and positive noise. For fixed $\eta,E$ with $E>E_\varphi(\eta)$
in Eq.~\eqref{eq:limiting-energies}, choose $x=(p\nu)^{\eta/p}/p=o(\nu)$.
The identities below Eq.~\eqref{ct:occupations} give $c=px+O(\nu x)$,
$f=p\nu+O(\nu x)$. Expanding the receiver entropy at $p\nu$ costs
$O(x^2/\nu)=o(x)$. Hence
$(\ln2)I_{\rm th}(x)=\eta x\ln(1/(p\nu))-px[1-\ln(px)]+o(x)=-px+o(x)$,
proving Eq.~\eqref{eq:methods-private}.
\clearpage
\appendix
\supplementstyle
\renewcommand{\theHsection}{appendix.\thesection}
\renewcommand{\theHsubsection}{appendix.\thesubsection}
\renewcommand{\theHsubsubsection}{appendix.\thesubsubsection}
\setcounter{figure}{0}
\renewcommand{\thefigure}{A\arabic{figure}}
\renewcommand{\theHfigure}{appendix.\arabic{figure}}
\setcounter{table}{0}
\renewcommand{\thetable}{A\arabic{table}}
\renewcommand{\theHtable}{appendix.\arabic{table}}
\numberwithin{equation}{section}
\renewcommand{\theHequation}{appendix.\thesection.\arabic{equation}}
\section*{Appendices}
Appendices~\ref{app:extension} and~\ref{app:explicit-proofs} establish
the Gaussian extension bounds used in the proof of the uniform gap
(Appendix~\ref{app:thermal-gap}). Appendix~\ref{app:benchmark}
derives the comparison bounds and certifies the reductions in
Fig.~\ref{fig:mainbounds}. Appendix~\ref{app:zeroboundary} shows why
degradable extensions cannot enlarge the zero-capacity region.
Appendix~\ref{app:exact} proves the exact quantum capacity criterion.
Appendix~\ref{app:contrast} proves Proposition~\ref{prop:boundaries}
and the separation from Gaussian inputs at $E=\nu$.
Appendix~\ref{app:envelope} determines the optimal Gaussian rate
at all energies for sufficiently small noise. Appendix~\ref{app:weak-energy}
derives the uniform capacity expansion and the rate per photon.
\section{Gaussian-extension converse and exact noise reduction}
\label{app:extension}
We prove Proposition~\ref{prop:mainunifiedconverse} and
Theorem~\ref{thm:mainunifiedbound} using the
\hyperref[methods:gaussian]{quadrature conventions in Methods}.
The photon budget applies only to the channel input. All ancillary states
are fixed by the extension.

\subsection{Complementary postprocessing and Gaussian broadcasting}
\label{app:unified-gaussian-framework}
\label{app:unifiedgaussian}

In Fig.~\ref{fig:mainbounds}(a), compose the Stinespring isometry
$\hat W_\Phi:A\to BZ$ with $\hat W_{\mathcal K}:Z\to Z'G$ on
$Z=C_0H_0$. Giving the full environment $G$ to the receiver yields
\begin{equation}
 \Tr_G\mathcal M_{\mathcal K}=\Phi_{\eta,\nu},\qquad
 \mathcal M_{\mathcal K}^{\,c}
 =\mathcal N_{\mathcal K}=\mathcal K\circ\Phi_{\eta,\nu}^{\,c}.
 \label{eq:unified-extension-identity}
\end{equation}
Thus $\mathcal M_{\mathcal K}$ is degradable if and only if
$\mathcal N_{\mathcal K}$ is antidegradable.  If $\hat\psi_{RA}$ purifies
an input $\hat\rho_A$, global purity also gives
\begin{equation}
 I_c(\hat\rho,\mathcal M_{\mathcal K})
 =S(RZ')-S(Z')=S(R|Z').
 \label{eq:unified-conditional-entropy}
\end{equation}
The bath purifier belongs to $Z$. Any purifier used to realize
$\mathcal K$ belongs to $G$.

\paragraph{Gaussian broadcasting.}
In full quadrature coordinates, Eq.~\eqref{eq:maingaussianchannel}
for the postprocessor $(K,N)$ reads
\begin{equation}
 N+i(\Omega_{Z'}-K\Omega_ZK^{\mathsf T})\succeq0.
 \label{eq:unified-full-cp}
\end{equation}
If $(X_0,Y_0)$ describes the original complement, the new complement
has $X=KX_0$ and $Y=KY_0K^{\mathsf T}+N$.
Its antidegradability is equivalent to the existence of a real
symmetric broadcast witness $V$ obeying
\begin{equation}
 V\pm i\Omega_{Z'}\succeq0,\qquad
 2Y-V\pm i(\Omega_{Z'}-2X\Omega_AX^{\mathsf T})\succeq0.
 \label{eq:unified-full-broadcast}
\end{equation}
Antidegradability is equivalent to broadcasting two identical
marginals, since either copy belongs to the environment of the
other. For a Gaussian channel the two-copy criterion of Lami
et al.~\cite[Corollary~10, Eq.~(S53)]{LKAW} gives
Eq.~\eqref{eq:unified-full-broadcast}, including its complex conjugate.

\subsection{Thermal optimality and arbitrary correlated inputs}
\label{app:converse}
The extremality argument must allow Gaussian reference states with
vacuum factors, which need not be faithful on the full Hilbert space.

\begin{lemma}[Gaussian reference with possibly singular support]
Let $\hat\omega$ be a finite-mode state with finite second moments and let
$\hat\sigma$ be the Gaussian state with the same moments. Then
\begin{equation}
 \operatorname{supp}\hat\omega\subseteq\operatorname{supp}\hat\sigma,
 \qquad D(\hat\omega\Vert\hat\sigma)=S(\hat\sigma)-S(\hat\omega)<\infty.
 \label{eq:gaussRE}
\end{equation}
\end{lemma}
\begin{proof}
A Gaussian unitary and displacement put the reference in the form
$\hat\sigma=(\bigotimes_j\hat\tau_{t_j})\otimes
|0\rangle\langle0|^{\otimes s}$ with every $t_j>0$.
Matching moments forces the last $s$ marginals of $\hat\omega$ to
have zero mean photon number and hence to be exactly vacuum. A pure
marginal factors from the remaining modes, so
$\hat\omega=\hat\omega_+\otimes|0\rangle\langle0|^{\otimes s}$ in these
coordinates. On the other modes, $\hat\sigma_+$ is faithful and its
logarithm is a constant plus a quadratic form. Equality of moments
therefore gives
$\operatorname{Tr}\hat\omega_+\log\hat\sigma_+
=\operatorname{Tr}\hat\sigma_+\log\hat\sigma_+$.
Finite second moments give finite entropies and cross entropy, proving
Eq.~\eqref{eq:gaussRE} without subtracting infinite quantities.
\end{proof}

\paragraph{Proof of Proposition~\ref{prop:mainunifiedconverse}.}
Let $\mathcal M=\mathcal M_{\mathcal K}:A\to X$ be a degradable
Gaussian extension with $X=BG$, finitely many output modes, and
finite channel coefficients. Its full complement
$\mathcal N=\mathcal K\circ\Phi^c$ is phase covariant by hypothesis.
An input phase rotation therefore acts on the state of $RZ'$ only
by a local unitary on $Z'$. By Eq.~\eqref{eq:unified-conditional-entropy},
the coherent information is invariant under such rotations.
Degradability makes it concave in the input.
Averaging any input of exact energy $E$ over phase rotations by
$0,\pi/2,\pi,3\pi/2$ produces a state $\bar{\hat\rho}$ with zero mean and
covariance $(2E+1)I_2$, while covariance and concavity imply
$I_c(\hat\rho,\mathcal M)\le I_c(\bar{\hat\rho},\mathcal M)$.
Gaussian channels preserve equality of first and second moments.
With $\hat\omega_X=\mathcal M(\bar{\hat\rho})$,
$\hat\sigma_X=\mathcal M(\hat\tau_E)$ and analogous complementary outputs,
Eq.~\eqref{eq:gaussRE} and data processing under the degrading map give
\begin{align}
 I_c(\hat\tau_E,\mathcal M)-I_c(\bar{\hat\rho},\mathcal M)
 &=D(\hat\omega_X\Vert\hat\sigma_X)-D(\hat\omega_{Z'}\Vert\hat\sigma_{Z'})\ge0.
 \label{eq:unified-gaussian-extremality}
\end{align}
The output entropies are finite because the
Gaussian channel coefficients and the input energy are finite.
Thus $F_{\mathcal M}(E)=I_c(\hat\tau_E,\mathcal M)$ is the maximum at
exact energy $E$. It is nonnegative, since a pure coherent input at
that energy has coherent information zero. Mixing thermal states at
two energies, then applying concavity and thermal optimality, proves
that $F_{\mathcal M}$ is concave. It is also nondecreasing, since
a negative secant slope would force a concave function on
$[0,\infty)$ to become negative.

For an arbitrary block input let $E_i$ be the energy of its $i$th
marginal, and write $X_i,Z'_i$ for the outputs of the extension and
its complement. The total correlation
$T(X^n)=\sum_iS(X_i)-S(X^n)
=D(\hat\rho_{X^n}\Vert\bigotimes_i\hat\rho_{X_i})$
cannot increase under the local degrading maps. Hence
\begin{align}
 I_c(\hat\rho_{A^n},\mathcal M^{\otimes n})
 &=\sum_i I_c(\hat\rho_{A_i},\mathcal M)-T(X^n)+T(Z'^n)\notag\\
 &\le\sum_iF_{\mathcal M}(E_i)
 \le nF_{\mathcal M}\!\left(\frac1n\sum_iE_i\right)
 \le nF_{\mathcal M}(E).
 \label{eq:allblock}
\end{align}
The last inequality uses $\sum_i E_i\le nE$.
The product input $\hat\tau_E^{\otimes n}$ attains the resulting bound.

\paragraph{Private communication under the same photon constraint.}
For each codeword, the receiver can discard $G^n$ and use the original
decoder. By Eq.~\eqref{eq:unified-extension-identity}, the eavesdropper's
output on the extension is obtained from the original $Z^n$ by
$\mathcal K^{\otimes n}$. Data processing preserves secrecy, and the
input energy is unchanged. Thus $P_E(\Phi_{\eta,\nu})\le P_E(\mathcal M)$.
The photon-number operator is a Gibbs observable since
$\operatorname{Tr}\exp(-\beta\hat a_A^\dagger\hat a_A)
=(1-e^{-\beta})^{-1}<\infty$ for $\beta>0$. The finite Gaussian
matrices bound the total output energy, hence the output entropy,
uniformly over inputs of mean photon number at most $E$.
Theorems~1 and~3 of Wilde and Qi~\cite{WQ} therefore give the
capacity ordering for $\Phi_{\eta,\nu}$ and the single-letter equality
for the degradable extension. With the thermal optimum just proved,
\begin{align}
 Q_E(\Phi_{\eta,\nu})\le P_E(\Phi_{\eta,\nu})
 &\le P_E(\mathcal M)=Q_E(\mathcal M)\notag\\
 &=I_c(\hat\tau_E,\mathcal M)=S(R|Z')_{\hat\omega_E}.
 \label{eq:unified-thermal-bound}
\end{align}
Taking the infimum over $\mathcal K\in\mathfrak G_{\rm ad}$ proves
Eq.~\eqref{eq:mainconversecompact} for arbitrary correlated and
non-Gaussian inputs~\cite{SWAT,FKG}. For each fixed extension,
monotonicity gives $P(\mathcal M)=Q(\mathcal M)=
\lim_{E\to\infty}I_c(\hat\tau_E,\mathcal M)$.

\subsection{Phase symmetry and entropy evaluation}
\paragraph{Reduction to real blocks.}
For the family in Eq.~\eqref{eq:mainunifiedprimitive}, let $K,N$
now denote the $q$ blocks, as in Eq.~\eqref{eq:methods-initial-matrices}.
The full postprocessor has signal $\operatorname{diag}(K,SKS)$
and noise $\operatorname{diag}(N,SNS)$ with $S=\operatorname{diag}(1,-1)$.
Conjugating its CP matrix by $\operatorname{diag}(I,S)$ gives
\[
 \begin{pmatrix}N&iL\\-iL&N\end{pmatrix},
 \qquad L=S-KSK^{\mathsf T}.
\]
A fixed unitary diagonalizes this matrix into $N\pm L$, giving
Eq.~\eqref{eq:mainunifiedcp}.

The processed complement has signal $\operatorname{diag}(x,Sx)$
and noise $\operatorname{diag}(Y,SYS)$. In
Eq.~\eqref{eq:unified-full-broadcast}, averaging the witness with its
conjugate by $\operatorname{diag}(I,-I)$ removes the $q$--$p$
blocks, since this conjugation exchanges the two signs. Averaging
again with the phase rotation $(q,p)\mapsto(Sp,-Sq)$ gives
$\operatorname{diag}(V,SVS)$ with $V$ real symmetric. Both averages
preserve the inequalities by convexity. The same diagonalization as
above now gives Eq.~\eqref{eq:mainunifiedbroadcast}. Conversely any
such $V$ lifts to a full witness of this form.

\paragraph{Signed eigenvalues and the large-energy limit.}
For either covariance in Eq.~\eqref{eq:methods-finite-covariances},
write $Q$ for its $q$ block and $S_Q$ for its sign matrix.
The squared symplectic eigenvalues are the eigenvalues of
$Q(S_QQS_Q)=(QS_Q)^2$. Since $QS_Q$ is similar to the symmetric
matrix $Q^{1/2}S_QQ^{1/2}$, the absolute values of its eigenvalues
give the symplectic spectrum. This proves
Eq.~\eqref{eq:methods-finite-objective} for either sign of
$\ell=x^{\mathsf T}Sx$.

Put $\kappa=1-\ell$, $D=\det Y$, $Z_x=x^{\mathsf T}\operatorname{adj}(Y)x$
and $c=\operatorname{tr}(SY)$. Expanding $\det(uI-QS_Q)$ with
$t=2E+1$ and $z_E^2=t^2-1$ yields
\begin{align}
 p_{Z'}(u)&=u^2-(c+\ell t)u-D-Z_x t,\nonumber\\
 p_{RZ'}(u)&=u^3+(\kappa t-c)u^2-[D+\ell+(c+Z_x)t]u-Dt-Z_x.
 \label{eq:unified-signed-cubic}
\end{align}
For a fixed extension with $\kappa>0$, $D>0$ and $\ell\ne0$,
rescaling $u=tv$ gives one growing root in each polynomial,
asymptotic to $\ell t$ and $-\kappa t$, respectively.
At fixed $u$, dividing the polynomials by $t$ and taking the limit
gives the remaining roots $-Z_x/\ell$ and
$u_\pm=[c+Z_x\pm\sqrt{(c+Z_x)^2+4\kappa D}]/(2\kappa)$.
Thus $h(v)=\log_2(ev/2)+o(1)$ as $v\to\infty$ gives
\begin{equation}
 \lim_{E\to\infty}F_{r,\lambda,n}(E)
 =\log_2\frac{\kappa}{|\ell|}+h(|u_+|)+h(|u_-|)-h(Z_x/|\ell|).
 \label{eq:unified-large-energy}
\end{equation}
At $\ell=0$ with $Z_x>0$, the two complementary roots grow as
$\pm\sqrt{Z_x t}$. The reference-complement calculation still
holds with $\kappa=1$, so the first and last terms together become
$\log_2[2/(e Z_x)]$. These are the two cases used in
Appendix~\ref{app:reflected-explicit}.

\subsection{Loss, amplification and additive-noise branches}
The squeezer in Eq.~\eqref{eq:mainunifiedprimitive} preserves $S$.
Hence $S-K_{r,\lambda}SK_{r,\lambda}^{\mathsf T}
=\operatorname{diag}(0,-\lambda)$, so Eq.~\eqref{eq:mainunifiedcp}
reduces to $n\ge|\lambda|$. For $\lambda>0$ the second output
passes through the attenuator in Fig.~\ref{fig:mainbounds}(a).
For $\lambda<0$, set $G=1-\lambda>1$ and
$n=(G-1)(2m+1)$. Before the final phase flip, an optical realization is
\begin{align}
 \hat a_{C_1}&=\cosh r\,\hat a_{C_0}-\sinh r\,\hat a_{H_0}^\dagger,
 &\hat a_{\widetilde H}&=-\sinh r\,\hat a_{C_0}^\dagger+\cosh r\,\hat a_{H_0},\notag\\
 \hat a_{H_1}&=\sqrt G\,\hat a_{\widetilde H}
                  +\sqrt{G-1}\,\hat a_V^\dagger,
 &\hat a_{G_1}&=\sqrt{G-1}\,\hat a_{\widetilde H}^\dagger+\sqrt G\,\hat a_V.
 \label{eq:unified-amplifier-circuit}
\end{align}
The ancillary mode $V$ and its purifier $D$ are in a two-mode
squeezed vacuum of occupation $m$. The receiver keeps $B,G_1,D$
and the complement keeps $C_1,H_1$. A phase flip on $H_1$ gives
the sign convention in Eq.~\eqref{eq:mainunifiedprimitive}.
For $\lambda=0$ and $n>0$, the additive-noise channel is the
fixed-$n$ limit of either branch as $\lambda\to0$ and $m\to\infty$.

\paragraph{Attenuation cascades and the signed signal.}
\phantomsection\label{app:cascade-optimality}
Every two-mode squeezer preserves $x^\dagger Sx$. Multiplying
the second signal component by $-\sqrt{1-\lambda}$ changes
$x^\dagger Sx$ by $\lambda|x_2|^2$. Starting at
$x_0^\dagger Sx_0=1-\eta$, any finite cascade of squeezers and
attenuators therefore has $\ell\ge1-\eta$, regardless of the
ancillary noise. For Eq.~\eqref{eq:mainunifiedprimitive},
$\ell=(1-\eta)(1+\lambda\sinh^2r)$ falls below $1-\eta$ whenever
$\lambda<0$ and $r\ne0$.

\subsection{Proof of Theorem~\ref{thm:mainunifiedbound}}
\label{app:saturation-reduction}
Fix $\nu>0$, $\eta_{\rm AD}<\eta<1$, $r\in\mathbb R$ and
$\lambda\le1$. Write $\tau=\eta-(1-\eta)\nu>1/2$ and use
$K=K_{r,\lambda}$ and $x=Kx_0$ as in Eq.~\eqref{eq:methods-initial-matrices}.
Put
\[
 Y(n)=KY_0K^{\mathsf T}+ne_2e_2^{\mathsf T},\qquad
 J=S-2xx^{\mathsf T},\qquad k=-\det J=1-2\ell,\qquad W=2Y(n)-V.
\]
We seek the least $n\ge|\lambda|$ admitting a real symmetric
$V$ such that
\begin{equation}
 V\pm S\succeq0,\qquad W\pm J\succeq0.
 \label{eq:saturation-four-constraints}
\end{equation}

\paragraph{Monotonicity.}
If $V$ is feasible at $n$, increasing $n$ adds a positive
semidefinite matrix to $W$ and preserves feasibility. This increase
adds classical Gaussian noise to $Z'$, so data processing makes
$F_{r,\lambda,n}(E)=S(R|Z')$ nondecreasing. The same ordering
holds in the limit $E\to\infty$ for each fixed pair of channels.
Thus the least feasible noise $n_*(r,\lambda)$, once attained,
is optimal at every energy.

\paragraph{Existence and the rank-one conditions.}
For $\lambda<1$ the matrix $K$ is invertible, and
\[
 Y(n)-xx^{\mathsf T}\succ0,\qquad
 \det(Y_0-x_0x_0^{\mathsf T})=2\tau-1>0.
\]
The same strict inequality holds at $\lambda=1$, since the
first diagonal entry is positive and the second is $n\ge1$.
Write
\[
 u_-=\sqrt2(\sqrt{\eta\nu},\sqrt{\nu+1})^{\mathsf T},
 \qquad
 u_+=\sqrt2(\sqrt{\eta(\nu+1)},\sqrt\nu)^{\mathsf T}.
\]
The two physical CP matrices obey
\begin{align}
 Y(n)-(S-xx^{\mathsf T})&=Ku_-u_-^{\mathsf T}K^{\mathsf T}
                         +(n+\lambda)e_2e_2^{\mathsf T},\\
 Y(n)+(S-xx^{\mathsf T})&=Ku_+u_+^{\mathsf T}K^{\mathsf T}
                         +(n-\lambda)e_2e_2^{\mathsf T}.
\end{align}
For $n>|\lambda|$ they are strictly positive, except that the
first remains rank one at
\begin{equation}
 r_c=\operatorname{atanh}\sqrt{\frac{\eta\nu}{\nu+1}}.
 \label{eq:saturation-exceptional-squeezing}
\end{equation}
The second never has this degeneracy in the stated channel domain.

For $r\ne r_c$, write $a=Y_{11}$, independent of $n$.
Then $a>\max\{x_1^2,1-x_1^2\}$. Choose a diagonal $V$ with
\[
 1<V_{11}<2a-|1-2x_1^2|,\qquad V_{22}>1.
\]
It satisfies $V\pm S\succ0$. Both $W\pm J$ have positive first
diagonal entry and fixed off-diagonal entry, whereas their second
diagonal entries grow with $n$. Sufficiently large finite noise
therefore gives strict feasibility. Attainment follows by
closedness and compactness, since on a bounded noise interval
$0\preceq V\preceq2Y(n)$ bounds every feasible witness.
The explicit construction below proves existence also at $r_c$.

Suppose now that $n_*>|\lambda|$ and $k>0$, with
$r\ne r_c$. Strict feasibility gives Karush--Kuhn--Tucker dual matrices
$A_\pm,B_\pm\succeq0$ satisfying
\[
 A_++A_-=B_++B_-=M,\qquad 2e_2^{\mathsf T}Me_2=1.
\]
If $M$ had rank one, complementarity would force a common null
vector of one $V\pm S$ and one $W\pm J$. Their sum is one of the
four strictly positive matrices
$2[Y\pm(S-xx^{\mathsf T})]$ and $2(Y\pm xx^{\mathsf T})$,
a contradiction. Thus $M\succ0$. No individual dual can be
full rank, because complementarity would force $V=\pm S$ or
$W=\pm J$, violating the opposite sign constraint. Both $S$
and $J$ are indefinite when $k>0$. Neither dual in a pair can
vanish. All four duals therefore have rank one, forcing all
four primal matrices to be singular and nonzero.

\paragraph{The remaining sectors and the exceptional squeezing.}
If $k\le0$, then $J\preceq0$. At the physical noise floor,
\[
 V=2Y+J,\qquad W=-J
\]
is feasible because $V-S=2(Y-xx^{\mathsf T})\succ0$,
$V+S=2[Y+(S-xx^{\mathsf T})]\succeq0$, and
$W+J=0$, $W-J=-2J\succeq0$.
Hence $n_*=|\lambda|$ in this sector.
At $\lambda=1$, the matrix $Y$ is diagonal and
$n_*=1$ is realized by $V=I$. The remaining inequalities
follow from $Y-xx^{\mathsf T}\succ0$ and physical CP.

At $r=r_c$, put $p=(1-\eta)\nu$, $q=(1-\eta)(\nu+1)$,
and $\Delta=2\tau-1>0$. Directly,
\begin{equation}
 n_*(r_c,\lambda)
 =\max\left\{|\lambda|,
       \lambda+\frac{2(1-\lambda)pq}{\Delta+p}\right\}.
 \label{eq:saturation-special-floor}
\end{equation}
To see this, write $Y_{22}=b+n$. The first physical CP matrix
has zero first row, so
$(V-S)+(W-J)=2[Y-(S-xx^{\mathsf T})]$
forces $V_{11}=1$, $V_{12}=0$, and $V_{22}\ge1$.
Furthermore $2Y_{12}=J_{12}$ and
$J_{11}=(\Delta+p)/(1+p)>0$, implying $k>0$ for all
$\lambda\le1$ at this squeezing. The least noise is achieved
at $V=I$ and equals
\[
 \max\left\{|\lambda|,
 \frac{1-J_{22}}2+\frac{J_{12}^2}{J_{11}}-b\right\}.
\]
The other diagonal constraint is weaker by $k/J_{11}>0$.
Substitution gives Eq.~\eqref{eq:saturation-special-floor}.
If this noise exceeds $|\lambda|$, $W+J$ is rank one,
$W-J$ is nonzero rank one, and so are $V\pm S$.
Thus the interior-floor statement has no missing exceptional
squeezing or signed-signal sector.

\paragraph{An algebraic test for the quantum-limited face.}
When $k>0$, evaluate $Y$ at $n_0=|\lambda|$. Choose
$\sigma=+1$ for $\lambda\ge0$ and $\sigma=-1$ for $\lambda<0$.
The nonzero rank-one matrix
\[
 M_\sigma=Y+\sigma(S-xx^{\mathsf T})
\]
is the saturated physical CP matrix. Define
\begin{equation}
 a_\sigma=\sigma\operatorname{tr}(SM_\sigma),\qquad
 b_\sigma=\sigma\operatorname{tr}(J^{-1}M_\sigma).
 \label{eq:saturation-face-scalars}
\end{equation}
Then $n_*=n_0$ if and only if
\begin{equation}
 a_\sigma>0,\qquad b_\sigma>0,\qquad
 \frac1{a_\sigma}+\frac1{b_\sigma}\le1.
 \label{eq:saturation-face-test}
\end{equation}
Indeed, the two same-sign broadcast matrices sum to
$2M_\sigma$, and so must be
$\alpha M_\sigma$ and $(2-\alpha)M_\sigma$ for some
$0\le\alpha\le2$. The opposite-sign constraints are the two
rank-one updates
\[
 \alpha M_\sigma-2\sigma S\succeq0,\qquad
 (2-\alpha)M_\sigma-2\sigma J\succeq0.
\]
Each update retains a strictly positive direction, since $S$ and
$J$ are indefinite. Nonnegative determinant therefore suffices.
The matrix determinant lemma gives the respective thresholds
$\alpha a_\sigma\ge2$ and $(2-\alpha)b_\sigma\ge2$. This proves the test and supplies the explicit
witness $V=(2/a_\sigma)M_\sigma-\sigma S$ when it passes.
The additive-noise case $\lambda=0$ is included by the indicated
choice of $\sigma$.

\paragraph{Finite candidate set for an interior noise floor.}
If the face test fails, the attained minimum is interior and has
all four broadcast matrices of rank one. Write
$Y(n)=\left(\begin{smallmatrix}a&c\\c&b+n\end{smallmatrix}\right)$
and $J=(j_{ij})$. Expanding $\det(V\pm S)=0$ yields equal
diagonals and $\det V=1$, so every minimizing real witness is
\[
 V(u)=\frac1{2u}
 \begin{pmatrix}u^2+1&u^2-1\\u^2-1&u^2+1\end{pmatrix},
 \qquad u>0.
\]
Define
\begin{align}
 A(u)&=4au-u^2-1,\qquad B(u)=4cu-u^2+1,\\
 P(u)&=j_{22}A(u)^2+j_{11}[B(u)^2+4ku^2]
        -2j_{12}A(u)B(u),\\
 n(u)&=\frac{u^2+1-4bu+[B(u)^2+4ku^2]/A(u)}{4u}.
 \label{eq:saturation-quartic-candidates}
\end{align}
Let $\mathcal R(r,\lambda)$ consist of the real roots satisfying
\[
 P(u)=0,\qquad u>0,\qquad A(u)>0,\qquad n(u)\ge|\lambda|.
\]
Then the least feasible noise is
\begin{equation}
 n_*(r,\lambda)=\min_{u\in\mathcal R(r,\lambda)}n(u).
 \label{eq:saturation-root-minimum}
\end{equation}
At the minimum, $\det(W\pm J)=0$ implies
$\det W=k>0$ and $\operatorname{tr}(\operatorname{adj}W\,J)=0$.
Thus $W_{11}=A/(2u)>0$, $W_{12}=B/(2u)$, and
$W_{22}=(W_{12}^2+k)/W_{11}$. The last identity gives $n=n(u)$
and the trace condition gives $P(u)=0$.
Conversely, each admissible root defines $W$ by these same entries,
so $V+W=2Y$, $W\succ0$, $\det W=k$, and
\[
 \operatorname{tr}(\operatorname{adj}W\,J)=\frac{P(u)}{2uA}=0.
\]
Therefore $W^{-1/2}JW^{-1/2}$ has eigenvalues $+1,-1$,
which proves $W\pm J\succeq0$ exactly.

The polynomial has degree at most four. Its quartic and constant
coefficients are $-2(x_1-x_2)^2$ and $-2(x_1+x_2)^2$.
Since $x_1=-\sqrt{1-\eta}\cosh r\ne0$, they cannot both vanish,
so the root set is finite. Degree drops and multiple roots are
retained, including null signed signal and the special squeezing.

Every postprocessor in Eq.~\eqref{eq:mainunifiedprimitive} satisfying
Eq.~\eqref{eq:saturation-four-constraints} belongs to
$\mathfrak G_{\rm ad}$ by phase covariance and the broadcast criterion.
Taking the infimum at $n=n_*$ proves Eq.~\eqref{eq:mainunifiedfamilybound}.
This argument requires neither attainment in $(r,\lambda)$ nor
interchanging the energy limit with their infimum.

\paragraph{Interval verification.}
\phantomsection\label{app:saturation-numerics}
For the optical certificates, exact decimal choices of
$\tanh r,\lambda,\eta,\nu$ give algebraic coefficients. For an interior
minimum, a sign change and a nonvanishing derivative isolate a root
of the quartic. We check the root inequalities by intervals and use
the rank identities above to prove feasibility on singular boundaries.
Interval evaluation of Eq.~\eqref{eq:methods-finite-objective} or the
corresponding limit then encloses the value of that extension.
Appendix~\ref{app:benchmark} gives the comparisons and their scope.
\section{Proofs for the explicit upper bounds}
\label{app:explicit-proofs}
We prove Corollary~\ref{cor:mainexplicitbounds} for $\nu>0$ and
$\eta_{\rm AD}<\eta<1$. The first two constructions also give the
limits used in Appendix~\ref{app:uniform-proof}. Throughout,
$S=\diag(1,-1)$ and $h(v)=g((v-1)/2)$.

\subsection{Symmetric shear}
\label{app:shearsimplebound}
Use the parameters in Eq.~\eqref{eq:mainsymparameters} and abbreviate
$B=B_{\rm s}$, $\mu=\mu_{\rm s}$. Set $k=2\eta-1$,
$c=\sqrt{1-\kappa_{\rm s}}=(1+\sqrt{k})/(2\sqrt\eta)$ and
$a=2\nu+1=(\delta+\delta^{-1})/2$.
Since $a<\eta/(1-\eta)$, we have
$\delta\ge(1-\sqrt{k})/(1+\sqrt{k})\ge\sqrt{\kappa_{\rm s}}$.
Thus $B$ is real and is the smaller solution of
$c\sqrt{B^2-1}=B-\delta$. Indeed,
$f(z)=c\sqrt{z^2-1}-z+\delta$ increases up to
$z=1/\sqrt{\kappa_{\rm s}}$, where its maximum is
$\delta-\sqrt{\kappa_{\rm s}}\ge0$.
We have $a\le(\sqrt{\kappa_{\rm s}}+1/\sqrt{\kappa_{\rm s}})/2
<1/\sqrt{\kappa_{\rm s}}$ and $f(a)\le0$. Hence $B\ge a$,
so $n_{\rm s}=(1-\eta)(B-a)\ge0$.

For $\lambda=0$, $K=K_{r_{\rm s},0}$ satisfies $K^2=I$.
Applying the $S$-preserving transformation $SK$ to the output of
Eq.~\eqref{eq:methods-initial-matrices} gives
\[
 x=(-\sqrt{1-\eta},0)^{\mathsf T},\qquad
 Y=\begin{pmatrix}\eta B&-\sqrt\eta(B-\delta)\\
 -\sqrt\eta(B-\delta)&B\end{pmatrix}.
\]
Writing $T=\sqrt{B^2-1}$, this noise obeys the exact identity
\begin{equation}
 2Y=V+W,\qquad
 V=\begin{pmatrix}B&-T\\-T&B\end{pmatrix},\quad
 W=\begin{pmatrix}kB&-\sqrt{k}T\\-\sqrt{k}T&B\end{pmatrix}.
 \label{eq:simpleboundbroadcast}
\end{equation}
Both $V\pm\diag(1,-1)$ and $W\pm\diag(k,-1)$ are positive
semidefinite, with zero determinants and nonnegative diagonals.
This verifies Eq.~\eqref{eq:mainunifiedbroadcast} for the shear.

Here $\det Y=\eta\mu^2$. For $t=2E+1$, use the signed polynomials
of Eq.~\eqref{eq:unified-signed-cubic}, reversing the sign of the
reference--complement roots. This gives
\begin{align}
 U_{\rm sym}(E)&=\sum\nolimits_{P_R(z)=0}h(|z|)-\sum\nolimits_{P_C(z)=0}h(|z|),\label{eq:mainsymfinite}\\
 P_R(z)&=z^3-[\eta t+(1-\eta)B]z^2-(\eta\mu^2+1-\eta)z+\eta\mu^2t+(1-\eta)B,\nonumber\\
 P_C(z)&=z^2-(1-\eta)(t-B)z-\eta\mu^2-(1-\eta)Bt.\label{eq:mainsymcubic}
\end{align}
Count the roots with multiplicity. Dividing both polynomials by $t$
gives the bounded roots in the limit, $\pm\mu$ for $P_R$ and $-B$
for $P_C$. The remaining roots grow as $\eta t$ and $(1-\eta)t$,
respectively, by the sums of the roots. Using
$h(v)=\log_2(ev/2)+O(v^{-2})$ gives
\begin{equation}
 L_{\rm sym}=\lim_{E\to\infty}U_{\rm sym}(E)
 =\log_2\frac{\eta}{1-\eta}+2h(\mu)-h(B).
 \label{eq:simpleboundlimit}
\end{equation}

\subsection{Quantum-limited amplifier}
\label{app:explicit-amplifier-reference}
At the squeezing $r_0$ of Eq.~\eqref{eq:mainexplicitchoices},
consider a vacuum amplifier of gain $G=1+d$, so $\lambda=-d$,
$n=d$ and $d\ge0$. Put
\begin{equation}
 \tau=\eta-(1-\eta)\nu,\qquad \Delta=2\tau-1>0,\qquad
 p=(1-\eta)\nu,\qquad q=(1-\eta)(\nu+1)=1-\tau.
 \label{eq:explicit-amp-channel-parameters}
\end{equation}
For $x,Y$ in Eq.~\eqref{eq:methods-initial-matrices}, set
$D=\det Y$ and $T=x^{\mathsf T}\operatorname{adj}(Y)x$.
Substitution gives
\begin{align}
 a_0&=\frac{(1-\eta)\nu}{\tau},&
 \ell&=1-\eta-da_0,& \kappa&=1-\ell=\eta+da_0,\nonumber\\
 D&=\kappa+2d\tau,&
 T&=(1-\eta)(2\nu+1)+d\,[2(1-\eta)(\nu+1)+a_0],&
 H&=D+T.
 \label{eq:explicit-amp-invariants}
\end{align}
The chosen $d=d_0$ in Eq.~\eqref{eq:mainexplicitamp} satisfies
\begin{equation}
 D^2-T^2=2\kappa-1.
 \label{eq:explicit-amp-balance}
\end{equation}
To verify this identity directly, let
$A_d=\eta\Delta/\tau$. The circuit gives
\[
 D^2-T^2-(2\kappa-1)
 =4\{A_dd^2+(A_d-2pq)d-pq\}.
\]
The positive root satisfies $d(d+1)=(u_0/2)(2d+1)$, since
$u_0=2pq/A_d$. Solving yields $d_0$.

\paragraph{Broadcast criterion for a vacuum amplifier.}
We show why this balance equation determines the least feasible gain.
The argument works for either sign of $\ell$ and at $\ell=0$, so it
also applies at $r_{\rm ref}$.
For arbitrary finite $r$ and gain $G=1+d\ge1$, set $c=\cosh r$,
$s=\sinh r$ and
\[
 p_0=c\sqrt{\eta\nu}-s\sqrt{\nu+1},\qquad
 q_0=c\sqrt{\nu+1}-s\sqrt{\eta\nu}.
\]
The complementary channel satisfies
\begin{equation}
 x=-\sqrt{1-\eta}\binom{c}{\sqrt G\,s},\qquad
 u=\sqrt2\binom{p_0}{-\sqrt G\,q_0},\qquad
 Y-(S-xx^{\mathsf T})=uu^{\mathsf T}.
 \label{eq:amp-raw-rank-one}
\end{equation}
The two receiver modes that transform like the input under phase
rotations have signal and vacuum-input photon-noise vectors
\begin{equation}
 v=\binom{\sqrt\eta}{\sqrt{(1-\eta)d}\,s},\qquad
 w=\binom{\sqrt{(1-\eta)\nu}}{\sqrt d\,q_0}.
 \label{eq:amp-raw-receiver-vectors}
\end{equation}
Thus $\kappa=v^{\mathsf T}v=1-\ell\ge\eta>1/2$,
$n_0=w^{\mathsf T}w$, and the receiver $q$ and $p$ blocks both equal
$I+2ww^{\mathsf T}+2Evv^{\mathsf T}$.
Put $H=2n_0+1$, $k_\kappa=2\kappa-1$ and
$a=(v^{\mathsf T}w)^2$.
The invariant parameters satisfy
\begin{equation}
 D=\kappa H-2a,\qquad T=H-D,\qquad
 D^2-T^2=k_\kappa
 \quad\Longleftrightarrow\quad
 a=\frac{k_\kappa n_0(n_0+1)}{H}.
 \label{eq:amp-raw-balance-equivalence}
\end{equation}
Write $\mathsf T=S-2xx^{\mathsf T}$ and $W=2Y-V$.
Apply the rank-one test of Appendix~\ref{app:saturation-reduction}
with $M_{-}=uu^{\mathsf T}$ and $\sigma=-1$. This choice also works
at $d=0$, where both signs give rank-one matrices. We have
\begin{align}
 u^{\mathsf T}Su&=-2(n_0+1),\nonumber\\
 u^{\mathsf T}\mathsf T^{-1}u
 &=u^{\mathsf T}Su+\frac{2(u^{\mathsf T}Sx)^2}{k_\kappa}
 =-2(n_0+1)+\frac{4a}{k_\kappa}.
 \label{eq:amp-raw-inverse-contractions}
\end{align}
Thus the two scalars in Eq.~\eqref{eq:saturation-face-scalars} are
$2(n_0+1)$ and $2(n_0+1-2a/k_\kappa)$. The first exceeds one,
so the positivity and reciprocal-sum conditions in
Eq.~\eqref{eq:saturation-face-test} reduce to
\begin{equation}
 a\le\frac{k_\kappa n_0(n_0+1)}H
 \quad\Longleftrightarrow\quad
 D^2-T^2\ge 2\kappa-1.
 \label{eq:amp-raw-vacuum-broadcast-criterion}
\end{equation}
At equality the witness is
\begin{equation}
 V=S+\frac{uu^{\mathsf T}}{n_0+1},\qquad
 W=\mathsf T+\frac{H\,uu^{\mathsf T}}{n_0+1}.
 \label{eq:amp-raw-broadcast}
\end{equation}
At $r_0$ the balance polynomial has positive leading coefficient
and negative constant term, so feasibility is equivalent to $d\ge d_0$.
At any fixed $r$, increasing $d_1$ to $d_2$ further processes the
complement by a quantum-limited amplifier of gain $(1+d_2)/(1+d_1)$.
Data processing for $S(R|Z')$ gives
\begin{equation}
 F_{r,-d_1,d_1}(E)\le F_{r,-d_2,d_2}(E),\qquad d_1\le d_2.
 \label{eq:explicit-amp-fixed-squeezing-order}
\end{equation}
Consequently the least feasible gain minimizes the vacuum-amplifier
bound at fixed squeezing for every energy, including the limit.

\paragraph{Exact finite-energy formula.}
At $r=r_0$ and $d=d_0$, define
\begin{align}
 P_R&=H+1+2\kappa E,& Q_R&=H+2DE,\nonumber\\
 P_C&=H-1-2\ell E,& Q_C&=H+2TE.
 \label{eq:explicit-amp-quadratics}
\end{align}
Here $P_R,Q_R$ are the trace and determinant of the receiver block
above, whereas $-P_C,-Q_C$ are those of $SQ_{Z'}$ from
Eq.~\eqref{eq:methods-finite-covariances}. The symplectic eigenvalues are
\begin{equation}
 r_\pm=\frac{P_R\pm\sqrt{P_R^2-4Q_R}}2,\qquad
 c_\pm=\frac{\sqrt{P_C^2+4Q_C}\pm P_C}2.
 \label{eq:explicit-amp-finite-spectra}
\end{equation}
An ancillary receiver mode is exactly vacuum and contributes no entropy.
The phase-covariant degradable extension therefore gives
\begin{equation}
 \boxed{\quad Q_E\le P_E\le F_{\rm A}(E)
 :=h(r_+)+h(r_-)-h(c_+)-h(c_-).\quad}
 \label{eq:explicit-amp-finite-bound}
\end{equation}

\paragraph{Infinite-energy limit.}
The sum and product of $r_\pm$ show that one grows as $2\kappa E$
and the other tends to $D/\kappa$. For $\ell\ne0$, the absolute
difference and product of $c_\pm$ similarly give a large eigenvalue
asymptotic to $2|\ell|E$ and a bounded one tending to $T/|\ell|$.
Consequently
\begin{equation}
 L_{\rm A}=\lim_{E\to\infty}F_{\rm A}(E)
 =\log_2\frac{\kappa}{|\ell|}
 +h(D/\kappa)-h(T/|\ell|).
 \label{eq:explicit-amp-limit}
\end{equation}
For $\ell=0$, $\kappa=1$ and both $c_\pm$ grow as $\sqrt{2TE}$.
Their product $H+2TE$ therefore gives
\begin{equation}
 L_{\rm A}=\log_2\frac{2}{eT}+h(D).
 \label{eq:explicit-amp-zero-signal}
\end{equation}

\subsection{Explicit amplifier bounds at reflected squeezing}
\label{app:reflected-explicit}

For the third row of Eq.~\eqref{eq:mainexplicitchoices}, fix
$r_{\rm ref}$ and first determine the optimal vacuum gain.
The associated broadcast witness generates the remaining candidates.

\paragraph{Algebraic channel coordinates.}
At this squeezing use the local variables
\begin{align}
 q&=\frac{\nu}{\nu+1},&
 \Delta&=2[\eta-(1-\eta)\nu]-1,\nonumber\\
 \chi&=1+q+\sqrt{(1+q)^2-(1-q)^2\Delta^2},&
 w&=\Delta+\frac{4q\Delta^2}{(1-\Delta)\chi}.\nonumber
\end{align}
Here $0<q,\Delta<1$. Define
\begin{align}
 s&=1-\eta+q,&a&=s+w,&z_0&=(1-\eta)(2\nu+1),\nonumber\\
 b_0&=a+z_0,&c_0&=\sqrt{ab_0-\eta},&
 j&=1-2s.
 \label{eq:fixedref-basic}
\end{align}
The positive square root for $c_0$ is the physical sign at
$r_{\rm ref}>r_0$. Let $\gamma$ be the amplitude gain,
$G=\gamma^2=1+d$ the intensity gain, and $n\ge d$ the total added noise.
The signed matrices are
\begin{equation}
 x=\binom{-\sqrt s}{-\gamma\sqrt q},\qquad
 Y=\begin{pmatrix}a&\gamma c_0\\\gamma c_0&\gamma^2b_0+n\end{pmatrix},
 \qquad S=\operatorname{diag}(1,-1).
 \label{eq:fixedref-raw}
\end{equation}
In particular $\ell=x^{\mathsf T}Sx=1-\eta-qd$ and
$\kappa=1-\ell=\eta+qd>0$. Substituting $r_{\rm ref}$ into Eq.~\eqref{eq:methods-initial-matrices}
gives $w=\Delta+(1+\Delta)\sinh^2(r_{\rm ref}-r_0)$.

\paragraph{Vacuum gain at fixed squeezing.}
For $n=d$, the invariants $D,T$ in
Eq.~\eqref{eq:amp-raw-vacuum-broadcast-criterion} are
\[
 D_v(d)=\eta+(1+q+w)d,\qquad
 Z_v(d)=z_0+(1+q-\Delta)d.
\]
The threshold $D_v^2-Z_v^2=2\kappa-1$ becomes
\begin{equation}
 A_vd^2+B_vd-q(1-\Delta)^2=0,
 \label{eq:fixedref-vacuum-quadratic}
\end{equation}
where
\[
 A_v=(w+\Delta)[2(1+q)+w-\Delta]>0,\qquad
 B_v=2\eta w+\Delta(1+q)(3-\Delta)-2q.
\]
Hence
\begin{equation}
 d_v=\frac{\sqrt{B_v^2+4A_vq(1-\Delta)^2}-B_v}{2A_v}>0.
 \label{eq:fixedref-vacuum-gain}
\end{equation}
Feasibility is equivalent to $d\ge d_v$, so
Eq.~\eqref{eq:explicit-amp-fixed-squeezing-order} gives optimality
at $d_v$ within the vacuum branch at $r_{\rm ref}$. Evaluate $D_v,Z_v$
at $d_v$ and set
\begin{equation}
 H_v=D_v+Z_v,\qquad
 \mu=a+s-1=w-j>0,\qquad
 v_v=1+\frac{2\mu}{H_v+1},\qquad
 u_v=v_v+\sqrt{v_v^2-1}>1.
 \label{eq:fixedref-vacuum-witness}
\end{equation}
The witness in Eq.~\eqref{eq:amp-raw-broadcast} is
$V_v=\left(\begin{smallmatrix}v_v&\sqrt{v_v^2-1}\\
\sqrt{v_v^2-1}&v_v\end{smallmatrix}\right)$.
Its off-diagonal sign follows from $p_0<0<q_0$ at $r_{\rm ref}$.

\paragraph{Candidates with thermal noise.}
For $\theta=1$ include the vacuum candidate
$(\gamma,n)=(\sqrt{1+d_v},d_v)$, so $n_1(\gamma)=d_v$.
Numerical tests motivated the two remaining fixed choices
$\theta\in\{15/16,7/8\}$. Set $u=u_v^\theta$ and
$v(u)=(u+1/u)/2$. Define
\begin{align}
 A&=4au-u^2-1,&B_0&=1-u^2,&C&=4c_0u,\nonumber\\
 P_0&=-A^2+j(B_0^2+4ju^2),\nonumber\\
 P_1&=2jCB_0+4\sqrt{sq}\,AB_0,\nonumber\\
 P_2&=-2qA^2+j(C^2+8qu^2)+4\sqrt{sq}\,AC.
 \label{eq:fixedref-gain-polynomial}
\end{align}
Take the real roots of the quadratic or linear equation
\begin{equation}
 P_2\gamma^2+P_1\gamma+P_0=0.
 \label{eq:fixedref-algebraic-gain}
\end{equation}
For each root define
\begin{align}
 k&=j+2\gamma^2q,\nonumber\\
 n=n_\theta(\gamma)&=\frac{u^2+1-4\gamma^2b_0u+
             [(\gamma C+B_0)^2+4ku^2]/A}{4u}.
 \label{eq:fixedref-algebraic-noise}
\end{align}
Retain only roots satisfying
\begin{equation}
 \gamma\ge1,\qquad n\ge\gamma^2-1.
 \label{eq:fixedref-gain-guards}
\end{equation}
Here $k\ge 2\eta-1>0$ and $A=2u[2a-v(u)]>0$.
Indeed, $1<u\le u_v$ implies $v(u)\le v_v$, and $v_v<2a$
because $2Y-V_v$ is positive definite at the vacuum threshold
(its determinant is $2\kappa-1>0$).
The gain polynomial cannot vanish identically. If $j\ge0$,
$P_1<0$. If $j<0$, $P_0/(4u^2)$ is a downward quadratic
in $v(u)$ with discriminant $16j(a^2-s^2)<0$, so $P_0<0$.
Thus there are at most two roots per nonvacuum fraction.

To verify feasibility, substitute $c=\gamma c_0$, $b=\gamma^2b_0$
and $J=S-2xx^{\mathsf T}$ into Eq.~\eqref{eq:saturation-quartic-candidates}.
Then $B(u)=\gamma C+B_0$ and the equation $P(u)=0$ becomes
Eq.~\eqref{eq:fixedref-algebraic-gain} at fixed $u$. The corresponding
$n(u)$ is Eq.~\eqref{eq:fixedref-algebraic-noise}. The inequalities
$A>0$, $k>0$ and $n\ge\gamma^2-1$ therefore give the feasible
witness $V(u)$ proved in Appendix~\ref{app:saturation-reduction}.

The retained pairs, including the vacuum candidate, form a set
$\mathcal C_{\rm ref}(\eta,\nu)$ of size one to five. This proves
feasibility of the last row of Eq.~\eqref{eq:mainexplicitchoices}
and gives
\begin{equation}
 U_{\rm ref}(E)=
 \min_{(\gamma,n)\in\mathcal C_{\rm ref}}F_{r_{\rm ref},\,1-\gamma^2,\,n}(E).
 \label{eq:fixedref-explicit-bound}
\end{equation}
At infinite energy evaluate each candidate by
Eq.~\eqref{eq:unified-large-energy}, using the prescription just
below it when $\ell=0$. Since $\mathcal C_{\rm ref}$ is finite,
the limit commutes with its minimum and with the minimum over
the three rows of Eq.~\eqref{eq:mainexplicitchoices}.
\section{Uniform gap and low-noise asymptotics}
\label{app:thermal-gap}
\subsection{Proof of Theorem~\ref{thm:mainlownoise}}
\label{app:uniform-proof}
Fix $1/2<\eta<1$ and $0<\nu\le1$. We first reduce the problem to
a bound on a scalar limit. Proving strictness there also covers
$E=\infty$, where a limit of strict finite-energy bounds would give
only a weak inequality.

\subsubsection{Reduction to the infinite-energy gap}
We adapt the displacement argument of Sharma et al.~\cite[Theorem~26]{SWAT}
to both explicit extensions. For $\nu<\nu_{\rm AD}:=(2\eta-1)/[2(1-\eta)]$,
fix $\Phi=\Phi_{\eta,\nu}$ and take $\mathcal M$ to be either
the amplifier or the shear in Eq.~\eqref{eq:mainexplicitchoices}. In the isometric
dilation $A\to BGZ'$ of Fig.~\ref{fig:mainbounds}(a), the extension
delivers $BG$ to the receiver and $\Phi$ delivers $B$. For a finite-energy
input $\hat\rho$, let $\hat\omega_{BGZ'}$ be the dilation output. Then
\begin{align*}
 \Delta(\hat\rho)
 &:=I_c(\hat\rho,\mathcal M)-I_c(\hat\rho,\Phi)\\
 &=S(BG)_{\hat\omega}-S(Z')_{\hat\omega}
   -S(B)_{\hat\omega}+S(GZ')_{\hat\omega}
 =S(G|B)_{\hat\omega}+S(G|Z')_{\hat\omega}.
\end{align*}
Both conditional entropies are concave in the input by strong subadditivity.
Input displacements induce local output displacements, leaving both terms
unchanged. For $E_2>E_1$, the thermal state $\hat\tau_{E_2}$ is a Gaussian
mixture of displaced copies of $\hat\tau_{E_1}$ with mean squared
displacement $E_2-E_1$. Concavity applies directly to this continuous
ensemble. Indeed, for $X=B$ or $Z'$, the increase in $S(G|X)$ on
averaging equals the difference $\chi(GX)-\chi(X)$ of the ensemble's
Holevo informations, which is nonnegative by data processing. All
entropies are finite at finite energy.

Thus $\Delta(\hat\tau_E)$ is nondecreasing in $E$.
By Proposition~\ref{prop:mainunifiedconverse} and
Corollary~\ref{cor:mainexplicitbounds},
$I_{\rm th}(E)\le Q_E\le P_E\le I_c(\hat\tau_E,\mathcal M)$.
It follows that $\Delta(\hat\tau_E)$ bounds both capacity gaps.
Let $L_{\mathcal M}$ be $L_{\rm A}$ or $L_{\rm sym}$ in
Eqs.~\eqref{eq:explicit-amp-limit} and~\eqref{eq:simpleboundlimit},
using Eq.~\eqref{eq:explicit-amp-zero-signal} when $\ell=0$.
At fixed noise $Q_E$ and $P_E$ increase to their suprema $Q$ and $P$,
and $I_{\rm th}(E)$ converges to
$I_{\rm th}(\infty)=\log_2[\eta/(1-\eta)]-g(\nu)$~\cite{HW}.
Define $\Delta_\infty=L_{\mathcal M}-I_{\rm th}(\infty)$ for the
chosen extension. Passing to the limit in the weak inequalities gives
\begin{equation}
 \begin{aligned}
 0\le Q_E-I_{\rm th}(E)&\le P_E-I_{\rm th}(E)
     \le \Delta(\hat\tau_E)\le\Delta_\infty,\qquad 0\le E<\infty,\\
 0\le Q-I_{\rm th}(\infty)&\le P-I_{\rm th}(\infty)\le\Delta_\infty.
 \end{aligned}
 \label{eq:smallnoise-uniform}
\end{equation}
\noindent It remains to show that at least one of these two limits
satisfies $\Delta_\infty<\nu g((1-\eta)^2/(2\eta-1))$.

\subsubsection{Extension bounds outside the antidegradable region}
\label{app:noise-range}
Throughout this proof put $s=(1-\eta)/\eta$, $b=s^2/(1-s^2)$,
$G(t)=(\ln 2)g(t)$ and $\nu_{\rm AD}=(1-s)/(2s)$.
The target in nats is $\nu G(b)$. For $0<\nu<\nu_{\rm AD}$ we use
the amplifier at low noise, switching to the shear for part of the
range $s<1/5$ and for all $1/4\le\nu\le1$.

\paragraph{Amplifier identity.}
Let $h=1-s\nu$, $K=(1+s)/h\le2$, $v=2s\nu/(1-s)$, and
\[
 w=u_0/2=\frac{b\nu(1+\nu)h}{1-v},\qquad
 d=d_0=w+\frac{\sqrt{1+4w^2}-1}{2},\qquad
 q=K\nu d,\qquad x=\frac{dh}{1+sq}.
\]
Write $D_{\rm A}=(\ln 2)\Delta_\infty$ for the amplifier in
Eq.~\eqref{eq:smallnoise-uniform}. Substitution in
Eqs.~\eqref{eq:explicit-amp-invariants} and~\eqref{eq:explicit-amp-limit}
gives, with $k(t)=K(2-Kt)$,
\begin{equation}
 D_{\rm A}=G(x)+G(\nu)-G(x+\nu)
 -\int_0^1\ln\!\left(1+\frac{\nu x k(t)}{x+\nu+t}\right)dt .
 \label{eq:amplifier-uniform-exact}
\end{equation}
Indeed, put $z=d(1+\nu)^2/[h(1-q)]$ for $q\ne1$. The finite complementary
occupation is $\nu+z$ for $q<1$ and $-1-\nu-z$ for $q>1$.
Using $G(a)=1+\int_0^1\ln(a+t)\,dt$, changing $t$ to $1-t$ in
the second case, and applying
$(1-q)(\nu+z+t)/(1+sq)=x+\nu+t+\nu x k(t)$ proves the identity.
The singular case $q=1$ follows by continuity from
Eq.~\eqref{eq:explicit-amp-zero-signal}.

\paragraph{Amplifier for $s\ge1/5$ and $\nu\le1/4$.}
Use $C=2/(2+\nu)$, $p_0=1/2+\nu$, $P=(1+s)(3-s)/2$ and
\[
 H=2\ln(1/s)\frac{x/\nu-b}{x}
   =\frac{2\ln(1/s)}{(1-s)h}
     \left[\frac1{1+\nu}+s(2s-1)+\frac{s^2}{(1+s)(1+d)}\right].
\]
The equality uses $1/w-1/d=1/(1+d)$. We claim that
\begin{equation}
 \frac{D_{\rm A}}{\nu}-G(b)
 \le \ln\frac{1+xH}{1+xC}
 -\int_0^1\frac{x k(t)}{x+\nu+t+\nu x k(t)/2}\,dt,\qquad
 H\le C+\frac{P}{p_0}.
 \label{eq:amp-tangent}
\end{equation}
For the first inequality, divide the three entropies in
Eq.~\eqref{eq:amplifier-uniform-exact} by $\nu$ to obtain
$G(x/\nu)-\int_0^1\ln(1+x/(1+\nu t))dt$.
Convexity of the integrand gives a lower bound $\ln(1+xC)$ on
the integral. Jensen's inequality for the logarithm gives
$G(x/\nu)-G(b)\le\ln[1+(x/\nu-b)\ln(1+1/b)]=\ln(1+xH)$.
Finally use $\ln(1+a)\ge 2a/(2+a)$ for $a\ge0$.

Here and below we give polynomial sign checks by specifying the
substitutions and coefficient signs.
To check the second inequality, set $j=(1-s)/(1+s)$ and replace
$\ln(1/s)/(1-s)$ and $1/(1+d)$ in $H$ by the respective upper bounds
\[
 \frac{2}{1+s}\left(1+\frac{j^2}3+\frac{j^4}{5(1-j^2)}\right),
 \qquad\frac{1-v}{1-v+b\nu}.
\]
These follow from the series for $\operatorname{artanh} j$ and
$d\ge w\ge b\nu/(1-v)$. Denote the resulting expression by $\bar H$.
The denominator of $C+P/p_0-\bar H$ can be taken to be
$15s(1+\nu)(2+\nu)(1+2\nu)(1+s)^3h[1-s^2-s(s+2)\nu]>0$.
In its numerator substitute
$\nu=mY/(1+Y)$, then $s=(a_0+a_1 X)/(1+X)$ with $X,Y\ge0$.
After clearing positive denominators the two expansions have
\[
\begin{array}{c|c|c}
 (a_0,a_1,m)&\text{bidegree in }(X,Y)&\text{nonzero coefficients, all positive}\\ \hline
 (1/5,2/3,1/4)&(9,4)&50\\
 (2/3,1,(1-s)/(2s))&(12,4)&64
\end{array}
\]
with boundary values obtained by continuity. In both cases expand
after the first substitution and clear its denominator to degree four
in $Y$ before making the second substitution.

If $\nu xK^2\le2$, the integrand in Eq.~\eqref{eq:amp-tangent}
is convex (its affine denominator is nondecreasing).
Its midpoint value is at least $T=Px/[p_0+x(1+\nu P/2)]$,
since $k(1/2)\ge P$. For $0<T<2$,
$e^T-1>T/(1-T/3)$, as follows by differentiating
$T-\ln[(3+2T)/(3-T)]$ and checking the endpoints.
Since $1+\nu P/2-Cp_0\le P/3$ for $P\ge42/25$ and $\nu\le1/4$,
\[
 e^T-1>\frac{Px}{p_0(1+xC)}\ge\frac{1+xH}{1+xC}-1 .
\]
This proves strictness.

If $\nu xK^2>2$, then $x>1/(2\nu)\ge2$ and $s>3/5$.
Indeed $s\le3/5$ would give $w\le45/64$ and $x\le d\le2w<2$.
The denominator in the integral now decreases, so the integral is at least
\[
 \frac{Px}{\nu+x(1+\nu K)}
 \ge M:=\frac{P}{1+2\nu+2\nu^2}.
\]
We have $1/x\ge s(1+s)\nu/h^2\ge J:=24\nu/[25(1-3\nu/5)^2]$.
Put $M_0=(19/10)/(1+2\nu+2\nu^2)<M$. Then
\[
 p_0(C+J)\sum_{i=0}^{3}\frac{M_0^i}{(i+1)!}>1+2\nu+2\nu^2 .
\]
Indeed the difference has a positive denominator and a degree-11
numerator with all 12 coefficients positive under $\nu=1/[4(1+X)]$.
The exponential series gives $e^M-1>P/[p_0(C+1/x)]$.
Thus Eq.~\eqref{eq:amp-tangent} is strictly negative in this case too.

\paragraph{Small $s$ and $\nu\le1/4$.}
For $s\le1/5$ write $L=\ln(1/s)$. First take $\nu\le s(1-s)/5$.
Here $v\le2s^2/5$, $\nu\le0.032$, $w<0.045\nu$,
$d<0.046\nu$ and $q<0.002$. Hence $z=d(1+\nu)^2/[h(1-q)]<0.051\nu$.
From the amplifier formulas,
\[
 z-x\ge \frac{2(1+s)\nu d}{h(1-q)},\qquad
 \ln\frac{1+sq}{1-q}\le\frac{1+s}{2}(z-x),\qquad
 \frac{x-b\nu}{\nu d}\le A:=1+s+\frac{2s^2}{1-s}+b .
\]
The first estimate follows from $(1+\nu)^2-h^2\ge2(1+s)\nu$.
The last uses $x\le d$, $1/w-1/d=1/(1+d)$ and $(1+\nu)h\ge1$.
As in Eq.~\eqref{eq:amp-tangent},
$G(x)+G(\nu)-G(x+\nu)\le\nu G(x/\nu)\le\nu G(b)+2L(x-b\nu)$.
Subtracting $G(\nu+z)-G(\nu+x)\ge(z-x)G'(\nu+z)$ gives
\[
 \frac{D_{\rm A}-\nu G(b)}{z-x}
 \le\frac{1+s}{2}+\frac{A L}{1+s}-\ln(1+1/(\nu+z))<0.
\]
Indeed $A/(1+s)-1\le 3.2s^2$, $3.2s^2L\le3.2\ln(5)/25$,
and $\nu+z\le1.051s/5$.

We next use the symmetric shear in
Eq.~\eqref{eq:mainsymparameters}. Define
\[
 c_{\rm s}=\frac{1-\sqrt{1-s^2}}2,\qquad
 y=\frac{B_{\rm s}-1}{2},\qquad z_{\rm s}=\frac{\mu_{\rm s}-1}{2}.
\]
Its uniform gap in nats is
$D_{\rm s}=2G(z_{\rm s})-G(y)+G(\nu)$ by
Eq.~\eqref{eq:simpleboundlimit}. Direct substitution gives
\begin{equation}
 z_{\rm s}(1+z_{\rm s})=c_{\rm s}y(1+y)=\delta(y-\nu),
 \qquad \delta=(\sqrt{1+\nu}-\sqrt\nu)^2 ,
 \label{eq:shear-gap-identity}
\end{equation}
where $y$ is the smaller root. Suppose $s(1-s)/5\le\nu\le1/4$
and $s\le1/5$. With $R=21/20$ we have $\nu\le y\le R\nu$.
Indeed $c_{\rm s}\le0.26s^2$, $\delta^{-1}<2.62$ and
$c_{\rm s}\delta^{-1}R(1+R/4)<R-1$. Since
$c_{\rm s}\le b/4$, $z_{\rm s}\le y$, we have
\[
 s^2\nu/4\le z_{\rm s}\le b R\nu(1+R\nu)/4 <0.004 .
\]
Concavity of $\ln(1+t)$ and
$\ln(1+1/\nu)=4\operatorname{artanh}\delta\ge4\delta$ give
$G(y)-G(\nu)\ge(y-\nu)G'(y)\ge4z_{\rm s}/R$.
Using $G(t)\le t(1-\ln t+t/2)$ yields
\[
 \frac{D_{\rm s}}{b\nu}
 \le\frac{R(1+R\nu)}4\left(4L+2\ln(1/\nu)+1\right)
 <2L+\frac{24}{25}\le\frac{G(b)}b .
\]
For the strict inequality the middle expression is convex in $\nu$
on $[4s/25,1/4]$. At the two endpoints it is bounded respectively
by $0.272(6L+4.67)$ and $0.332(4L+3.78)$, and $L\ge\ln 5$.
This completes the non-antidegradable case up to $\nu=1/4$.

\paragraph{Symmetric shear for $1/4\le\nu\le1$.}
The shear alone suffices outside the antidegradable
region. We show that at fixed $\nu$ it is enough to check the end of
the shear branch. Put
\[
 r=\sqrt{\frac{\nu}{1+\nu}},\quad \gamma=\nu\delta=\frac{r^2}{(1+r)^2},
 \quad p=\frac{y-\nu}{\nu},\quad
 x=1+rp,\quad k_0=1-r,\quad t=\frac{k_0^2p}{x^2}.
\]
Here $r$ is a scalar parameter, unrelated to the extension squeezing.
Equation~\eqref{eq:shear-gap-identity} gives $z_{\rm s}(1+z_{\rm s})=\gamma p$
and $b=4t/(1-t)^2$ since $t=c_{\rm s}/(1-c_{\rm s})$.
Here $c_{\rm s}=\delta p/[(1+p)(1+\nu(1+p))]$ increases for
$0\le p\le1$. At $p=1$ the corresponding $s$ equals $1/(1+2\nu)$.
The smaller root therefore satisfies $0<p<1$.
Set
\[
 F(p)=2G(z_{\rm s})-G(\nu(1+p))+G(\nu)-\nu G(b).
\]
We prove $F(p)/p\le F(1)<0$.

\emph{Monotonicity.}
Writing $z=z_{\rm s}$ and $J(a)=\ln(1+1/a)$, differentiation at
fixed $\nu$ gives $pF'(p)-F(p)=-A+B+C_1$ with
\begin{align*}
 A&=2\left[\ln(1+z)+\frac{z^2J(z)}{1+2z}\right],\\
 B&=(1+\nu)\ln(1+r^2p)-\nu\ln(1+p),\\
 C_1&=\nu\left[\ln(1+b)+\frac{2b(rp-t)}{x(1-t)}J(b)\right].
\end{align*}
With $X_0=2(1-r^2)/x^2$ and
$a_0=4(1-r^2)(r-k_0^2/x^2)/x^3$ the estimates we need are
\[
 \frac{A}{2\gamma p}\le1+p\left(\frac1{12}+\gamma\ln(1/p)\right),
 \quad \frac{B}{2\gamma p}>\frac p4,\quad
 \frac{C_1}{2\gamma p}\ge X_0+p a_0 J(b),\qquad a_0\ge\gamma .
\]
For the first, put $J_0=\ln(1/(\gamma p))>3/2$.
Use $\ln(1+z)\le z-z^2/2+z^3/3$ and $J(z)\le J_0+2z$ to get
$A/2\le\gamma p+(\gamma p)^2(J_0-3/2)$.
After subtraction, the slack is at least
$z^3[2(J_0-1)/(1+2z)+(2+z)(J_0-3/2)-1/3]>0$.
Now $\gamma(\ln(1/\gamma)-3/2)\le e^{-5/2}<1/12$.
For $B$, integrate $B'(u)=r^2u/[(1+u)(1+r^2u)]$.
Jensen's inequality with density $2u/p^2$ on $[0,p]$ gives
$B/(2\gamma p)\ge p(1+r)^2/[4(1+2p/3)(1+2r^2p/3)]>p/4$.
For $C_1$, use $\ln(1+b)=4\operatorname{artanh}t\ge4t$ and
$b\ge4t$. The minimum of $a_0$ occurs at $x=1$ or $1+r$ since the
sign of its derivative is that of $5k_0^2-3rx^2$.
Using $4/9<r<5/7$, at $x=1$ we have $a_0>22/81>\gamma$.
At $x=1+r$ use $k_0^2/(1+r)^2<3r/8$ to get
$a_0\ge5(1-r)r/[2(1+r)^2]\ge\gamma$.

If $x<2k_0$, then $X_0>(1+r)/[2(1-r)]>1.3$ whereas
$A/(2\gamma p)<1.16$. Otherwise,
\[
 J(b)=\ln(1/p)+2\ln\frac{x(1+t)}{2k_0}
 \ge\ln(1/p)+4\frac{x-2k_0}{x+2k_0}.
\]
It suffices to show $X_0-1+p/6+4p a_0(x-2k_0)/(x+2k_0)>0$.
Multiplying by $x^5(x+2k_0)$ gives the polynomial
\[
 V=[2(1-r^2)x^3-(1-p/6)x^5](x+2k_0)
       +16p(1-r^2)(rx^2-k_0^2)(x-2k_0).
\]
Substitute $p=Y/(1+Y)$ and multiply by $(1+Y)^7$.
The constant term is $(1-2r^2)(3-2r)\ge0$ on the physical range.
In the remaining coefficients substitute $r=(2/5+17X/24)/(1+X)$
and multiply by $(1+X)^6$. All 49 coefficients of
$X^iY^j$ with $0\le i\le6$, $1\le j\le7$ are positive by expansion,
the smallest being $4795/124416$. This proves $pF'(p)-F(p)>0$.

\emph{Endpoint.}
At $p=1$ we have $b=1/[4\nu(1+\nu)]$.
As a function of $\gamma=z(1+z)$, $2G(z)$ is concave.
Its tangent at $z=1/9$ gives $F(1)\le H_1(\nu)$ with
\[
 H_1(\nu)=2G(1/9)+\beta(\gamma-10/81)
          -G(2\nu)+G(\nu)-\nu G(1/[4\nu(1+\nu)]),
 \qquad \beta=\frac{18\ln10}{11}.
\]
Direct differentiation yields
\[
 \frac{r^2 H_1''(\nu)}{(1-r^2)^3}
 =\frac{2+r^2}{1+r^2}-r^2\ln(1+2\nu)
    -\frac{\beta r(3+r)}{2(1+r)^3}
 \ge\frac53-\frac{11}{20}-\frac{19}{10}\frac{15}{4}\frac4{27}
 =\frac{11}{180}.
\]
Here $r^2\le1/2$, $\ln3<1.1$, $\beta<3.8$ and
$r/(1+r)^3\le4/27$. Both endpoints are negative,
$H_1(1/4)<-0.021$ and $H_1(1)<-0.011$,
so convexity proves the claim. The logarithm series given below
suffices to verify the endpoint inequalities.
Together the preceding cases establish $\Delta_\infty<\nu g(b)$
for at least one explicit extension whenever $0<\nu<\nu_{\rm AD}$
and $\nu\le1$. Equation~\eqref{eq:smallnoise-uniform} now gives
the strict bound at all energies, including $E=\infty$.

\subsubsection{Antidegradable channels}
For $\nu\ge\nu_{\rm AD}$ both capacities vanish. The complement is
degradable, so its coherent information $-I_{\rm th}(E)$ is nondecreasing
in $E$ by concavity and displacement covariance~\cite{WQ,SWAT}.
Thus both gaps attain their maximum at $E=\infty$, where
\[
 (\ln 2)[Q-I_{\rm th}(\infty)]=(\ln 2)[P-I_{\rm th}(\infty)]
 =G(\nu)+\ln s .
\]
The excess over the proposed bound, in nats, is
\begin{equation}
 f_s(\nu)=G(\nu)+\ln s-\nu G(b) .
 \label{eq:raw-gap-test}
\end{equation}
If $f_s(\nu)<0$, the bound is strict even at $E=\infty$.
If $f_s(\nu)>0$, it fails also at sufficiently large finite energy.
If $f_s(\nu)=0$, equality occurs only at $E=\infty$, because
$-I_{\rm th}(E)$ is analytic on $E>0$, vanishes at $E=0$ and has a
positive limit. Indeed $G(\nu)>\ln(1+2\nu)$ by differentiation.

To show $f_s(\nu)<0$ for $\nu\le1$, use $G(b)=-\ln(1-s^2)+2b\ln(1/s)\ge
B(s):=-\ln(1-s^2)+4s^2/(1+s)^2$.
For $s\ge3/7$, $4s^2/(1+s)^2>\ln(1+s)$ by checking the left
endpoint and differentiating. Thus $G(b)>-\ln(1-s)$, which suffices
even for unrestricted $\nu$, since
\[
 \max_{\nu>0}f_s(\nu)=\ln\frac{s}{1-\exp[-G(b)]}.
\]
For $s\le3/7$, $B(s)\le B(3/7)<\ln2$, so $G(\nu)-\nu B(s)$
increases through $\nu=1$. Hence
$f_s(\nu)\le\ln[4s(1-s^2)]-4s^2/(1+s)^2<0$.
The last expression increases up to $3/7$ since its derivative
times $s$ equals $1-2s^2/(1-s^2)-8s^2/(1+s)^3>0$ there,
and its endpoint value is $\ln(480/343)-9/25<0$.
Hence the unconstrained gap is strictly below the target throughout
the stated antidegradable range, including $\nu=\nu_{\rm AD}$ when
$\nu_{\rm AD}\le1$. This completes the proof of
Theorem~\ref{thm:mainlownoise}.

\subsection{Range of the uniform bound beyond one bath photon}
\label{app:range-scope}
For $\nu>1$ Eq.~\eqref{eq:mainuniformgap} need not hold.
For instance, at $\eta=0.744$ and $\nu=1.534$ the channel is
antidegradable and Eq.~\eqref{eq:raw-gap-test} gives $f_s(\nu)>0$.
Here replacing $I_{\rm th}$ by its positive part removes the gap.

The bound can also fail with positive thermal coherent information.
Take $(\eta,\nu,E)=(0.999,340,1)$.
Alternating a thermal input of mean photon number two with vacuum gives
$Q_{E=1}\ge I_{\rm th}(2)/2$ by additivity of coherent information on product inputs.
The balanced two-mode implementation of Ref.~\cite{NPJ} gives
the same rate with one photon on average in each mode. We find
\[
 I_{\rm th}(1)>0.00949,\qquad
 Q_{E=1}-I_{\rm th}(1)\ge\tfrac12 I_{\rm th}(2)-I_{\rm th}(1)
 >0.01109>0.00729>\nu g(b).
\]
Using Eq.~\eqref{eq:methods-thermal-benchmark}, we enclosed
$D_E$ between adjacent multiples of $10^{-32}$ by
integer squaring. After reducing logarithm arguments to $1\le u\le2$
by powers of two, we used $t=(u-1)/(u+1)$ and the rational bounds
$0\le\ln u-2\sum_{j=0}^{23}t^{2j+1}/(2j+1)
\le 2t^{49}/[49(1-t^2)]$.

\subsection{Thermal expansion and proof of Corollary~\ref{cor:mainlownoise}}
\label{app:thermal-expansion}
Fix $1/2<\eta<1$ and take $\nu\to0^+$. With
$\alpha_{\eta,E}$ and $Q_0(E)$ as in Corollary~\ref{cor:mainlownoise},
abbreviate
\begin{equation}
 k=2\eta-1,\quad a=\alpha_{\eta,E},\quad
 b=(1-\eta)^2/k,\quad c=a-(1-\eta),\quad Q_0=Q_0(E).
 \label{eq:smallnoise-coefficients}
\end{equation}

\paragraph{Fixed positive energy.}
The $q$ block of the environment covariance is
$(2E+1)x_0x_0^{\mathsf T}+Y_0$ from Eq.~\eqref{eq:methods-initial-matrices}.
The absolute eigenvalues of its product with $\diag(1,-1)$ are
$2n_\pm+1$ from Eq.~\eqref{eq:methods-thermal-benchmark}. Expanding
$D_E$ at $\nu=0$ gives
\[
 n_+=(1-\eta)E+c\nu+O_{\eta,E}(\nu^2),\qquad
 n_-=a\nu+O_{\eta,E}(\nu^2).
\]
The first occupation has a positive limit when $E>0$. The second
is the only source of a logarithmic term. Using
$g'(x)=\log_2[(1+x)/x]$ for $x>0$ and
$g(x)=x\log_2(1/x)+x/\ln2+O(x^2)$ as $x\to0^+$ gives
\begin{align}
 I_{\rm th}(E)
 &=Q_0-a\nu\log_2(1/\nu)+B_{\eta,E}\nu
       +O_{\eta,E}\!\left(\nu^2\log(1/\nu)\right),
 \label{eq:thermal-noise-expansion}\\
 B_{\eta,E}
 &=(1-\eta)g'(\eta E)-c g'((1-\eta)E)
       +a\log_2a-\frac{a}{\ln2}.\nonumber
\end{align}
For $E=\infty$, the identity $I_{\rm th}(\infty)=Q_0(\infty)-g(\nu)$
gives the same leading term with $a=1$ directly. Applying
$0\le C_E-I_{\rm th}(E)<\nu g(b)$ in each case proves
Eq.~\eqref{eq:mainlownoise} without any uniformity assumption on the
finite-energy expansion.

\subsection{Low-noise coefficients for the extension bounds}
\label{app:small-noise-comparisons}
\paragraph{Explicit amplifier at fixed energy.}
For each fixed $E>0$ and sufficiently small $\nu$, the first row of
Eq.~\eqref{eq:mainexplicitchoices} gives a sharper linear coefficient
than Theorem~\ref{thm:mainlownoise} [Fig.~\ref{fig:low-noise-numerics}(a)]. With the notation of
Eq.~\eqref{eq:smallnoise-coefficients} and binary entropy $h_2$, we find
\begin{align}
 F_{\rm A}(E)-I_{\rm th}(E)
 &=J_{\eta,E}\nu+O_{\eta,E}\!\left(\nu^2\log(1/\nu)\right),
 \label{eq:smallnoise-bracket}\\
 J_{\eta,E}
 &=(a+b)\log_2(a+b)-a\log_2a-b\log_2b
   =(a+b)h_2\!\left(\frac{b}{a+b}\right).
 \label{eq:smallnoise-linear-gap}
\end{align}
For the amplifier bound, the parameters of
Eq.~\eqref{eq:explicit-amp-invariants} satisfy
\[
 d_0=b\nu+O_\eta(\nu^2),\quad
 \kappa=\eta+O_\eta(\nu^2),\quad
 D=\eta+2\eta b\nu+O_\eta(\nu^2),\quad
 T=1-\eta+\frac{2(1-\eta)\eta^2}{k}\nu+O_\eta(\nu^2).
\]
Substitution in the quadratic spectral formula
\eqref{eq:explicit-amp-finite-spectra} gives, respectively, the
receiver and complementary occupations
\begin{align}
 \text{Receiver}:\;&\eta E+(1-\eta)\nu+O_{\eta,E}(\nu^2),\
       b\nu+O_{\eta,E}(\nu^2),\ 0,\nonumber\\
 \text{Complement}:\;&(1-\eta)E+c\nu+O_{\eta,E}(\nu^2),\
       (a+b)\nu+O_{\eta,E}(\nu^2).
 \label{eq:smallnoise-spectra}
\end{align}
The occupations with positive limits agree through first order
with those of the physical channel, leaving
\[
 F_{\rm A}-I_{\rm th}
 =g(b\nu)-g((a+b)\nu)+g(a\nu)
    +O_{\eta,E}(\nu^2\log(1/\nu)).
\]
The logarithmic terms cancel, yielding
Eqs.~\eqref{eq:smallnoise-bracket} and~\eqref{eq:smallnoise-linear-gap}.
The spectral roots separated by a positive gap at $\nu=0$ are analytic
in $\nu$, which justifies the stated remainders at fixed $\eta,E$.
At fixed $b>0$, the derivative of $J_{\eta,E}$ with respect to $a$ is
$\log_2(1+b/a)>0$. Since $0<a<1$ and the value at $a=1$ is $g(b)$,
we have $0<J_{\eta,E}<g(b)$.

Since $I_{\rm th}(E)\le C_E\le F_{\rm A}(E)$, the normalized residual
$[C_E-Q_0+a\nu\log_2(1/\nu)]/\nu$ lies between $B_{\eta,E}$ and
$B_{\eta,E}+J_{\eta,E}$ up to $o(1)$. For $\eta>\eta_\varphi$ and
$E>E_\varphi(\eta)$, Theorem~\ref{thm:exact} fixes the quantum
limit at $B_{\eta,E}$. These bounds leave the private coefficient
undetermined.

\paragraph{Optimizing the squeezing in the family of Mele et al.}
We expand Eq.~\eqref{eq:methods-mele-choices} at fixed transmissivity,
writing $T_r$ for $T$ in Eq.~\eqref{eq:meleeffective} to display its
dependence on the squeezing.
As $\kappa>1/2$, $n_R\le n_C\le\nu$ and $\lambda T_r\le\nu$.
These imply $\lambda\sinh^2r=O_\eta(\nu)$ uniformly over the
admissible branch. When $|\tanh r|\ge2\sqrt{\eta\nu/(1+\nu)}$,
$T_r\ge(1+\nu)\sinh^2r/4$. Otherwise
$\sinh^2r=O_\eta(\nu)$ directly. Consequently,
\[
 \kappa=\eta+O_\eta(\nu),\qquad
 n_R=\frac{(1-\eta)^2}{\eta^2}n_C+O_\eta(\nu^2)
\]
uniformly. The small receiver and complementary occupations are
$\eta(1+E)n_R/(1+\eta E)+O_{\eta,E}(\nu^2)$ and
$(1-\eta)(1+E)n_C/(1+(1-\eta)E)+O_{\eta,E}(\nu^2)$.
The large occupations contribute only $O_{\eta,E}(\nu)$ changes.
Writing $n_C=t\nu$, $0\le t\le1$, and using boundedness of
$t\log t$, the greatest possible logarithmic penalty has coefficient
\begin{equation}
 a_{\rm M}
 =\frac{(1-\eta)k(1+E)^2}
 {\eta(1+(1-\eta)E)(1+\eta E)}
 =a\,\frac{k(1+E)}{\eta(1+\eta E)}<a.
 \label{eq:smallnoise-mele-coefficient}
\end{equation}
In fact $F_{\rm M}(E;r)-I_{\rm th}(E)
=(a-t a_{\rm M})\nu\log_2(1/\nu)+O_{\eta,E}(\nu)$ uniformly in admissible $r$.
Every fixed $r>0$ gives $\lambda=O_{\eta,r}(\nu)$ and $t=1+O_{\eta,r}(\nu)$
as $\nu\to0^+$, attaining the optimal coefficient $a-a_{\rm M}$.
Thus for fixed $0<E<\infty$,
\[
 \frac{U_{\rm M}(E)-I_{\rm th}(E)}{\nu}
 =\frac{(1-\eta)^2(1+E)}{\eta(1+\eta E)}
   \log_2\frac1\nu+O_{\eta,E}(1).
\]
For $r_\nu$, $T_{r_\nu}=\nu(2-\sqrt\eta)^2+O_\eta(\nu^2)$, so
Eq.~\eqref{eq:melebalancerelation} gives
\[
 \lambda=\lambda_0+O_\eta(\nu),\quad
 \lambda_0=\frac{(1-\eta)^2}{\eta(2-\sqrt\eta)^2+(1-\eta)^2},
 \qquad t=1-\lambda_0+O_\eta(\nu).
\]
Thus the explicit choice has a larger gap coefficient
$a-(1-\lambda_0)a_{\rm M}$, with the same logarithmic order.

\paragraph{Unconstrained comparison.}
The explicit amplifier also quantifies the gap at infinite energy.
Its small occupations are $b\nu+O_\eta(\nu^2)$ and
$(1+b)\nu+O_\eta(\nu^2)$, and
$\log_2[\kappa/(1-\kappa)]
=\log_2(\eta/(1-\eta))+O_\eta(\nu^2)$. Therefore
\begin{equation}
 L_{\rm A}
 =\log_2\frac{\eta}{1-\eta}-g(\nu)
       +g(b)\nu+O_\eta\!\left(\nu^2\log(1/\nu)\right).
 \label{eq:amplifier-unconstrained-comparison}
\end{equation}
For Fig.~\ref{fig:mainlownoise}(b), we substitute
$n_R=(1-\eta)^2n_C/\eta^2+O_\eta(\nu^2)$ into the bound of
Mele et al.~\cite[Eq.~(S177)]{Mele}, reproduced in Eq.~\eqref{eq:melepublishedbound}.
Since $\kappa=\eta+O_\eta(\nu)$ uniformly, the logarithm changes by
$O_\eta(\nu)$. The entropy difference contributes
$-t(k/\eta^2)\nu\log_2(1/\nu)+O_\eta(\nu)$, and any fixed $r>0$
again realizes $t=1+O_{\eta,r}(\nu)$.
Thus the coefficient of $\log_2(1/\nu)$ in the optimized gap divided by $\nu$
is $1-k/\eta^2=[(1-\eta)/\eta]^2$, giving $1/16$ at $\eta=4/5$.
The direct FKG bound~\cite{FKG} has coefficient $2(1-\eta)$, since
its gap is $g(\nu)+g((1-\eta)\nu)-g(\eta\nu)$.
\section{Reference bounds and certified comparisons}
\label{app:benchmark}

\subsection{The extension of Mele et al.}
\label{app:melesummary}
\begin{figure}[htbp]
 \centering
 \includegraphics[width=0.75\textwidth]{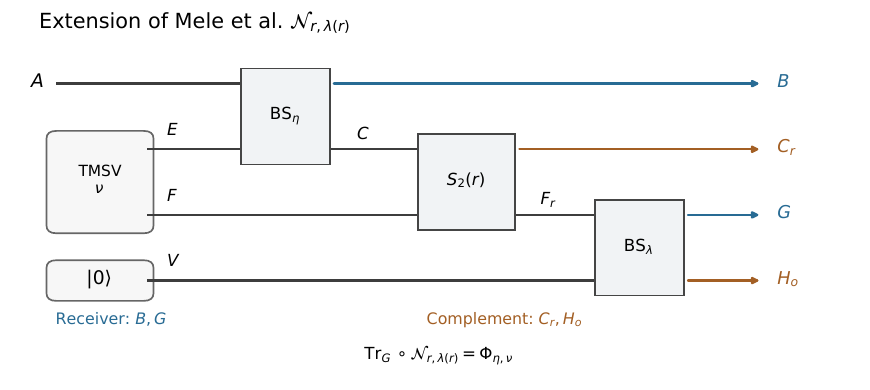}
 \caption{The construction of Mele et al.~\cite[Supplement~VI]{Mele}.
 The receiver keeps $BG$. The complement consists of $C_r$ and
 $H_o$ (called $H$ in Ref.~\cite{Mele}). The last splitter uses
 Eq.~\eqref{eq:melebalanceroot}.}
 \label{fig:meleconstruction}
\end{figure}

Figure~\ref{fig:meleconstruction} uses the notation of
Mele et al.~\cite[Supplement~VI]{Mele}. Identify their $C,F$ with
$C_0,H_0$ in Fig.~\ref{fig:mainbounds}(a). For $h=\cosh r$ and
$j=-\sinh r$ with $r\ge0$, the remaining transformations are
\begin{align}
 \hat a_{C_r}&=h\hat a_C+j\hat a_F^\dagger,
 &\hat a_{F_r}&=j\hat a_C^\dagger+h\hat a_F,\nonumber\\
 \hat a_G&=\sqrt\lambda\,\hat a_{F_r}+\sqrt{1-\lambda}\,\hat a_V,
 &\hat a_{H_o}&=-\sqrt{1-\lambda}\,\hat a_{F_r}+\sqrt\lambda\,\hat a_V.
 \label{eq:meledilation}
\end{align}
With $V$ in vacuum this is Eq.~\eqref{eq:mainunifiedprimitive}
at $n=\lambda$, up to an unused vacuum purifier on the receiver side.

\paragraph{Balance root and entropy formulas.}
Gaussian output unitaries give the effective parameters
\begin{align}
 T&=(h\sqrt{\eta\nu}+j\sqrt{\nu+1})^2,
 &\kappa&=\eta-(1-\eta)\lambda j^2,\nonumber\\
 n_R&=\lambda T/\kappa,
 &n_C&=\nu(1-\lambda)/(1+\lambda j^2).
 \label{eq:meleeffective}
\end{align}
The compared branch has $T>0$, $0<\lambda<1$, $\kappa>1/2$, and
\begin{equation}
 \kappa^2n_R(n_R+1)=(1-\kappa)^2n_C(n_C+1).
 \label{eq:melebalancerelation}
\end{equation}
Its explicit root is
\begin{equation}
 \lambda(r)=\frac{2A_0}{A_1+\sqrt{A_1^2+4A_2A_0}},
 \label{eq:melebalanceroot}
\end{equation}
where $A_0=(1-\eta)^2\nu(\nu+1)$,
$A_1=\eta T+(1-\eta)^2\nu(2\nu+1-j^2)$, and
$A_2=(T-(1-\eta)\nu)(T+(1-\eta)\nu-(1-\eta)j^2)$.
Let $\mathcal A_{\eta,\nu}$ denote the parameters satisfying these
physical tests, $A_1>0$, and a positive discriminant, including continuous
boundary limits when taking infima. The splitter is fixed by $r$ on this
branch.

Mele et al.~\cite{Mele} establish degradability and thermal-input optimality.
For mean input energy $E$, put $\bar\nu=n_R+n_C$. The receiver and
complement have canonical covariance parameters
\begin{align}
 a_R&=1+2\kappa E+2(1-\kappa)\bar\nu,
 &b_R&=1+2n_R,
 &c_R^2&=4(1-\kappa)n_R(\bar\nu+1),\nonumber\\
 a_C&=1+2(1-\kappa)E+2\kappa\bar\nu,
 &b_C&=1+2n_C,
 &c_C^2&=4\kappa n_C(\bar\nu+1).
 \label{eq:melefiniteparameters}
\end{align}
For $X=R,C$, let
$s_{X,\pm}=[\sqrt{(a_X+b_X)^2-4c_X^2}\pm(a_X-b_X)]/2$.
The entropy difference is
\begin{equation}
 F_{\rm M}(E;r)=
 \sum_{\pm}\left[g\!\left(\frac{s_{R,\pm}-1}{2}\right)
                -g\!\left(\frac{s_{C,\pm}-1}{2}\right)\right],
 \label{eq:melefiniteentropy}
\end{equation}
so the proof in Ref.~\cite[Eqs.~(S185)--(S190)]{Mele} at fixed
energy gives the bound we evaluate in Fig.~\ref{fig:mainbounds}(b),
\begin{equation}
 Q_E\le P_E\le U_{\rm M}(E)
 =\inf_{r\in\mathcal A_{\eta,\nu}}F_{\rm M}(E;r).
 \label{eq:melefinitebound}
\end{equation}
Panel (c) uses the unconstrained bound~\cite[Eq.~(S177)]{Mele},
obtained by taking the limit for each $r$ before minimizing,
\begin{equation}
 U_{\rm M}(\infty)=\inf_{r\in\mathcal A_{\eta,\nu}}
 \left[\log_2\frac\kappa{1-\kappa}+g(n_R)-g(n_C)\right].
 \label{eq:melepublishedbound}
\end{equation}
Indeed $s_{X,-}\to b_X$ and $s_{X,+}\sim a_X$ for $X=R,C$.
Each admissible $r$ gives a member of our family, so its infimum
$U_{\rm LA}(E)$ is at most $U_{\rm M}(E)$. The same inclusion holds
at $E=\infty$ with this order of limits.

\paragraph{Admissibility of the explicit choice.}
The choice $r_\nu=2\operatorname{arsinh}\sqrt\nu$ in
Fig.~\ref{fig:low-noise-numerics} is admissible at $\eta=4/5$ for
$0<\nu\le1$. At this squeezing, Eq.~\eqref{eq:meleeffective} gives
$T/\nu=[2-\sqrt\eta+2(1-\sqrt\eta)\nu]^2>(1.1+0.2\nu)^2$,
so the coefficients in Eq.~\eqref{eq:melebalanceroot} satisfy
$A_2>0$, $A_1>0.76\nu$ and $A_0\le0.08\nu$, giving
$0<\lambda<0.106$ and $\kappa>0.63$.

\subsection{Gap benchmarks in Fig.~\ref{fig:mainlownoise}}
\label{app:figone-benchmarks}
In panel (a) we compare bounds on $Q_E-[I_{\rm th}(E)]_+$.
Taking positive parts cannot increase the difference between the
data-processing and thermal bounds of Sharma et al.\
\cite[Theorems~16 and~26]{SWAT}. Their constant $1/\ln2$ equals our
$\nu g(b)$ on the dashed curve $\nu=1/[g(b)\ln 2]$, with
$b=(1-\eta)^2/(2\eta-1)$.

Throughout the range of Theorem~\ref{thm:mainlownoise}, our bound
is strictly smaller for $\eta>\eta_{\rm AD}$. Indeed, $b$ decreases
with $\eta$, so $b<1/[4\nu(1+\nu)]$ there. Using
$\ln(1+x)\le\sqrt{x}$ for $x>0$ on both terms of
$g(b)\ln 2=\ln(1+b)+b\ln(1+1/b)$ gives
$\nu g(b)\ln 2\le2\nu\sqrt b<\sqrt{\nu/(1+\nu)}<1$.
Thus the crossing lies in the antidegradable region.

In panel (b), $I_{\rm th}(\infty)=2-g(\nu)$ at $\eta=4/5$.
Before division by $\nu$, the inset gap is $2g(\nu)$ for
Rosati et al.~\cite{RMG}. For data processing, FKG and
PLOB~\cite{NAJ,FKG,PLOB}, respectively, the gaps are
\[
 \nu\log_2(1+1/\nu)+\log_2(1-\nu/4),\qquad
 g(\nu)+g(\nu/5)-g(4\nu/5),\qquad
 (1+\nu)\log_2(5/4).
\]

\subsection{Exact evaluation of the optimized data-processing bound}
\label{app:endpoint-proof}
Noh, Albert and Jiang~\cite[Theorem~12]{NAJ} observed numerically that
an endpoint minimizes their finite-energy data-processing bound.
We prove this reduction for the gray curve in Fig.~\ref{fig:mainbounds}(b).
Set $M=(1-\eta)\nu$ and $t=\eta-M$. Amplification of gain $\eta/t$
followed by pure loss of transmissivity $t$ gives the normalization
$U_{\rm DP}=\log_2[t/(1-t)]$ for $\eta>\eta_{\rm AD}$~\cite{NAJ}.
The finite-energy endpoints are
\begin{align}
 U_{{\rm DP},1}(E)&=[g(pE)-g((1-p)E)]_+,
 &p&=\eta/(1+M),\label{eq:dpone}\\
 U_{{\rm DP},2}(E)&=[g(M_E)-g((t^{-1}-1)M_E)]_+,
 &M_E&=\eta E+M.\label{eq:dptwo}
\end{align}

\paragraph{Endpoint reduction.}
For $\eta_{\rm AD}<\eta<1$, $\nu>0$ and $E>0$, set
$a=(1-\eta)(1+\nu)$ and $d=\eta(1+E)$.
Equations~(40) and (41) of Ref.~\cite{NAJ} minimize $F(x)=g(x)-g(y)$ over
$1\le G_1\le1+(1-\eta)\nu$, where
\[
 x=\frac{d+a}{G_1}-1,\qquad
 y=R(x)x,\qquad R(x)=\frac{a}{G_1-a}=\frac{a(1+x)}{d-ax}.
\]
Here $0<y<x$ because $a<1/2$ and $G_1\ge1$.
With $h(z)=z\ln(1+1/z)$, we have $R'=R(1+R)/(1+x)$ and
\[
 \frac{x\ln 2}{h(y)}F'(x)
 =\frac{h(x)}{h(Rx)}-1-\frac{(1+R)x}{1+x}.
\]
The logarithmic derivative $zh'(z)/h(z)=1-1/[(1+z)\ln(1+1/z)]$
is positive and strictly decreasing, since $(1+z)\ln(1+1/z)$
decreases to $1$. Hence $h(x)/h(Rx)$ decreases with $x$ at fixed
$0<R<1$ and with $R$ at fixed $x$. As $R(x)$ increases, the right
side decreases strictly. Any interior stationary point is a maximum.
Evaluating $G_1=1+(1-\eta)\nu$ and $G_1=1$ therefore gives
\[
 U_{\rm ODP}(E)=\min\{U_{{\rm DP},1}(E),U_{{\rm DP},2}(E)\},
\]
with the two bounds in Eqs.~\eqref{eq:dpone} and~\eqref{eq:dptwo}.
The identity extends to $E=0$ and $\nu=0$ by continuity.

\paragraph{Certified comparison at $E=0.01$.}
At $(\eta,\nu,E)=(0.51,0.01,0.01)$ the first endpoint is smaller.
We find $U_{\rm ODP}>0.001149683554314$, while the 768-bit
interval certificate for the optical witness in
Appendix~\ref{app:melepointwise} gives $U_{\rm ours}<0.000318498916532$.
Thus $1-U_{\rm ours}/U_{\rm ODP}>0.7229$ at this point.
To enclose both endpoints with rational arithmetic, we extract
powers of two from each logarithm's argument. For the remaining
$1\le u\le2$, including $u=2$ for the change of base, we sum
the first 32 terms of $\ln u=2\sum_{j\ge0}t^{2j+1}/(2j+1)$,
$t=(u-1)/(u+1)$. The omitted tail is at most $2t^{65}/[65(1-t^2)]$.

\subsection{Numerical curves and interval-certified witnesses}
\label{app:curve-refinement}

Figure~\ref{fig:mainbounds} uses 122 energies at $\eta=0.51$ and
126 transmissivities at $E=\infty$, all at $\nu=0.01$.
For the red curves we use multiple local starts and continuation,
allowing all three branches and all signs of $\ell$. We check
feasibility at 80 decimal digits and include the explicit candidates.
We do not claim global optimality. For the green curves we test
both gain roots for each thermal prescription by 768-bit interval
arithmetic, using exact identities on singular faces. For the eight
red diamonds we enclose the parameters, feasibility tests and
entropy differences at 768 bits as described at the end of
Appendix~\ref{app:saturation-reduction}.

\paragraph{Low-noise comparisons.}
\phantomsection\label{app:numerical-precision}
For Figs.~\ref{fig:mainlownoise}(b) and~\ref{fig:low-noise-numerics},
we refine the minima in Eq.~\eqref{eq:methods-mele-choices} at 75
decimal digits for $E=1$ and 70 for $E=\infty$. The optimized
benchmark crosses Theorem~\ref{thm:mainlownoise} near $\nu=0.079$
and $0.376$, respectively. We reevaluate our selected extensions
at 80 decimal digits.

The four diamonds in Fig.~\ref{fig:low-noise-numerics} use the interval
checks in Appendix~\ref{app:saturation-numerics}. At $E=1$ we fix
$\tanh r$ and $d=-\lambda$ as decimal rationals and isolate a
quartic root with $n>|d|$. At $\nu=10^{-2},10^{-4},10^{-6}$, the
768-bit enclosures certify reductions of $15.36\%$, $9.49\%$ and
$7.02\%$ relative to $F_{\rm A}-I_{\rm th}$. The fourth witness
uses $(E,\nu)=(\infty,1)$. These checks apply to individual
extensions, independently of the interpolated curves.

\subsection{Certified comparisons with the optimized bound of Mele et al.}
\label{app:melepointwise}
A feasible extension provides a certified numerator. To certify an
improvement over an entire comparison family, one must independently
lower-bound that family's infimum. For the balance-root objective of
Mele et al.~\cite{Mele}, set $z=\tanh r$, $w=1-z^2$, and
$T_z=(\sqrt{\eta\nu}-z\sqrt{\nu+1})^2$. The compact formulas are
\begin{align*}
 \widetilde A_0&=(1-\eta)^2\nu(\nu+1),\qquad
 \widetilde A_1=\eta T_z+(1-\eta)^2\nu[(2\nu+1)w-z^2],\\
 \widetilde A_2&=(T_z-(1-\eta)\nu w)
                  (T_z+(1-\eta)\nu w-(1-\eta)z^2),\qquad
 s_\lambda=\frac{2\widetilde A_0}
 {\widetilde A_1+\sqrt{\widetilde A_1^2+4\widetilde A_2\widetilde A_0}},\\
 \lambda&=ws_\lambda,\quad
 \kappa=\eta-(1-\eta)s_\lambda z^2,\quad
 n_R=s_\lambda T_z/\kappa,\quad
 n_C=\nu(1-\lambda)/(1+s_\lambda z^2).
\end{align*}
This removes the singular factors $1/w$ at $z=\pm1$. A dyadic
cover of $[-1,1]$ includes the physical range $0\le z<1$ and all
boundary limits. A box must either fail a necessary admissibility
test or have an objective above the claimed lower bound.

\paragraph{Pointwise certificates for Fig.~\ref{fig:mainbounds}.}
We certify comparisons against the entire branch of
Eq.~\eqref{eq:melebalanceroot} specified by Mele et al.~\cite[Eqs.~(S176)--(S177)]{Mele}.
For $E<\infty$ we keep the energy fixed as in Eq.~\eqref{eq:melefinitebound}.
Let $f(z)$ be its objective at $r=\operatorname{artanh}z$, or the objective
of Eq.~\eqref{eq:melepublishedbound} for $E=\infty$. We use the compact
expressions above at the endpoints. The two comparison points at
$\nu=0.01$ have the following strict enclosures in bits per use.
\begin{center}
\small
\begin{tabular}{@{}ccccc@{}}
\toprule
$(\eta,E)$ & $z$ for upper estimate & $U_{\rm M}$ & $U_{\rm ours}$ & Boxes\\
\midrule
$(0.51,0.01)$ & $0.15743284435$ &
$(0.000633069841,0.000633069842)$ &
$(0.000318498916,0.000318498917)$ & $3074$\\
$(0.5053,\infty)$ & $0.14032402663$ &
$(0.001949487347,0.001949487348)$ &
$(0.001306190031,0.001306190032)$ & $332$\\
\bottomrule
\end{tabular}
\end{center}
\paragraph{Optical parameters.}
The following exact decimal inputs reproduce the enclosures
for $U_{\rm ours}$ at the precision shown above.
\begin{center}
\small
\begin{tabular}{@{}cccc@{}}
\toprule
$(\eta,E)$ & $\tanh r$ & $-\lambda$ & $u_0$\\
\midrule
$(0.51,0.01)$ & $0.15953612$ & $0.31789659$ & $1.167767194866$\\
$(0.5053,\infty)$ & $0.14010110$ & $5.64306635$ & $1.052300641540$\\
\bottomrule
\end{tabular}
\end{center}
On each $[u_0,u_0+10^{-12}]$, the quartic $P$ in
Eq.~\eqref{eq:saturation-quartic-candidates} changes sign from
positive to negative, with $P'<-0.019$, $A>0.019$, $k>0.028$
and $n(u)+\lambda>8\times10^{-5}$. The unique root therefore
gives a feasible noise $n(u)$. We refine the root by interval
sign tests. At finite energy we factor each covariance block as
$Q=LL^{\mathsf T}$ and enclose the eigenvalues of $L^{\mathsf T}S_Q L$
by Gershgorin discs after a verified invertible change of basis.
Counting each disjoint cluster with multiplicity and using monotonicity
of $h$ bounds both entropies in Eq.~\eqref{eq:methods-finite-objective}.
At infinite energy we evaluate Eq.~\eqref{eq:unified-large-energy}
directly with outward rounding.

\paragraph{Enclosing the reference infimum.}
The displayed decimal choices of $z$ are exact rationals. We verify
admissibility and evaluate $f(z)$ with outward rounding to obtain the
upper endpoints for $U_{\rm M}$. For the lower endpoints, on each interval $B$ of the cover
with midpoint $m$, we enclose
$f$ directly or use
\[
 f(B)\subseteq f(m)+(B-m)f'(B).
\]
Here $f'(B)$ encloses the derivative throughout the interval, obtained
by propagating interval values and first derivatives through the compact
formulas. We use this estimate only when all arguments of the entropy
are strictly positive throughout $B$ and the expression is differentiable
there. Otherwise we enclose the entropies directly by monotonicity and
$g(0)=0$. We bisect until every lower endpoint exceeds the claimed
threshold. No boxes are discarded.

For the finite-energy objective, a convenient form of the two entropy
arguments in Eq.~\eqref{eq:melefiniteentropy} avoids subtracting nearly
equal numbers. For $(p,n)=(\kappa,n_R)$ or $(1-\kappa,n_C)$, set
$d=pE+(1-p)(n_R+n_C)-n$ and $h=pn(1+E)$. The occupations satisfy
$x-y=d$ and $y(1+x)=h$, so
\[
 y=\frac{2h}{\sqrt{(1+d)^2+4h}+1+d},\qquad x=y+d.
\]
The 256-bit Arb covers have maximum depths 29 and 28, respectively,
starting from the two unit intervals. We recheck all boxes at 512 bits
and verify coverage by exact integer arithmetic. An independent 384-bit
calculation differentiates the balance quadratic implicitly and uses
the covariance formula in Eq.~\eqref{eq:melefiniteparameters} directly.
Starting from intervals of length $1/3$, it verifies the two lower
bounds with 3488 and 283 boxes, respectively.

Combining these bounds with the 768-bit optical certificates gives
the percentage reductions. If $L<U_{\rm M}<H$ and
$a<U_{\rm ours}<b$, then $1-b/L<1-U_{\rm ours}/U_{\rm M}<1-a/H$.
Consequently, with $D=100(1-U_{\rm ours}/U_{\rm M})$, we obtain
\[
 49.6897<D<49.6898\quad(E=0.01),\qquad
 32.9982<D<32.9983\quad(E=\infty).
\]
These are pointwise comparisons of upper bounds. They do not establish
the largest reduction over channel parameters or the global minimum
of our enlarged family.
\section{Degradable extensions and the zero-capacity boundary}
\label{app:zeroboundary}

\begin{lemma}[Uniform obstruction for degradable extensions]
\label{lem:methodszeroboundary}
For every $0<E<\infty$, $\nu\ge0$ and $\eta>\eta_{\rm AD}$, there is $c_E(\eta,\nu)>0$
such that, for every $n\ge1$, every degradable extension $\mathcal M_n$
with $\mathcal P_n\circ\mathcal M_n=\Phi_{\eta,\nu}^{\otimes n}$ obeys
\begin{equation}
 \frac1n I_c(\hat\tau_E^{\otimes n},\mathcal M_n)\ge c_E(\eta,\nu)>0.
 \label{eq:mainzeroboundary}
\end{equation}
This includes joint non-Gaussian extensions. Here $\mathcal P_n$ and
the degrading map $\mathcal D_n$ are channels and
$\mathcal D_n\circ\mathcal M_n=\mathcal M_n^c$.
For an input $\hat\rho$ of finite entropy with purifying reference $R$
and extension output $X$, we use $I_c=I(R:X)-S(\hat\rho)$, which remains
well defined even if the output entropy diverges.
\end{lemma}

\subsection{Recovery for each use of a joint extension}
\label{app:block-recovery}
We prove the bound for all $n$ at once. The idea is to recover a second
receiver output for each use from the complementary system. A small
coherent information per use would then make the reference and receiver
state close to a symmetrically extendible state.

For a channel $\Phi$ and a purification $\hat\psi_{RA}$ of $\hat\rho_A$,
write $\hat\omega_{RB}=(\id_R\otimes\Phi)(\hat\psi_{RA})$. Let
$\mathsf{Ext}_2(B)$ be the states with a symmetric extension to $RBB'$.
We use the full trace norm and root fidelity
$F(\hat\alpha,\hat\beta)=\|\sqrt{\hat\alpha}\sqrt{\hat\beta}\|_1$.
Define
\begin{equation}
 d_2(\hat\rho_A,\Phi)=\inf_{\hat\sigma\in\mathsf{Ext}_2(B)}
       \|\hat\omega_{RB}-\hat\sigma\|_1,\qquad
 F^u(\hat\omega_{RB})=
 \sup_{\substack{\hat\xi_{RBB'}\succeq0\\\Tr_{B'}\hat\xi=\hat\omega_{RB}}}
 F(\hat\omega_{RB},\Tr_B\hat\xi).
 \label{eq:ce-unextendible-fidelity}
\end{equation}
We abbreviate the distance by $d_2$.
The supremum defining unextendible fidelity~\cite{WWW2024} allows any
compatible second marginal, identifying $B'$ with $B$.

Let $\hat\Omega_{R^nXC}$ be the pure state obtained by applying a
dilation of $\mathcal M_n$ to $\hat\psi_{RA}^{\otimes n}$, with
$\mathcal P_n\circ\mathcal M_n=\Phi^{\otimes n}$. Dilate the degrading
channel to an isometry $\hat W:X\to C'F$ and denote the new state by
$\widetilde{\hat\Omega}$. The marginals on $R^nC'$ and $R^nC$ agree.
Purity gives $I(R^n:X)+I(R^n:C)=2nS(\hat\rho_A)<\infty$. Hence
\begin{align}
 2I_c(\hat\rho_A^{\otimes n},\mathcal M_n)
 &=I(R^n:X)_{\hat\Omega}-I(R^n:C)_{\hat\Omega}
   =I(R^n:F\mid C')_{\widetilde{\hat\Omega}}\nonumber\\
 &=\sum_{i=1}^n h_i,\qquad
 h_i=I(R_i:F\mid C'R_{<i})_{\widetilde{\hat\Omega}}.
 \label{eq:zero-boundary-block-chain}
\end{align}
For each $i$, recoverability~\cite{FR,ShirokovRecovery} supplies a
channel on $C'R_{<i}$ recovering $F$ with root fidelity at least
$2^{-h_i/2}$ to the marginal on $R_iC'R_{<i}F$. Apply this channel
to $CR_{<i}$ in the original state, keeping $R_iX$. This works because
the input marginal to recovery, including $R_i$, is unchanged.
Discard the recovered $R_{<i}$. Convert $C'F$ to a second system $X'$
with the channel left inverse of $\hat W$, for any fixed state $\hat\zeta_X$,
\begin{equation}
 \mathcal L_{\hat W}(\hat Y)=\hat W^\dagger\hat Y\hat W+
 \Tr[(\hat I-\hat W\hat W^\dagger)\hat Y]\hat\zeta_X.
 \label{eq:zero-boundary-isometry-inverse}
\end{equation}
Apply $\mathcal P_{n,i}=\Tr_{B_{\ne i}}\circ\mathcal P_n$ to each of
$X,X'$. The first marginal is still $\hat\omega_{R_iB_i}$. By fidelity
monotonicity the compatible second marginal satisfies
\begin{equation}
 F^u(\hat\omega_{RB})\ge
 F(\hat\omega_{R_iB_i},\hat\omega'_{R_iB'_i})\ge2^{-h_i/2}.
 \label{eq:zero-boundary-block-compatible}
\end{equation}
For any compatible pair $\hat\omega,\hat\omega'$, averaging the joint
state with its swap symmetrically extends $(\hat\omega+\hat\omega')/2$.
Thus $d_2\le\frac12\|\hat\omega-\hat\omega'\|_1
\le\sqrt{1-F(\hat\omega,\hat\omega')^2}$. Taking the supremum in
Eq.~\eqref{eq:ce-unextendible-fidelity} and summing the bounds on $h_i$
gives
\begin{equation}
 \frac1n I_c(\hat\rho_A^{\otimes n},\mathcal M_n)
 \ge -\log_2 F^u(\hat\omega_{RB})
 \ge -\tfrac12\log_2(1-d_2^2).
 \label{eq:zero-boundary-uniform-blocks}
\end{equation}
Taking the full isometric dilation of $\Phi$ as
the extension gives $d_2<1$ since its coherent information is $S(\hat\rho_A)$.

Li and Winter~\cite{LiWinterExtendibility} relate recovery to
extendibility, and Lin~\cite[Supplementary Proposition~S2]{Lin2026}
rules out a zero-capacity degradable extension of a non-antidegradable
channel. In finite dimensions, multiplicativity of $F^u$ also gives
the uniform bound~\cite[Propositions~6 and~18, Corollary~19]{WWW2024}.
The chain rule above gives it directly for bosonic systems.

\subsection{An explicit positive bound for the thermal probe}
For $\hat\rho_A=\hat\tau_E$, $E>0$, take its two-mode squeezed
purification $\hat\psi^E$. In mode order $(q_R,p_R,q_B,p_B)$ the
output $\hat\omega^E$ has covariance
\begin{equation}
 V_{RB}=\begin{pmatrix}aI_2&cZ\\cZ&bI_2\end{pmatrix},\quad
 a=2E+1,\quad b=\eta a+(1-\eta)(2\nu+1),\quad
 c^2=\eta(a^2-1),\quad Z=\diag(1,-1).
 \label{eq:zero-boundary-thermal-covariance}
\end{equation}
Two-extendibility is equivalent to
$V_{RB}-(i\Omega_1\oplus0)\succeq0$~\cite{LKAW}. Since $a>1$,
its Schur complement $(1-\eta)(2\nu+1)I_2+\eta i\Omega_1$
is positive semidefinite exactly when $\eta\le\eta_{\rm AD}$. To bound the distance above threshold even
for candidate extensions of unbounded energy, we use bounded operators.

Put
\begin{equation}
 v=a-\frac{c^2}{b},\qquad
 \delta=1-v=\frac{2E[\eta-(1-\eta)(2\nu+1)]}{b}.
 \label{eq:ce-weyl-delta}
\end{equation}
For $E>0$ and $\eta>\eta_{\rm AD}$, $0<\delta<1$.
Set $\gamma=c/b$.
For $0<x<\pi/2$, define the bounded witness
\begin{align*}
 \hat H_x&=\cos[\sqrt{x}(\hat q_R-\gamma\hat q_B)]
          +\cos[\sqrt{x}(\hat p_R+\gamma\hat p_B)],\\
 r_x&=(1+\sin x)^{-1/2}.
\end{align*}
It satisfies $\|\hat H_x\|_\infty\le2$ and
$\Tr(\hat H_x\hat\sigma_{RB})\le2r_x$ for every two-extendible state.
To see the latter, symmetrically extend $\hat\sigma_{RB}$ to $RBB'$ and
average over the four quarter rotations, rotating $R$ oppositely to
$B,B'$. This preserves $\Tr(\hat H_x\hat\sigma)$ and makes the expectations
of
\begin{equation*}
 \hat U=e^{i\sqrt{x}(\hat q_R-\gamma\hat q_B)},\qquad
 \hat V=e^{i\sqrt{x}(\hat p_R+\gamma\hat p_{B'})}
\end{equation*}
real and equal to $\mu=\Tr(\hat H_x\hat\sigma)/2$.
The Weyl relation is $\hat U\hat V=e^{-2ix}\hat V\hat U$.
By Cauchy--Schwarz applied to the centered unitaries,
\[
 \max\{|\langle\hat U\hat V\rangle-\mu^2|,
 |\langle\hat V\hat U\rangle-\mu^2|\}\le 1-\mu^2 .
\]
Combining the two estimates by the Weyl relation gives
$2\mu^2\sin x\le2(1-\mu^2)$, hence $|\mu|\le r_x$.
This argument uses only bounded operators and allows divergent
second moments.

For the Gaussian target each cosine expectation is $e^{-vx/2}$.
Trace-norm duality gives
\begin{equation}
 d_2(\hat\tau_E,\Phi_{\eta,\nu})
 \ge\sup_{0<x<\pi/2}[e^{-vx/2}-r_x]_+.
 \label{eq:ce-weyl-distance}
\end{equation}
Taking $x=\delta/4$ gives a closed expression. For $0\le x\le1/4$,
\begin{equation*}
 r_x\le\sqrt{\frac{1+x}{1+2x}}\le1-\frac{x}{2}+x^2,
 \qquad e^{-vx/2}\ge1-\frac{vx}{2}.
\end{equation*}
The first inequality uses $\sin x\ge x-x^3/6\ge x/(1+x)$. Squaring the
second rational-function inequality gives the nonnegative remainder
$x^2(1/4+7x/2-x^2+2x^3)$. Combining with
Eq.~\eqref{eq:zero-boundary-uniform-blocks} gives, for every exact degradable
extension of $\Phi_{\eta,\nu}^{\otimes n}$,
\begin{equation}
 d_2\ge\frac{\delta^2}{16},\qquad
 \frac1n I_c(\hat\tau_E^{\otimes n},\mathcal M_n)
 \ge-\frac12\log_2\left(1-\frac{\delta^4}{256}\right)
 \ge\frac{\delta^4}{512\ln2}>\frac{\delta^4}{355}.
 \label{eq:ce-rational-floor}
\end{equation}
Thus $c_E=\delta^4/355$ suffices in Lemma~\ref{lem:methodszeroboundary}.
The probe costs $nE$ photons, so optimizing the extension over the
input and then taking an infimum over extensions and block lengths
preserves this positive lower bound. The unconstrained problem admits
any fixed $E>0$ as a probe. The conclusion concerns the converse
method alone and leaves open whether the physical capacity is positive.
\section{Exact thermal optimality at arbitrary block length}
\label{app:exact}
\begingroup
\newcommand{\exIc}{I_c}
\newcommand{\exIth}{I_{\rm th}}
\newcommand{\exQ}{\mathcal Q}
\newcommand{\exM}{\mathcal M}
\newcommand{\exV}{\hat V}
\newcommand{\exdd}{\mathrm d}
\newcommand{\exbN}{\hat N}
\newcommand{\exket}[1]{\lvert #1\rangle}
\newcommand{\exbra}[1]{\langle #1\rvert}
\newcommand{\exnorm}[1]{\lVert #1\rVert}
\newcommand{\exSigma}{\hat\sigma}
\newcommand{\exta}{\hat\tau}
\newcommand{\exro}{\hat\rho}
\newcommand{\exom}{\hat\omega}
\newcommand{\exHH}{\hat T_{\rm in}}
\newcommand{\exsigref}{\hat\Sigma}
\newcommand{\exPart}{\partial}
\newcommand{\exPp}{\mathcal P}
\newcommand{\exbX}{\hat X}
\newcommand{\exbY}{\hat Y}
\newcommand{\exbR}{\hat R}
\newcommand{\exbT}{\hat T}
\newcommand{\exbA}{\hat U}
\newcommand{\exbK}{\hat K}
\newcommand{\exbL}{\hat L}
\newcommand{\exbS}{\hat S}
\newcommand{\exbD}{\hat D}
\newcommand{\exbH}{\hat M}
\newcommand{\exbI}{\hat I}
\newcommand{\exAamp}{\mathcal A}
\newcommand{\exLoss}{\mathcal L}
\newcommand{\exToe}{\hat{\mathcal T}}
\newcommand{\exbE}{\mathbb E}
\newcommand{\exPhiCon}{\varphi}
\newcommand{\exhs}{H_{\exPhiCon}}
\newcommand{\exbB}{\hat B}
\newcommand{\exHHH}{\mathcal H}
\newcommand{\exbOm}{\hat\Omega}
We prove Theorem~\ref{thm:exact} by comparing output relative
entropies for the receiver and the full environment. The passage
from quadratic forms to relative entropy follows
Refs.~\cite{Bhalerao26,MeleVthree,Pirandola26}. The improvement
in the sufficient condition comes from retaining a quantum test
at the receiver. Its square root is controlled by interpolation
on a complex strip. This part of the argument is independent of
the degradable extensions used for the uniform gap.

\subsection{Reference states and the entropy comparison}
Write $p=1-\eta$, $d=p/\eta$ and, for $0<E<\infty$, set
\[
 K=\exPhiCon+(1+\exPhiCon)\nu,\qquad \exPhiCon=(1+\sqrt5)/2,\qquad
 \exhs=1+Kd,\qquad R_\nu(E)=
 \left(\sqrt{1+\nu}+\sqrt{\frac{\nu E}{1+E}}\right)^{-2}.
\]
The condition in Eq.~\eqref{eq:exacttest} is
$d(2\exhs-1+\exhs^2/E)\le R_\nu(E)$. The thermal-loss case of
Ref.~\cite[Theorem~1]{Pirandola26} has $K=2+3\nu$ in this notation.
Let $\exV$ be a Stinespring isometry of $\Phi=\Phi_{\eta,\nu}$ with
complement $\Psi=\Phi^c$ and joint output $BZ$. In the physical
dilation, $Z=C_0H_0$ contains the unused beam-splitter output and
the bath purifier. Put $\exSigma_B=\Phi(\exta_E)=\exta_b$ with
$b=\eta E+p\nu$, and $\exSigma_Z=\Psi(\exta_E)$.

For the environmental reference let $A=1+pE+(1+\eta)\nu$ and
$D=\sqrt{A^2-4\eta\nu(1+\nu)}$. With the vacuum covariance equal to the identity, the $C_0,H_0$
diagonal blocks are $[1+2(pE+\eta\nu)]I_2,(1+2\nu)I_2$, with cross block
$2\sqrt{\eta\nu(1+\nu)}\operatorname{diag}(1,-1)$. A two-mode squeeze of
parameter $r_Z$ with $\tanh(2r_Z)=2\sqrt{\eta\nu(1+\nu)}/A$ diagonalizes
$\exSigma_Z$ to $\exta_c\otimes\exta_f$, where
\[
 c=\tfrac12[D-1+p(E-\nu)],\qquad f=\tfrac12[D-1-p(E-\nu)] .
\]
Both are positive since $c(1+f)=p E(1+\nu)$ and $f(1+c)=p\nu(1+E)$.
In particular both reference outputs are faithful. Write
$D_X=D(\exro_X\Vert\exSigma_X^{\otimes k})$ in bits for $X=B,Z$,
where $\exro_X$ is the output generated by an arbitrary finite-energy
$k$-mode state $\exro$. Our aim is to show
\begin{equation}
 D_Z\le\theta D_B,\qquad
 h_\gamma=\sqrt{E(E+1)+ER_\nu(E)/d}-E,\qquad
 u=\frac{E+\exhs}{E+h_\gamma},\qquad \theta=\frac{2u}{1+u}.
 \label{ex:goal}
\end{equation}
The test is equivalent to $h_\gamma\ge\exhs$ by squaring $E+h_\gamma\ge E+\exhs$. Thus $\theta\le1$,
strictly in the interior. The reference occupations, hence $u$,
are fixed independently of $\exro$ and $k$.

\paragraph{The supporting line.}
Set $\exbN_k=\sum_{i=1}^k\hat a_i^\dagger\hat a_i$,
$\Delta=\Tr\exro\,\exbN_k-kE$. In the fixed basis diagonalizing the
reference, the three total output occupations are
$kb+\eta\Delta$, $kc+p\cosh^2(r_Z)\Delta$ and
$kf+p\sinh^2(r_Z)\Delta$. These follow by expanding the number
operators using the centered bath, independently of input
correlations. The respective coefficients are $b',c',f'$ since
$\partial_E D=p A/D$. As
$-\log_2\exta_x=g(x)\exbI+g'(x)(\exbN_1-x\exbI)$, we have
\begin{equation}
 \exIc(\exro,\Phi^{\otimes k})
 = k\exIth(E)+\exIth'(E)\Delta +D_Z-D_B .
 \label{ex:line}
\end{equation}
The output entropies and cross entropies are finite by the energy
bound and the quadratic form of the logarithms of the references.
Displacing a thermal input leaves both output entropies unchanged
and increases the energy. Thus Eq.~\eqref{ex:goal} would imply
$\exIth'(E)\ge0$ and the desired upper bound at $\Delta\le0$.

\paragraph{The quadratic forms.}
For any trace-class $\exbX$, including a signed or complex operator, and a faithful
density operator $\exSigma$ with eigenvalues $s_i$, define in its eigenbasis
\[
 (\exbY_{\exSigma}(\exbX))_{ij}=\frac{X_{ij}}{(s_i s_j)^{1/4}},\qquad
 \exQ(\exbX\mid\exSigma)=\sum_{i,j}\frac{|X_{ij}|^2}{\sqrt{s_i s_j}}\in[0,\infty].
\]
When this sum is finite, $\exbY_{\exSigma}(\exbX)$ is Hilbert--Schmidt,
$\exbX=\exSigma^{1/4}\exbY_{\exSigma}(\exbX)\exSigma^{1/4}$ and
$\exnorm{\exbX}_1\le\exnorm{\exbY_{\exSigma}(\exbX)}_2$ by Schatten H\"older.
Use the Hilbert--Schmidt pairing of these matrices for
$\langle\cdot,\cdot\rangle_{\exSigma}$. For $0\le\exbA\le\exbI$,
$|\Tr\exbA\exbX|^2\le\exQ(\exbX\mid\exSigma)\Tr\exbA\exSigma$ by Cauchy--Schwarz,
$\sqrt{s_i s_j}\le(s_i+s_j)/2$ and $\exbA^2\le\exbA$.

The same argument gives
$|\Tr\exbA\exbX|^2\le\exQ(\exbX\mid\exSigma)\Tr\exSigma\exbA^2$ for bounded Hermitian
$\exbA$. We will show that for every positive trace-class $\exom$
on $(BZ)^n$ of trace at most one and
$\exHH=(\exV^{\otimes n})^\dagger\exom\exV^{\otimes n}$,
\begin{equation}
 \exQ(\Psi^{\otimes n}(\exHH)\mid\exSigma_Z^{\otimes n})
 \le\exQ(\exom_{B^n}\mid\exSigma_B^{\otimes n})^\theta.
 \label{ex:quad}
\end{equation}
The need to allow $\exom$ outside the range of $\exV^{\otimes n}$
arises when projecting onto a typical subspace of the receiver.

\subsection{From the environment to a noisy heterodyne measurement}
For $h\ge1$ let $\exbD_h(z)=\exbD(z)\exta_{h-1}\exbD(z)^\dagger$, with $\exbD(z)$ the
Weyl displacement by complex amplitude $z$. On $n$ modes use product effects, again denoted by $\exbD_h(z)$, and
$\exdd\lambda(z)=\pi^{-n}\exdd^{2n}z$. Write
\[
 p_{\exbX,h}(z)=\Tr\exbX\exbD_h(z),\qquad
 q_{x,h}(z)=p_{\exta_x^{\otimes n},h}(z)=(x+h)^{-n}e^{-|z|^2/(x+h)},\qquad
 \exM_h^x(\exbX)=\int\frac{|p_{\exbX,h}|^2}{q_{x,h}}\,\exdd\lambda .
\]
This is heterodyne detection followed by independent Gaussian
noise of variance $h-1$ per complex amplitude, since
$\exta_{h-1}$ is a Gaussian mixture of coherent states. We will
prove that for every positive trace-class $\exHH$,
\begin{equation}
 \exQ(\Psi^{\otimes n}(\exHH)\mid\exSigma_Z^{\otimes n})\le \exM_{h_\gamma}^{E}(\exHH).
 \label{ex:first}
\end{equation}

\paragraph{Thermal overlaps.}
For $x>0$ let $\exta_x(z)=\exbD(z)\exta_x\exbD(z)^\dagger$, $s_x=\sqrt{x(x+1)}$.
For a single mode, the inner product associated to $\exQ(\cdot\mid\exta_x)$ is
\begin{equation}
 \langle\exta_x(z),\exta_x(w)\rangle_{\exta_x}
 =\Tr\!\left[\exbY_{\exta_x}(\exta_x(z))^\dagger\exbY_{\exta_x}(\exta_x(w))\right]
 =\exp\big(2\operatorname{Re}(\bar z w)/s_x\big).
 \label{ex:kernel}
\end{equation}
Indeed $\exta_x(z)$ is a Gaussian mixture of coherent projectors of complex
variance $x$ centered at $z$. Writing $r=x/(1+x)$, the integrand for amplitudes
$\alpha,\beta$ is $|\exbra{\alpha}\exta_x^{-1/2}\exket{\beta}|^2
=(1+x)\exp[-|\alpha|^2-|\beta|^2+2\operatorname{Re}(\bar\alpha\beta)/\sqrt r]$.
Including the mixture densities, the Gaussian precision matrix has diagonal
$1/r$ and off-diagonal $-1/\sqrt r$. Its inverse has diagonal $x$ and
off-diagonal $x\sqrt r$, giving \eqref{ex:kernel}. The
Hilbert--Schmidt norm of the projector sandwiched by $\exta_x^{-1/4}$ is
$\sqrt{1+x}\exp[(1/\sqrt r-1)|\alpha|^2]$, integrable since $1/\sqrt r-1<1/x$.
For $\exM_h^E$ the corresponding overlap of $\exta_E(z),\exta_E(w)$ is
$\exp(2\operatorname{Re}(\bar z w)/(E+h))$ by a real Gaussian integral.

\paragraph{The overlap coefficient of the environment.}
Input displacement $z$ gives displacements $-\sqrt p\cosh(r_Z)z$ and
$\sqrt p\sinh(r_Z)\bar z$ in the two modes diagonalizing $\exSigma_Z$. Thus \eqref{ex:kernel} for the
environment has exponential coefficient
\begin{equation}
 \gamma=p\left(\frac{\cosh^2 r_Z}{s_c}+\frac{\sinh^2 r_Z}{s_f}\right),
 \qquad \gamma^{-2}=E(E+1)+\frac{E}{d}R_\nu(E).
 \label{ex:gamma}
\end{equation}
For the second identity in \eqref{ex:gamma} put
$E=\sinh^2 u_0$, $\nu=\sinh^2 v$, $c=\sinh^2 w$, $f=\sinh^2 y$
with all parameters positive. The two product identities for $c,f$ give
\[
 \sinh(w\pm y)=\sqrt p\,\sinh(u_0\pm v),\qquad
 D=\cosh(w+y)\cosh(w-y),\qquad s_c s_f=p\,s_Es_\nu .
\]
Since $\cosh^2 r_Z=(1+c+\nu)/D$ and $\sinh^2 r_Z=(\nu-f)/D$,
\begin{align*}
 \gamma s_E &=
 \frac{s_f(1+c+\nu)+s_c(\nu-f)}{s_\nu D}
 =\frac{\sinh y\cosh w+\nu\sinh(w+y)}{s_\nu\cosh(w+y)}
 =\frac{\sqrt p\,\cosh(u_0+v)}{\cosh(w+y)} .
\end{align*}
Here $\sinh y\cosh w=\sqrt p\,\sinh v\cosh u_0$.
Using $\cosh^2(w+y)=\eta+p\cosh^2(u_0+v)$ and
$\cosh^2(u_0+v)=(1+E)/R_\nu(E)$ proves \eqref{ex:gamma}.

\paragraph{From kernels to operators.}
On $n$ modes the kernels are $e^{t\,2\operatorname{Re}(z^\dagger w)}$ with
$t=\gamma=1/(E+h_\gamma)$ for both forms. This equality of kernels proves \eqref{ex:first} on the span of displaced thermal
states, including arbitrary complex linear combinations.

For finite $\exM_{h_\gamma}^E(\exHH)$ approximate $p_{\exHH,h_\gamma}$ in
$L^2(\exdd\lambda/q)$, $q=q_{E,h_\gamma}$, by linear combinations of translates of $q$.
Division by $q$ maps this space isometrically to $L^2(q\,\exdd\lambda)$.
The translates become exponentials whose derivatives at zero span the
Hermite polynomials. Gaussian domination justifies the difference quotients.
The approximation also converges in $L^1$ since $\int q\,\exdd\lambda=1$.

Write $\chi_{\exbX}(\xi)=\Tr\exbX\exbD(\xi)$. The symplectic Fourier transform of
$p_{\exbX,h}$ is $\chi_{\exbX}(\xi)e^{-(h-1/2)|\xi|^2}$, with frequency convention
$e^{\xi^{\mathsf T}\bar z-\bar\xi^{\mathsf T}z}$. The multiplier never vanishes,
so the input characteristic functions converge pointwise. Those of the
complementary outputs also converge, since they multiply
$\chi_{\exbX}(-\sqrt p\,\xi_{C_0})$ by the fixed bath characteristic function at
$(\sqrt\eta\,\xi_{C_0},\xi_{H_0})$. The span inequality makes these outputs Cauchy in
weighted norm, hence in trace norm by Schatten H\"older. Weyl uniqueness identifies
the limit. Lower semicontinuity of the defining series proves \eqref{ex:first}.

\subsection{An operator inequality on holomorphic functions}
The next lemma gives an operator bound for the receiver test.
In this subsection $g$ denotes a test function and classical
relative entropies $D_{\rm cl}$ use natural logarithms.
Let $\mu$ be the standard complex Gaussian probability measure
$\pi^{-n}e^{-|x|^2}\exdd^{2n}x$ and $\exHHH$ the Bargmann space of
holomorphic functions in $L^2(\mu)$. Its vacuum vector is the constant
function $1$, denoted $\exket0$. For independent $X,Y\sim\mu$ write
$W=\sqrt r X+\sqrt q Y$ with $0<r<1$, $q=1-r$. Define the bounded
positive operator $\exbB$ on $\exHHH$ by
\[
 \langle\psi,\exbB\psi\rangle=\exbE\big[|\psi(X)|^2 g(W)^2\big]
\]
for any bounded measurable real $g\ge0$.

\begin{lemma}\label{ex:point}
For every dimension $n$,
\begin{equation}
 \sqrt{\exbB}\ \ge\ (\exbE g(W))\exket0\exbra0
 \quad\text{for every such }g
 \quad\Longleftrightarrow\quad r\le1/\exPhiCon .
 \label{ex:lemma}
\end{equation}
\end{lemma}

\paragraph{A Gaussian walk.}
First take $g$ bounded away from zero and smooth with bounded
derivatives through order four. In real coordinates the covariance
is $I/2$. Write $\mathcal C_s$ for convolution with a complex Gaussian of
variance $s$ and $D(t,x)=\ln \mathcal C_{1-t}g(x)$. Then
\[
 \partial_tD+\tfrac14\Delta D=-\tfrac14|\nabla D|^2 .
\]
Use independent copies $X_j,Y_j,W_j$ of the above triple for
$1\le j\le N$, with $X=N^{-1/2}\sum_j X_j$ and similarly $Y,W$.
Identify real gradients with complex vectors isometrically. Set
$Z_0=0$ and
\[
 u_j=\tfrac12\nabla D((j-1)/N,Z_{j-1}),\quad
 Z_j=Z_{j-1}+W_j/\sqrt N+u_j/N,\quad
 U=N^{-1}\sum_j u_j,\quad A=N^{-1}\sum_j\exbE|u_j|^2 .
\]
Here $Z_N=W+U$. Conditional Taylor expansion gives the expected
increment of $D$ in step $j$, given the past, as
\[
 N^{-1}(\partial_t D+\tfrac14\Delta D+\nabla D\cdot u_j)
      + O(N^{-3/2})=N^{-1}|u_j|^2+O(N^{-3/2}) .
\]
The remainder follows from bounded second time, mixed time--space
and third space derivatives and the third Gaussian moment. Constants
may depend on the fixed $n,g$. Summing yields
\begin{equation}
 \exbE\ln g(W+U)=\ln\exbE g(W)+A+O(N^{-1/2}).
 \label{ex:walk}
\end{equation}
We need no assertion about convergence of the law of $Z_N$.

\paragraph{The costs on the two strip boundaries.}
For any complex $f$ translate $X_j$ by $fu_j/\sqrt N$.
If $\chi=1$ translate $Y_j$ also by
$(1-\sqrt r f)u_j/\sqrt{qN}$, and if $\chi=0$ keep it fixed.
These shifts depend only on the past. The original past can be
recovered recursively from the translated data. The relative entropy cost of
translating a standard complex Gaussian by $v$ is $|v|^2$.
The relative entropy chain rule followed by data processing gives
\begin{align}
 D_{\rm cl}(\operatorname{law}(X+fU)\Vert\operatorname{law}(X))
 &\le |f|^2 A,\quad \chi=0,\nonumber\\
 D_{\rm cl}(\operatorname{law}(X+fU,W+U)\Vert\operatorname{law}(X,W))
 &\le (|f|^2+|1-\sqrt r f|^2/q) A,\quad \chi=1.
 \label{ex:cost}
\end{align}
For the first bound one keeps the full translated history
when computing the cost, then discards all but the translated sum
of the $X_j$. For the second, the two shifts together change
$W$ by exactly $U$ for every $f$.

\paragraph{Interpolation.}
Compress $\exbB$ to the holomorphic polynomials of total degree
at most $m$, obtaining a positive definite matrix $\exbB_m$ there.
For a polynomial $\psi$ in the cutoff and $0\le\Re z\le1$ put
\[
 F_z=\exbB_m^{1/4-z/2}\psi,\qquad
 h_z=q^{z/2-1/4},\qquad f_z=(1-h_z)/\sqrt r,\qquad
 M=\langle\psi,\sqrt{\exbB_m}\psi\rangle .
\]
At the center $F_{1/2}=\psi$ and $f_{1/2}=0$. On the two boundaries
$\chi=\Re z=0,1$ spectral calculus gives
\[
 \exbE\big[|F_z(X)|^2 g(W)^{2\chi}\big]=M .
\]
Let $\omega$ be harmonic measure from the center of the strip,
with mass $1/2$ on each side. For every $\delta>0$ we have
\begin{align*}
 \ln(|\psi(0)|^2+\delta)
 &\le \exbE\ln(|\psi(X)|^2+\delta)\\
 &\le\int\exbE\ln(|F_z(X+f_z U)|^2+\delta)\,\exdd\omega(z) .
\end{align*}
For the first inequality average over $X\mapsto e^{i\theta}X$
and apply the submean inequality. For the second, the evaluation
is holomorphic in $z$ for each realization. The regularized logarithm
is subharmonic and bounded in the strip at fixed increments. Its
integrable majorant follows from bounded $u_j,f_z$ and the bounded
polynomial coefficients at fixed cutoff.

Apply the Gibbs variational inequality with \eqref{ex:cost} to the
logarithm of $(|F_z(X)|^2+\delta)g(W)^{2\chi}$. The integrand
is bounded above by
\[
 \ln(M+\delta\max(1,\exnorm g_\infty^2))
 +(|f_z|^2+\chi|1-\sqrt r f_z|^2/q)A-2\chi\exbE\ln g(W+U).
\]
Indeed for a change of measure $P\to Q$, Jensen's inequality
gives $\int V\,\exdd Q\le\ln\int e^V\,\exdd P+D_{\rm cl}(Q\Vert P)$.
Here the test $V$ is bounded below and has a finite exponential moment.

\paragraph{The constant.}
Since $h_z$ is bounded and holomorphic, $\int h_z\exdd\omega(z)=h_{1/2}=1$. Using this and $|h_z|^2=q^{\chi-1/2}$, we find that
the integrated coefficient of $A$ is
\[
 \int\left(|f_z|^2+\chi\frac{|1-\sqrt r f_z|^2}{q}\right)
       \exdd\omega(z)
 =\frac{q^{-1/2}-1}{r}=\frac{1}{\sqrt q(1+\sqrt q)} .
\]
This is at most one exactly for $r\le1/\exPhiCon$. Substitution of
\eqref{ex:walk} cancels the cost $A$ or leaves a nonpositive term.
Letting $N\to\infty$ and then $\delta\to0^+$ proves
\[
 |\psi(0)|^2\,\exbE g(W)\le\langle\psi,\sqrt{\exbB_m}\psi\rangle .
\]
The compressions extended by zero converge strongly to $\exbB$
and are uniformly bounded. Their square roots converge strongly
by uniform polynomial approximation on a common spectral interval.
Let $m\to\infty$, then use polynomial density. Finally approximate a
bounded nonnegative $g$ by $\mathcal C_{1/j}g+1/j$. These functions have all
the requisite bounds for fixed $j$ and converge almost everywhere.
Bounded convergence of the corresponding multiplication operators
on $L^2(\mu\otimes\mu)$ gives strong convergence after compression
and taking square roots. This proves sufficiency for \eqref{ex:lemma}.

\paragraph{Sharpness for the operator inequality.}
In one complex dimension put $g(v)^2=e^{-a|v-z_0|^2}$ with $a>0$.
The coherent expectation of $\exbB$ in a coherent state centered at
$\beta$ is $(1+a)^{-1}\exp[-a|z_0-\sqrt r\beta|^2/(1+a)]$.
Thus up to the usual Bargmann conjugation of the center,
$\exbB=(1+a)^{-1}\hat D(z_0/\sqrt r)\vartheta^{\exbN_1}\hat D^\dagger(z_0/\sqrt r)$,
where $\vartheta=(1+a q)/(1+a)$. Indeed the coherent expectations agree
and determine the operator by their power series. Take $z_0$ real
to avoid any choice of phase convention. The Poisson series gives
\[
 (\exbE g)\exbra0\exbB^{-1/2}\exket0
 =\frac{\sqrt{1+a}}{1+a/2}
 \exp\left[|z_0|^2\left(\frac{\vartheta^{-1/2}-1}{r}
                 -\frac{a}{a+2}\right)\right].
\]
The form on the left is well defined by the convergent series.
The operator inequality \eqref{ex:lemma} forces this product to be
at most one by testing on finite spectral cutoffs of the inverse
square root applied to vacuum. If $r>1/\exPhiCon$, first take $a$ large
enough for the exponent coefficient to be positive, then take
$|z_0|$ large. The same witness works in any dimension by ignoring
the other coordinates. This proves necessity. \hfill$\square$

The necessity argument applies only to Eq.~\eqref{ex:lemma}. The capacity boundary may lie outside the sufficient region.

\subsection{The receiver inequality for a beam splitter with vacuum}
Let $\hat J$ split $n$ modes with independent vacua at transmissivity $a\in(0,1)$. Put $P=1-a$,
$W=a(h-1)$ and $b=ae$. If $W\ge\exPhiCon P>0$, then for every positive
trace-class $\exbOm$ on the $n$ pairs $BC$,
\begin{equation}
 \exM_h^e(\hat J^\dagger\exbOm\hat J)
 \le\exQ(\exbOm_B\mid\exta_b^{\otimes n}).
 \label{ex:pure}
\end{equation}
Here $e>0$ is the input mean photon number for the reference state.

\paragraph{An operator-valued test.}
Let $\exToe_f$ compress multiplication by the bounded symbol $f$ from
$L^2(\mu)$ to the holomorphic space. In the number basis
$z^j/\sqrt{j!}$ this is the heterodyne observable for symbol $f$,
taking the complex conjugate of the outcome as the coordinate.
Choose the phase of the unused splitter output so that the
real orthogonal change of Bargmann coordinates reads
\[
 \alpha=\sqrt a\,z+\sqrt P\,y,\qquad
 \beta=\sqrt P\,z-\sqrt a\,y .
\]
In these coordinates $\hat J$ simply adjoins vacuum in $\beta$.
For $f\ge0$, set $v=W-P$ and $\exbY=(\exToe_{\mathcal C_v(f^2)})^{1/2}$.
We claim
\begin{equation}
 \exbY\otimes\exbI\ \ge\
 \hat J\,\exToe_{\alpha\mapsto (\mathcal C_W f)(\sqrt a\,\alpha)}\,\hat J^\dagger .
 \label{ex:op}
\end{equation}
After rotation, $\exbY^2\otimes\exbI$ compresses multiplication by
$f(\sqrt a\,\alpha+\sqrt P\,\beta+\sqrt v\,w)^2$ with an independent
standard complex Gaussian $w$ and functions constant in $w$.
First compress only in $\beta,w$, leaving $\alpha$ in all of
$L^2(\mu)$. At each $\alpha$ apply Lemma~\ref{ex:point} to
$g(u)=f(\sqrt a\,\alpha+\sqrt W u)$ and $r=P/W$. Finally compress
in $\alpha$. For an isometry $\hat C$ and bounded positive $\hat T$,
$\sqrt{\hat C^\dagger\hat T\hat C}\ge\hat C^\dagger\sqrt{\hat T}\hat C$ by squaring the
right side and using $\hat C\hat C^\dagger\le\exbI$ and operator monotonicity of the square root. This proves \eqref{ex:op}.

\paragraph{Duality.}
The trace of the right side against $\exbOm$ is the integral of $f$
against the measured law for the compression, rescaled by $\sqrt a$.
Its square is bounded by
$\exQ(\exbOm_B\mid\exta_b^{\otimes n})\Tr\exta_b^{\otimes n}\exbY^2$
by the weighted Cauchy--Schwarz estimate above. The last trace is the integral of $f^2$ under a complex
Gaussian of variance $b+1+v=a(e+h)$, exactly the rescaled reference.
Testing bounded truncations of the nonnegative likelihood proves
\eqref{ex:pure}, including unnormalized inputs.

\subsection{Interpolating through a quantum-limited amplifier}
Write $p=1-\eta$, $a=\eta-p\nu$, $P=1-a=p(1+\nu)$,
$G=\eta/a$, $e=G(E+1)-1$ and $b=ae$. Condition \eqref{eq:exacttest}
implies $d(1+\nu)<1$ and hence $a>0$. Factor the channel as
$\Phi=\exLoss_a\circ\exAamp_G$ with vacuum amplifier isometry $\hat A$
and splitter isometry $\hat J$. Here $\exLoss_a$ is pure loss, $\exAamp_G$
has gain $G$, and the isometries act on all $n$ copies. The
receiver annihilator after both transformations is
\[
 \sqrt\eta\,\hat a_{\rm in}+
 \sqrt{p(1+\nu)}\,\hat e_0+\sqrt{p\nu}\,\hat h_{\rm vac}^\dagger ,
\]
where $\hat e_0$ and $\hat h_{\rm vac}$ are independent vacuum
modes. This is the same annihilator as in the purified thermal
dilation. Consequently the relative unitary between the two
output descriptions commutes with all receiver Weyl operators.
It acts only on the environment and preserves the weighted
norm when the reference is transformed with the state. Set $h_0=\exhs$ and
\[
 h'=2+G(h_0-2),\qquad W=a(h'-1)=\eta(h_0-1)-p\nu=\exPhiCon P .
\]
For positive $\exom$ of finite photon support on the amplifier
outputs $Y,F$, we show
\begin{equation}
 \exM_{h_0}^E(\hat A^\dagger\exom\hat A)\le\exM_{h'}^e(\exom_Y).
 \label{ex:amp}
\end{equation}

\paragraph{Filtered interpolation.}
Following the receiver-filter method of Ref.~\cite{MeleVthree}, let $T=\ln G$, $\exPp_t=\exAamp_{\exp t}^{\otimes n}$. Write $\exom$
as a sum of outer products of vectors $(\exbK\otimes\exbI)\hat A\exket0$
with finite matrices $\exbK$. This is possible since $\hat A\exket0$
has nonzero Schmidt coefficients on every pair of matching
photon numbers. In one mode the Kraus operators of the amplifier
at gain $g\ge1$ are
\[
 \hat A_l(g)\exket m =
 \sqrt{\binom{m+l}l}\,
 \frac{(g-1)^{l/2}}{g^{(m+l+1)/2}}\exket{m+l},
 \qquad l=0,1,\ldots .
\]
Indeed these are the coefficients of the two-mode-squeezer
isometry $\exket m\mapsto\sum_l(\hat A_l(g)\exket m)\exket l$.
They follow by expanding the squeezed vacuum at $m=0$ and
applying the transformed input creation operator $m$ times.
Each term raises the photon number by $l$. Thus the adjoint
channel maps a finite photon matrix to one within the same cutoff,
using a finite sum with integer powers of $g-1$. Differentiating
at $g=e^t$, $t=0$, yields the generator
$\mathcal L_{\rm amp}(\exro)=\sum_i(\exbL_i\exro\exbL_i^\dagger-
\{\exbL_i^\dagger\exbL_i,\exro\}/2)$ with $\exbL_i=\hat a_i^\dagger$.
For each term let
\[
 \exro_t=\exPp_t(\exket0\exbra0),\quad
 \exbK_t=\exPp_{T-t}^\dagger(\exbK),\quad \hat\zeta_t=\exbK_t\exro_t\exbK_t^\dagger,
 \quad
 \hat C_i=[\exbK_t,\exbL_i] .
\]
Put $\exbS_i=\hat C_i\exro_t\exbK_t^\dagger$, $\exbH_i=\hat C_i\exro_t\hat C_i^\dagger$.
Sum $\hat\zeta_t,\exbS_i,\exbH_i$ over terms. By construction $\exbK_T=\exbK$ and
$\exbK_0=\hat A^\dagger(\exbK\otimes\exbI)\hat A$.
In particular $\hat\zeta_0=\hat A^\dagger\exom\hat A$
and $\hat\zeta_T=\exom_Y$.
Using $\dot{\exro}_t=\mathcal L_{\rm amp}(\exro_t)$ and
$\dot{\exbK}_t=-\mathcal L_{\rm amp}^\dagger(\exbK_t)$, expansion gives
\[
 \dot{\hat\zeta}_t=\mathcal L_{\rm amp}(\hat\zeta_t)+
 \sum_i([\exbL_i,\exbS_i^\dagger]+[\exbS_i,\exbL_i^\dagger]+\exbH_i).
\]
All differentiations involve finitely many matrix elements of the
evolving thermal state, including the neighboring photon numbers
needed for the commutators, and are regular up to both endpoints.

Use $h_t=2+e^t(h_0-2)$, $E_t=e^t(E+1)-1$. The measurement
variance parameter stays above one between its endpoints. Write
$P_t,q_t,u_i,v_i$ for the measured densities of
$\hat\zeta_t,\exta_{E_t}^{\otimes n},\exbS_i,\exbH_i$ at $h_t$ and $y=P_t/q_t$.
At $h=1$ the amplifier rescales the heterodyne amplitude by
$\sqrt g$. Indeed, multiplication of the amplifier characteristic
function by the heterodyne factor $e^{-|\xi|^2/2}$ gives
$\chi_{\rm in}(\sqrt g\,\xi)e^{-g|\xi|^2/2}$. At general $h$ the additional variance
relative to the scaled old measurement is
$h_{\rm new}-1-g(h_{\rm old}-1)$. Its derivative along the path
is $\dot h_t+1-h_t=-1$. We use this only as a differential identity. In physical amplitude
coordinates, let
\[
 \mathcal D P=-\frac12\sum_i\big[\exPart_{z_i}(z_iP)+
 \exPart_{\bar z_i}(\bar z_iP)\big]-\sum_i\exPart_{z_i}\exPart_{\bar z_i}P.
\]
Using $p_{[\hat a_i,\exbX],h}=\exPart_{\bar z_i}p_{\exbX,h}$
and $p_{[\hat a_i^\dagger,\exbX],h}=-\exPart_{z_i}p_{\exbX,h}$ gives
\[
 \dot q_t=\mathcal D q_t,\qquad
 \dot P_t=\mathcal D P_t+\sum_i(v_i-2\Re\,\exPart_{\bar z_i}u_i).
\]
The common drift cancels by integration by parts, while
$\exPart_z\exPart_{\bar z}=\Delta_{\mathbb R^2}/4$ gives the positive
gradient term. With $w_i=-\exPart_{\bar z_i}y$ this yields
\begin{align*}
 \frac12\frac{\exdd}{\exdd t}\int P_t^2/q_t\,\exdd\lambda
 &=\int (y\dot P_t-\tfrac12 y^2\dot q_t)\,\exdd\lambda\\
 &=\sum_i\int(q_t|w_i|^2+yv_i-2\Re(w_i u_i))\,\exdd\lambda\\
 &=\sum_i\int\frac{|u_i-q_t\bar w_i|^2+P_t v_i-|u_i|^2}{q_t}
 \,\exdd\lambda\ge0.
\end{align*}
Pointwise
Cauchy--Schwarz for the positive measurement, summed over the outer products, gives $|u_i|^2\le P_t v_i$. All finite matrix densities are
polynomial times a Gaussian of variance $h_t<E_t+h_t$, giving uniform
decay of their ratios. Integration proves \eqref{ex:amp}.

\subsection{Composition, strict contraction, and removal of cutoffs}
We sharpen the quadratic comparison when $h_\gamma>\exhs$.

\paragraph{Gaussian hypercontractivity.}
For $0\le c\le1$ let $P_c f(z)=\int f(cz+\sqrt{1-c^2}\,w)\exdd\mu(w)$.
Rescaling the real coordinates to variance one, Nelson's Gaussian
hypercontractivity inequality~\cite{Nelson} reads
\begin{equation}
 \exnorm{P_c f}_s\le\exnorm f_r,\qquad
 1<r\le s<\infty,\quad c^2\le (r-1)/(s-1).
 \label{ex:nelson}
\end{equation}
We apply this with $s=2$, $c=\sqrt{u}$ and $r=1+u$.

\paragraph{Composition.}
Take $\exV=(\hat J\otimes\exbI_F)\hat A$ in the alternate dilation with
environment $Z=CF$, suppressing tensor powers on the isometries.
Let $\exbOm\ge0$ be supported on finite photon sectors of the joint
output and have trace at most one. Define
$\exom=(\hat J^\dagger\otimes\exbI_F)\exbOm(\hat J\otimes\exbI_F)$ and
$\exHH=\exV^\dagger\exbOm\exV$. As the splitter preserves total photon
number, $\exom$ has finite photon support and
$\exom_Y=\hat J^\dagger\exbOm_{BC}\hat J$.
Write $L_h$ for $p_{\exHH,h}/q_{E,h}$ in coordinates rescaled by
$1/\sqrt{E+h}$. Adding independent noise of variance $h_\gamma-\exhs$
amounts to Gaussian conditioning, so
$L_{h_\gamma}=P_{\sqrt u}L_{\exhs}$. In fact the two rescaled outcomes under the reference have
standard complex Gaussian marginals and correlation $\sqrt u$.
The likelihood at the second outcome is the conditional expectation
of the first likelihood. Interpolation between $L^1$ and $L^2$ uses
$1/(1+u)=(1-\theta)+\theta/2$. Combining
$\|L_{\exhs}\|_1=\Tr\exHH\le1$ and Eqs.~\eqref{ex:first},
\eqref{ex:nelson}, \eqref{ex:amp} and \eqref{ex:pure} gives
\begin{align*}
 \exQ(\Psi^{\otimes n}(\exHH)\mid\exSigma_Z^{\otimes n})
 &\le \|L_{h_\gamma}\|_2^2
 \le\|L_{\exhs}\|_{1+u}^2
 \le\left[\exM_{\exhs}^E(\exHH)\right]^\theta\\
 &\le \left[\exM_{h'}^e(\exom_Y)\right]^\theta
 \le \exQ(\exbOm_{B^n}\mid\exSigma_B^{\otimes n})^\theta.
\end{align*}
First remove the photon projections on the environment, keeping
a fixed receiver projection. The compressions and partial traces
converge in trace norm. The left side is lower semicontinuous
by its nonnegative series, and the right side is continuous on
the fixed finite receiver sector. Next remove the receiver
projection, which only truncates the series on the right since
the thermal reference is diagonal in the photon basis.
This proves Eq.~\eqref{ex:quad} at every finite $n$.

\subsection{From quadratic forms to capacity}
\paragraph{Entropy transfer.}
For any $k$-use input $\exro$ of finite mean energy write $\exro_{BZ}$ for the
joint block output and $\exsigref_X=\exSigma_X^{\otimes k}$ for $X=B,Z$. Put
$S_X=S(\exro_X)$, $C_X=-\Tr\exro_X\log_2\exsigref_X$ and $D_X=C_X-S_X$.
These are finite since the Gaussian reference logarithms are quadratic and
all outputs have finite energy. On $m$ independent copies of the block,
let $\exbR_X$ project onto eigenvalues of $\exro_X^{\otimes m}$ whose negative
base-two logarithms lie within $m\delta$ of $m S_X$, and let $\exbT_X$
use $\exsigref_X^{\otimes m}$ and $m C_X$ instead. Both have probability tending
to one under $\exro_X^{\otimes m}$ by the law of large numbers in their respective bases.

The projectors need not commute. For either marginal $\exbX=\exro_X^{\otimes m}$,
omitting subscripts, the gentle measurement bound gives
\[
 \exnorm{\exbT\exbR\exbX\exbR\exbT-\exbX}_1\le
 \exnorm{\exbR\exbX\exbR-\exbX}_1+\exnorm{\exbT\exbX\exbT-\exbX}_1=o(1).
\]
The same estimate holds on the joint state. Applying $\exbT_B\exbR_B$ on the receiver
side of $\exro_{BZ}^{\otimes m}$ gives a positive $\exom$ of trace at most one. By trace-norm contractivity of the compression and channel, with $\exHH$ as in Eq.~\eqref{ex:quad},
$\Psi^{\otimes km}(\exHH)$ is $o(1)$ from $\exro_Z^{\otimes m}$ in trace norm.
Also $\exom_{B^{km}}\le2^{-m(S_B-\delta)}\exbT_B$, whence
\[
 \exQ(\exom_{B^{km}}\mid\exsigref_B^{\otimes m})\le
 2^{m(C_B+\delta)}\Tr\exom_{B^{km}}^2\le2^{m(D_B+2\delta)} .
\]
The effect $\exbA=\exbT_Z\exbR_Z\exbT_Z$ succeeds with probability $1-o(1)$ on the
processed compression and $\Tr\exbA\exsigref_Z^{\otimes m}\le2^{-m(D_Z-2\delta)}$
since $\operatorname{rank}(\exbR_Z)\le 2^{m(S_Z+\delta)}$. The weighted Cauchy--Schwarz inequality and Eq.~\eqref{ex:quad}
now imply
\[
 (1-o(1))^2\le
 2^{m[\theta(D_B+2\delta)-D_Z+2\delta]} .
\]
Taking $m\to\infty$ and then $\delta\to0^+$ proves
Eq.~\eqref{ex:goal} for every $k$.

\paragraph{Attainment and uniqueness.}
Equation~\eqref{ex:line} and the displacement argument give
\[
 \exIc(\exro,\Phi^{\otimes k})\le
 k\exIth(E)+\exIth'(E)\Delta-(1-\theta)D_B\le k\exIth(E)
 \qquad(\Delta\le0).
\]
The product $\exta_E^{\otimes k}$ attains the bound. If $\theta<1$,
equality forces $D_B=0$. The characteristic function of the
receiver equals the input characteristic function at frequencies
scaled by $\sqrt\eta$ times a nonvanishing Gaussian. Hence the
channel is injective and the thermal product is the unique maximizer.
The regularized coding theorem~\cite[Theorem~5]{WQ} applies
because the number Hamiltonian has a finite partition function
at every positive inverse temperature and the output entropy
is bounded at bounded input energy. This proves
Theorem~\ref{thm:exact}.

\subsection{Thresholds and the unconstrained limit}
\label{ex:thresholds}
Set $t=\sqrt{E/(1+E)}$ and
$H_r=1+[r+(1+r)\nu]d$. To compare sufficient conditions,
write the ratio of the two sides of Eq.~\eqref{eq:exacttest}
with $\varphi$ replaced by $r$ as
\begin{equation}
 F_r=d\left[H_r^2-(H_r-1)^2t^2\right]
       \left(\frac{\sqrt{1+\nu}}{t}+\sqrt\nu\right)^2.
 \label{eq:methods-threshold}
\end{equation}
Pirandola's criterion~\cite[Eq.~(3)]{Pirandola26} for thermal loss
is $F_2\le1$. Theorem~\ref{thm:exact} gives $F_\varphi\le1$.
Both factors decrease with $E$, and $F_r$ increases with $r,d,\nu$.
Thus the new criterion strictly lowers the sufficient transmissivity
at fixed positive $E,\nu$. Equation~\eqref{eq:limiting-energies} follows by setting $F_r=1$
at $\nu=0$ and solving for $E$.
For $E_0>E_r(\eta)$ the unique positive root of $F_r(\eta,E_0,\nu_*)=1$
gives a common cutoff for every $E\ge E_0$ and every larger
transmissivity. If $d+2rd^2\ge1$, no finite budget passes the test.

At $\eta=4/5$ and $E=1$, the root of $F_\varphi=1$ in
Eq.~\eqref{eq:methods-threshold} satisfies
$0.001468888541<\nu_*<0.001468888542$, whereas $F_2=17/16$
already at $\nu=0$. For Fig.~\ref{fig:optimality-intervals}(b),
the same test at $\nu=10^{-3}$ gives
\[
 \begin{aligned}
 0.725423344037&<\eta_{\rm suff}(10,10^{-3})<0.725423344038,\\
 0.798932738431&<\eta_{\rm suff}(1,10^{-3})<0.798932738432 .
 \end{aligned}
\]
For each bracket we evaluate Eq.~\eqref{eq:exacttest} at the
two rational endpoints.
Bound each square root $\sqrt x$ between
$10^{-25}\lfloor\sqrt{10^{50}x}\rfloor$ and that value plus
$10^{-25}$, using integer square roots after rounding
$10^{50}x$ down. The resulting intervals for the ratio of the
two sides lie strictly on opposite sides of one.

\paragraph{Unconstrained capacity.}
If
\[
 d(1+2Kd)<(\sqrt{1+\nu}+\sqrt\nu)^{-2},
\]
the finite-energy test holds at all sufficiently large $E$. Taking
the limit gives
\[
 Q_\infty=\log_2\frac\eta{1-\eta}-g(\nu).
\]
Indeed $Q_\infty=\sup_{E<\infty}Q_E$ and
$c=pE+O(1)$, $f\to\nu$ as $E$ grows, while
$g(x)=\log_2(\mathrm e x)+o(1)$ at large $x$.
The capacity formula also holds at equality in the limiting
test. Decrease the bath occupation to $\nu'<\nu$ so that the
criterion becomes strict. The channel at $\nu$ is obtained from
that at $\nu'$ by adding classical displacement noise of variance
$p(\nu-\nu')$. Data processing followed by $\nu'\to\nu^-$
gives the upper bound and thermal inputs give the lower bound.

In the limit of vanishing positive noise the new sufficient condition is
\[
 \eta>\frac{2}{2+(\sqrt{1+8\exPhiCon}-1)/(2\exPhiCon)}
 \simeq0.703009 ,
\]
compared with the earlier limiting value $(7-\sqrt{17})/4\simeq0.719224$~\cite{MeleVthree,Pirandola26}.
At $\eta=0.8$ the limiting test reaches equality at
$0.099586689127<\nu_*<0.099586689128$ with $K=2+3\nu$,
and at $0.129167078320<\nu_*<0.129167078321$ with
$K=\varphi+(1+\varphi)\nu$. The same rational square-root
enclosures used above verify both brackets, with $1/E=0$.
These comparisons concern sufficient conditions only.
\endgroup
\section{Thermal optimality and its failure at two energies of the same channel}
\label{app:contrast}
\begingroup
\newcommand{\ctI}{I_{\rm th}}
\newcommand{\ctB}{\mathcal B}
\newcommand{\ctW}{\mathcal W}
\newcommand{\ctT}{\hat\tau}
\newcommand{\ctX}{\hat X}
\newcommand{\ctF}{\hat F}
\newcommand{\ctZ}{\Psi}
\newcommand{\ctrho}{\hat\rho}
\newcommand{\ctsi}{\hat\sigma}
\newcommand{\ctket}[1]{\lvert #1\rangle}
\newcommand{\ctbra}[1]{\langle #1\rvert}

The high-energy assertion in Theorem~\ref{thm:contrast} follows from
Theorem~\ref{thm:exact} and Appendix~\ref{ex:thresholds}. We first
prove Proposition~\ref{prop:boundaries} for all finite $E,\nu>0$.
For $E=\nu$ and small positive noise, a supporting line valid for
every Gaussian block then determines the Gaussian threshold.
In the two intervals of Fig.~\ref{fig:optimality-intervals}(b)
at $E=\nu$, we improve either the thermal input itself or the
active thermal mode in an optimal time-sharing scheme.

\subsection{Monotonicity and a supporting line for Gaussian blocks}
\label{ct:support}
Let $p=1-\eta$, $d=p/\eta$, $\Phi=\Phi_{\eta,\nu}$ and
$\ctZ=\Phi^c$ with the bath purifier included. In this appendix use
natural logarithms and put $J(\ctrho)=(\ln2)I_c(\ctrho,\Phi^{\otimes n})$
for an $n$-mode input. Write $I(e)=(\ln2)\ctI(e)$,
$g_{\rm n}(x)=(\ln2)g(x)$ and $\beta_x=g_{\rm n}'(x)=\ln(1+1/x)$.
We will show that for $0<\nu\le0.0015$ and $\eta_{\rm g}(\nu,\nu)\le\eta<1$,
every Gaussian input satisfies
\begin{equation}
 J(\ctrho)\le nI(\nu)+I'(\nu)(T-n\nu),\qquad
 T=\sum_{i=1}^n\Tr\ctrho\,\hat a_i^\dagger\hat a_i,\qquad I'(\nu)>0 .
 \label{ct:line}
\end{equation}
The derivative is with respect to the signal energy at fixed bath occupation.
This inequality allows unequal energies, arbitrary squeezing and correlations.
It also holds after averaging the rates and energies of different Gaussian blocks.

\paragraph{Thermal references.}
For signal occupation $e>0$, the receiver occupation is $b=\eta e+p\nu$.
A two-mode squeeze on the environment, of parameter $r$ given below,
diagonalizes the complementary state to $\ctT_c\otimes\ctT_f$, where
\begin{align}
 D_e&=\sqrt{[1+pe+(1+\eta)\nu]^2-4\eta\nu(1+\nu)},&
 \tanh(2r)&=\frac{2\sqrt{\eta\nu(1+\nu)}}{1+pe+(1+\eta)\nu},\nonumber\\
 c&=[D_e-1+p(e-\nu)]/2,& f&=[D_e-1-p(e-\nu)]/2 .
 \label{ct:occupations}
\end{align}
In particular $I(e)=g_{\rm n}(b)-g_{\rm n}(c)-g_{\rm n}(f)$.
One has $c(1+f)=pe(1+\nu)$, $f(1+c)=p\nu(1+e)$ and
$c'=p\cosh^2r$, $f'=p\sinh^2r$. For an input of total energy $T$, write $D_B,D_Z$ for its
output relative entropies with respect to the corresponding
outputs of $\ctT_e^{\otimes n}$. The cross-entropy identity
of Pirandola~\cite[Lemma~1, Eq.~(B3)]{Pirandola26}, derived in
Eq.~\eqref{ex:line}, reads in nats
\begin{equation}
 J(\ctrho)=nI(e)+I'(e)(T-ne)+D_Z-D_B .
 \label{ct:identity}
\end{equation}
\paragraph{Proof of Proposition~\ref{prop:boundaries}.}
For $\eta_1<\eta_2$, apply the cascade~\cite[Eq.~(S91)]{MeleVthree}
$\Phi_{\eta_1,\nu}=\Phi_{\eta_1/\eta_2,\nu}\circ\Phi_{\eta_2,\nu}$
to both the input and the thermal reference.
The second attenuator processes the receiver output at $\eta_2$ into
that at $\eta_1$. In the opposite direction, tracing its environment
out of the full cascade environment recovers the first environment.
Here both bath purifiers are included, and complementary channels
agree up to isometries on their supports. Data processing therefore gives
\[
 D_B(\eta_1)\le D_B(\eta_2),\qquad D_Z(\eta_1)\ge D_Z(\eta_2).
\]
In either optimization we can center the input and displace one
mode to reach $T=nE$. Displacements preserve Gaussianity and act
by unitaries on both outputs. With $e=E$, Eq.~\eqref{ct:identity}
now gives the excess over the thermal rate as $(D_Z-D_B)/(n\ln2)$
bits per use. This is nonincreasing in $\eta$ for every such input.
Taking the supremum over inputs and block lengths preserves the
inequality. For $Q_E$, repeating any admissible block shows that
this supremum equals the regularized rate.

Both optimized rates are nondecreasing by data processing for
coherent information. Combining this with the gap ordering, we
obtain, for $C(\eta)$ equal to $G_E$ or $Q_E$ and $I_\eta=\ctI(E)$,
\[
 0\le C(\eta_2)-C(\eta_1)\le I_{\eta_2}-I_{\eta_1}.
\]
Thus continuity of $I_\eta$ implies continuity of both gaps.
Each gap is nonnegative and nonincreasing, so its zero set is a
relatively closed upper interval. Theorem~\ref{thm:exact} covers
$\eta$ near one. Near $1/2$, pure loss of transmissivity
$t=\eta/(1+p\nu)<1/2$ followed by a quantum-limited amplifier
of gain $1+p\nu$ realizes the channel. Hence
$I_\eta\le g(tE)-g((1-t)E)<0$, while vacuum gives zero.
Both thresholds are interior, and $G_E\le Q_E$ orders them.
\hfill$\square$

For the unconstrained Gaussian optimum, a related comparison
follows from Mele et al.~\cite[Eqs.~(S63), (S82)--(S83), (S92)]{MeleVthree}.
Their derivative bound controls the growth of the two-mode objective
relative to the thermal rate on a parameter domain independent of $\eta$.
The argument above works directly at fixed energy for both input classes.

\paragraph{Slope and intercept.}
The relative-entropy inequalities hold for arbitrary $T$ and
reference energy $e>0$. In Eq.~\eqref{ct:identity}, a displaced
thermal product with $T>ne$ gives $D_B-D_Z=I'(e)(T-ne)$, while
one vacuum mode gives $D_B-D_Z=I(e)-eI'(e)$. Thus both the slope
and the intercept of the thermal tangent are nondecreasing in $\eta$.

\paragraph{Separating thermal energy from anomalous moments.}
Take $0.55\le\eta\le0.69$, $0<\nu\le0.0015$ and $k=2\eta-1$.
Displacements leave $J$ unchanged
and consume energy, so we may center the Gaussian input. Write
$N_{ij}=\langle\hat a_j^\dagger\hat a_i\rangle$ and
$A_{ij}=\langle\hat a_i\hat a_j\rangle$. The positivity of second
moments and its Schur complement give
\begin{equation}
 \begin{pmatrix}N&A\\ A^\dagger&I_n+N^{\mathsf T}\end{pmatrix}\succeq0,\qquad
 M=A(I_n+N^{\mathsf T})^{-1}A^\dagger,\qquad N_0=N-M\succeq0 .
 \label{ct:moments}
\end{equation}
Here $I_n$ is the identity matrix. Let $e_i$ be the eigenvalues of $N_0$.
The centered Gaussian state with moments $(N_0,0)$ is a passive
rotation of a product of thermal states. Passive covariance gives it
coherent information $\sum_i I(e_i)$ in nats. We claim that
\begin{equation}
 J(\ctrho)\le\sum_i I(e_i)+(k\ln2+0.253)\Tr M,\qquad
 \sum_i e_i+\Tr M=T .
 \label{ct:gauss}
\end{equation}

We use the Gaussian entropy integral and elimination of the bath
purifier as in Mele et al.~\cite{MeleVthree}. For covariance $V$,
the entropy in nats equals a dimension-dependent constant plus
$\tfrac12\int_0^1\ln\det(V-tH)\,dt$, where $H=i\Omega_n$.
This follows by Williamson diagonalization and
$\tfrac12\int_0^1\ln(x^2-t^2)\,dt=g_{\rm n}((x-1)/2)-\ln(\mathrm e/2)$
for $x\ge1$. Pure modes have integrable endpoint singularities.
Set $v=1+2\nu$, $Y_t=vI_{2n}-tH$, $L=\diag(I_n,-I_n)$.
The receiver matrix in the integral is $\eta(V-tH+dY_t)$.
The complementary matrix in mode groups is
\[
 \begin{pmatrix}
 pV+\eta vI_{2n}-tH&\sqrt{\eta(v^2-1)}L\\
 \sqrt{\eta(v^2-1)}L&Y_t
 \end{pmatrix}.
\]
Since $LY_t^{-1}L=Y_t/(v^2-t^2)$, its upper Schur complement
is $p(V-tH+uY_t)$, with $u=(1-t^2)/[d(v^2-t^2)]$.
In the complex basis given by the rows of
$2^{-1/2}\left(\begin{smallmatrix}I_n&iI_n\\ I_n&-iI_n\end{smallmatrix}\right)$,
the matrix $(V-tH+xY_t)/2$ becomes
\begin{equation}
 B_x=\begin{pmatrix}N+a_x&A\\A^\dagger&N^{\mathsf T}+b_x\end{pmatrix},
 \quad a_x=s+x(s+\nu),\quad b_x=1-s+x(1-s+\nu),\quad
 u=\frac{s(1-s)}{d(s+\nu)(1-s+\nu)} ,
 \label{ct:matrix}
\end{equation}
where $s=(1-t)/2$ and $x=d,u$. Scalars added to matrices multiply
the identity. The input-independent factors cancel on subtraction
of the rate at $(N_0,0)$. Taking the lower block Schur complement gives
\begin{align}
 J(\ctrho)-\sum_i I(e_i)&=\int_0^{1/2}(U_d-U_u+\ell_d-\ell_u)\,ds,\label{ct:integral}\\
 U_x&=\ln\det(N^{\mathsf T}+b_x)-\ln\det(N_0^{\mathsf T}+b_x),\nonumber\\
 \ell_x&=\ln\det(N_0+a_x+K_x)-\ln\det(N_0+a_x),\qquad
 K_x=M-A(N^{\mathsf T}+b_x)^{-1}A^\dagger .\nonumber
\end{align}

Since $b_x\ge1/2$, integrating the log determinant derivative
gives $0\le U_x\le2\Tr M$. Also
$b_u-1=s[(1-s)/(d(s+\nu))-1]\ge0$, so $\ell_u\ge0$.
If $b_d\le1$ then $\ell_d\le0$. When $b_d>1$ and $u\ge d$,
we have $b_u\ge b_d$ and the scalar identity
\[
 \frac{1-1/b_x}{a_x}
 =\frac{\eta p(1+2\nu)}{(s+p\nu)(1-s+p\nu)}-\frac1{b_x},
 \qquad x=d,u ,
\]
implies $(1-1/b_u)/(1-1/b_d)\ge a_u/a_d$.
For each eigenvalue $y\ge0$ of $N^{\mathsf T}$, the ratio
of $(y+1)^{-1}-(y+b_x)^{-1}$ at $x=u$ to that at $x=d$
equals $(b_u-1)(y+b_d)/[(b_d-1)(y+b_u)]$ and is smallest at zero.
Thus $K_u\succeq(a_u/a_d)K_d\succeq0$ and
$N_0+a_u\preceq(a_u/a_d)(N_0+a_d)$.
The increment $\ln\det(B+K)-\ln\det B$ increases with $K\succeq0$
and decreases with $B\succ0$, as seen from
$\ln\det(I_n+K^{1/2}B^{-1}K^{1/2})$.
Scaling both matrices by the same factor leaves this increment
unchanged. Hence $\ell_u\ge\ell_d$ without any commutation assumption.

Only $u<d$ can give a positive contribution from $\ell_d-\ell_u$.
Here $s(1-s)<p^2\nu(1+\nu)/k$, with $k=2\eta-1$. For later use,
$K_d\preceq M$ and $a_d\ge d\nu$ already give a coefficient
$1+2p^2(1+\nu)/(dk)$ in Eq.~\eqref{ct:gauss} for any $d<1$
with $d(1+2\nu)\le1$. We sharpen both terms of the integral
on $0.55\le\eta\le0.69$, $0<\nu\le0.0015$.

First, integrate the two log determinant derivatives along the
same segment from $N_0^{\mathsf T}$ to $N^{\mathsf T}$. The
difference of resolvents has largest positive part at eigenvalue
zero, so
\[
 U_d-U_u\le (1/b_d-1/b_u)_+\Tr M\le \frac{k}{1-s}\Tr M .
\]
Indeed $b_d=(1-s+p\nu)/\eta$ and
$b_u=(1-s)(s+p\nu)/[p(s+\nu)]\le(1-s)/p$.
The integral contributes at most $k\ln2$ times $\Tr M$.

Second, $u<d$ implies $s<0.0031$ and $1\le b_u<b_d<2$.
For $y\ge0$ we have $(y+1)b_ub_d\le(y+b_u)(y+b_d)$.
Applying this inequality to $N^{\mathsf T}$ gives
$0\preceq K_d-K_u\preceq(1/b_u-1/b_d)M$.
Since $a_d\ge a_u$, replacing $a_u$ by $a_d$ can only decrease
$\ell_u$. Thus
\[
 \ell_d-\ell_u\le\frac{\Tr(K_d-K_u)}{a_d},\qquad
 \frac{1/b_u-1/b_d}{a_d}
 =\frac{\eta[p^2\nu(1+\nu)-ks(1-s)]}
 {(1-s)(1-s+p\nu)(s+p\nu)^2}.
\]
Bounding the first two denominator factors below by $0.996$
each and integrating $(s+p\nu)^{-2}$ over $[0,\infty)$ gives
a coefficient at most $\eta p(1.0015)/0.996^2<0.253$.
This proves Eq.~\eqref{ct:gauss}.

\paragraph{The Gaussian threshold at $E=\nu$.}
At fixed bath occupation define the intercept
$\mathcal A(e)=I(e)-eI'(e)$ and the rate per photon $R(e)=I(e)/e$,
so $R'(e)=-\mathcal A(e)/e^2$. We show that for $0<\nu\le0.0015$
\begin{equation}
 \eta_{\rm g}(\nu,\nu)\ \text{is the unique root of}\
 \mathcal A(\nu)=0,\qquad 0.68<\eta_{\rm g}(\nu,\nu)<0.69 .
 \label{ct:root}
\end{equation}
At $e=\nu$ one has $b=\nu$, $c=f=h$ and $h(1+h)=p\nu(1+\nu)$.
Using $I'(\nu)=\eta\beta_\nu-p(1+2\nu)\beta_h/(1+2h)$ gives
\begin{align}
 B_0(\eta,\nu)&=\mathcal A(\nu)/\nu
 =\frac{L}{\nu}+p\ln p+2p\ln\frac{1+\nu}{1+h}-W\beta_h,\nonumber\\
 L&=\ln(1+\nu)-2\ln(1+h),\qquad
 W=\frac{2ph(\nu-h)}{(1+h)(1+2h)} .
 \label{ct:intercept}
\end{align}
Its limit at zero noise is $k+p\ln p$. For $0.68\le\eta\le0.69$
it decreases strictly with $\nu$. Indeed, dots now differentiate
along $e=\nu$, giving
$\dot h=p(1+2\nu)/(1+2h)<0.321$ and
$\ddot h=2p\eta/(1+2h)^3>0.42$. Thus
$\ddot L=-(1+\nu)^{-2}-2\ddot h/(1+h)+2\dot h^2/(1+h)^2<-1.62$
and $\frac{d}{d\nu}(L/\nu)=\int_0^1 t\ddot L(t\nu)\,dt<-0.81$.
Both $\nu-h$ and $h/[(1+h)(1+2h)]$ increase since $\dot h<1$
and $2h^2<1$. Hence $-\frac{d}{d\nu}(W\beta_h)\le 2p\nu\dot h$,
so $\dot B_0<-0.81+2p+2p\nu\dot h<-0.169$.

Now $B_0(0.68,0)<-0.004$ and $B_0(0.69,0.0015)>0.016$.
For fixed positive noise the vacuum comparison makes $B_0$
nondecreasing in $\eta$. Analyticity and the two signs imply a
unique root, increasing with $\nu$. Denote it provisionally by
$\eta_*(\nu)$. At $\nu=10^{-3}$ we obtain
\begin{equation}
 0.682341871601<\eta_*(10^{-3})<0.682341871602 .
 \label{ct:bracket}
\end{equation}
Its limit as $\nu\to0^+$ lies in $(0.682155567100,0.682155567101)$.
For these brackets we test opposite signs using rational enclosures
of the square root and the logarithms. After reduction to $1\le x\le2$,
sum $2\sum_{m=0}^{23}t^{2m+1}/(2m+1)$ with $t=(x-1)/(x+1)$.
The omitted tail is at most $2t^{49}/[49(1-t^2)]$.
The same enclosures verify the scalar estimates below.

\paragraph{Sufficiency of the zero intercept.}
At $\eta=\eta_*(\nu)$ we prove that $R$ attains its global
maximum at $\nu$. From Eq.~\eqref{ct:occupations},
$0\le f'=c'-p=p(\nu-f)/D_e\le p\nu$ and $f''=c''=-2c'f'/D_e$.
In particular $0\le c-pe=f-p\nu\le pe\nu$ and
\[
 eI''(e)=-\frac{\eta^2e}{b(1+b)}
 +\frac{e(c')^2}{c(1+c)}+\frac{e(f')^2}{f(1+f)}
 +\frac{2ec'f'}{D_e}(\beta_c+\beta_f).
\]
For $0<e\le\nu/2$ this is at least
$p/[(1+\nu)(1+c)]-\eta^2e/b$. Integrating
$\mathcal A'(e)=-eI''(e)$ from vacuum gives
\[
 \frac{\mathcal A(e)}e
 \le \eta-\frac{p}{(1+\nu)(1+c)}
 -\frac{p\nu}e\ln\!\left(1+\frac{\eta e}{p\nu}\right)
 \le 0.69-\frac{0.31}{1.003}-0.62\ln(1+0.68/0.64)<0 .
\]
Here $\ln(1+x)/x$ decreases. On $\nu/2\le e\le0.05$,
$b\le1.32e$, $b<0.036$ and
\[
 eI''(e)\le-\frac{0.68^2}{1.32(1.036)}+p(1+\nu)^2+ep\nu
 +2ep^2(1+\nu)\nu(\beta_{pe}+\beta_{p\nu})<-0.016 .
\]
The positive errors are bounded using that $x\beta_{px}$ increases with $x$.
Hence $\mathcal A$ increases through zero at $\nu$, proving
the claim up to $0.05$. At larger energies thermal loss is pure
loss followed by classical displacement noise. Data processing gives
\begin{align*}
 R(e)&\le\frac{g_{\rm n}(\eta e)-g_{\rm n}(pe)}e
 \le k\beta_{pe}\le0.38\beta_{0.0155}<1.94,\\
 R(\nu)&=I'(\nu)\ge(0.68-0.32\cdot1.003)\beta_{0.0015}
 -0.32\cdot1.003\ln(1/0.31)>1.94 .
\end{align*}
The last bound uses $h\ge p\nu$ and $\beta_h\le\beta_\nu+\ln(1/p)$. Thus $I(e)\le eI'(\nu)$
globally, with $I'(\nu)>k\ln2+0.253$. Equation~\eqref{ct:gauss}
proves Eq.~\eqref{ct:line} at the root. The ordering of $D_B-D_Z$
and $I'(\nu)$ proves it for all larger $\eta$. The thermal rate
is positive there since the intercept is nonnegative and the slope
is positive. Below the root $\mathcal A(\nu)<0$, so $R(e)>R(\nu)$
for $e$ slightly above $\nu$. Time sharing this thermal state with
vacuum strictly improves the rate. This proves Eq.~\eqref{ct:root}.

\subsection{A one-mode perturbation with unchanged photon probabilities}
\label{ct:perturb}
We now work at $E=\nu$ and allow $\eta$ to vary.
The key simplification is that both complementary thermal occupations
equal $h$. A coherence between two photon numbers at the input can
induce a coherence between environmental states with equal total
photon number. Such a term has no suppression from unequal thermal
eigenvalues. The receiver, by contrast, retains the full photon-number
difference.

\paragraph{Controlling the entropy change.}
For a faithful state $\ctsi$ with eigenvalues $\sigma_i$ in its
eigenbasis, define the squared norms
\begin{equation}
 \ctB_{\ctsi}(\ctX)=\sum_{i,k}
 \frac{|X_{ik}|^2}{\sqrt{\sigma_i\sigma_k}}
 F(\ln \sigma_i-\ln \sigma_k)
 \le \ctW_{\ctsi}(\ctX)=\sum_{i,k}
 \frac{|X_{ik}|^2}{\sqrt{\sigma_i\sigma_k}},\qquad
 F(y)=\frac{y}{2\sinh(y/2)},\quad F(0)=1 .
 \label{ct:forms}
\end{equation}
For a Hermitian traceless perturbation satisfying
$-\delta\ctsi\le\ctX\le\delta\ctsi$, $0<\delta<1$,
the relative entropy in nats satisfies
\begin{equation}
 \frac{\ctB_{\ctsi}(\ctX)}{2(1+\delta)}
 \le D(\ctsi+\ctX\Vert\ctsi)
 \le\frac{\ctB_{\ctsi}(\ctX)}{2(1-\delta)} .
 \label{ct:bounds}
\end{equation}
In finite dimensions the first derivative of
$D(\ctsi+t\ctX\Vert\ctsi)$ at zero vanishes.
Its second derivative is $\ctB_{\ctsi+t\ctX}(\ctX)$ by the divided
difference of the logarithm. The kernel of this form for a state
$\hat\omega$ is $\int_0^1[(1-u)L_{\hat\omega}+uR_{\hat\omega}]^{-1}du$
on Hilbert--Schmidt operators, with $L,R$ denoting left and right
multiplication. Order reversal of the inverse gives the two factors
in Eq.~\eqref{ct:bounds} after integrating twice.
For infinite dimension, compress to increasing finite spectral
subspaces and collect the discarded mass in one orthogonal flag.
The compressed relative entropies converge by data processing
and lower semicontinuity, since both flagged states converge in
trace norm to the originals with zero flag mass.
The retained sum increases to $\ctB_{\ctsi}(\ctX)$ and the flag
term is at most $\delta^2$ times the discarded reference mass.

We will use contraction of the $\ctB$ norm by a channel on
perturbations of finite $\ctW$ norm with zero diagonal in the
reference eigenbasis. For finite spectral truncations this follows
from data processing applied to Eq.~\eqref{ct:bounds} after scaling
the perturbation to zero. The output inherits the same order bounds.
The truncations converge also in trace norm by
$\|\ctX\|_1\le\|\ctsi^{1/4}\|_4^2\sqrt{\ctW_{\ctsi}(\ctX)}$.
Termwise convergence and Fatou's lemma in the output sum then
give contraction for the limit. This argument applies in particular
to every tail discarded below.

\paragraph{Coherences generated by displacements.}
Let $s_x=\sqrt{x(1+x)}$, $q_x=x/(1+x)$,
$\pi_m(x)=(1-q_x)q_x^m$ and
$\ctT_x(z)=\hat D(z)\ctT_x\hat D(z)^\dagger$ for a displacement
of complex amplitude $z$. For an integer $k\ge0$ define
\begin{equation}
 \ctF_{x,k}=\frac{s_x^{k/2}}{\sqrt{k!}}
 \left.\partial_z^k\ctT_x(z)\right|_{z=0}
 =\frac{q_x^{k/4}}{(1+x)^{k/2}}
 \sum_{m\ge0}\sqrt{\binom{m+k}{k}}\,
 \pi_m(x)\ctket{m+k}\ctbra m .
 \label{ct:shift}
\end{equation}
The derivative treats $\bar z$ as independent.
Indeed the normal-ordered displacement formula is
$\ctT_x(z)=e^{-|z|^2/(1+x)}e^{z\hat a^\dagger/(1+x)}
\ctT_x e^{\bar z\hat a/(1+x)}$.
The expansion converges locally in trace norm, as can also be seen
by splitting $\ctT_x$ into two square roots and expanding each factor
in Hilbert--Schmidt norm using the geometric photon probabilities.
Equation~\eqref{ct:shift} gives
$\ctW_{\ctT_x}(\ctF_{x,k})=
\sum_{m\ge0}\binom{m+k}{k}(1-q_x)^{k+1}q_x^m=1$.
Every entry has the same number shift, so its squared $\ctB$ norm
is $F(k\beta_x)$.

For even $j\ge2$ put
$\ctX_\infty=(\ctF_{\nu,j}+\ctF_{\nu,j}^\dagger)/\sqrt2$.
Write $\ctsi_B=\ctT_\nu$ and use the diagonal complementary basis
$\ctsi_Z=\ctT_h\otimes\ctT_h$ of Eq.~\eqref{ct:occupations}.
The receiver maps the displaced thermal family to
$\ctT_\nu(\sqrt\eta\,z)$, so
\begin{equation}
 B:=\ctB_{\ctsi_B}(\Phi(\ctX_\infty))
   =\eta^j F(j\beta_\nu)
   \ge (\eta\sqrt q)^j,\qquad q=\frac{\nu}{1+\nu}.
 \label{ct:receiver}
\end{equation}
At the complementary output the two displacements are
$-\sqrt p\cosh(r)z$ and $\sqrt p\sinh(r)\bar z$.
By the product rule, the part of $\ctZ(\ctF_{\nu,j})$
with number shifts $(j-i,-i)$ is
\[
 \sqrt{\binom ji}\left(\frac{p s_\nu}{s_h}\right)^{j/2}
 (-\cosh r)^{j-i}(\sinh r)^i\,
 \ctF_{h,j-i}\otimes\ctF_{h,i}^{\dagger}.
\]
These terms and their adjoints occupy disjoint matrix entries.
Each product has unit squared $\ctW$ norm and acquires the factor
$F((j-2i)\beta_h)$ in its squared $\ctB$ norm. Retaining only
$i=j/2$ gives the factor $F(0)=1$.
Using $s_h=\sqrt p\,s_\nu$ and
$\cosh r\sinh r=\sqrt\eta\,s_\nu/D_\nu$ yields
\begin{align}
 \frac{\ctB_{\ctsi_Z}(\ctZ(\ctX_\infty))}{B}
 &\ge \binom{j}{j/2}
 \left(\frac{\sqrt d\,s_\nu}{D_\nu}\right)^j
 \frac{1}{F(j\beta_\nu)}
 \ge
 \left(\frac{2\sqrt d(1+\nu)}{\sqrt{1+4p\nu(1+\nu)}}\right)^j
 \frac{1-e^{-j\beta_\nu}}{(j+1)j\beta_\nu}.
 \label{ct:ratio}
\end{align}
The last inequality uses the largest coefficient in the binomial
expansion of $2^j$.

\paragraph{A finite perturbation and an explicit rate gain.}
Take $\eta=4/5$, $0<\nu\le0.00146888$ and
\[
 R=\ln(1/\nu)>6.5,\qquad j=2\lceil4R/\nu\rceil.
\]
The logarithm of the parenthesis on the right of Eq.~\eqref{ct:ratio}
is at least $\nu-\nu^2/2-0.4\nu(1+\nu)>\nu/2$.
Since $j+1\le9R/\nu$, $\beta_\nu\le2R$ and $1-e^{-j\beta_\nu}\ge1/2$,
the ratio is at least $e^{2R}/(324R^3)>4$.
Truncate the lower photon index in Eq.~\eqref{ct:shift} and define
\begin{align}
 \ctX_j&=\frac{q^{j/4}}{\sqrt2(1+\nu)^{j/2}}
 \sum_{m=0}^j\sqrt{\binom{m+j}j}\,\pi_m(\nu)
 \big(\ctket{m+j}\ctbra m+\ctket m\ctbra{m+j}\big),\nonumber\\
 \ctrho_j&=\ctT_\nu+\gamma\ctX_j,\qquad
 \gamma=2^{-j}q^{j/4}/16 .
 \label{ct:state}
\end{align}
Sandwiching $\ctX_j$ by $\ctT_\nu^{-1/2}$ gives a weighted shift
and its adjoint with total operator norm at most
$\sqrt{2\binom{2j}{j}}q^{-j/4}$. Thus the relative radius of
$\gamma\ctX_j$ is at most $\sqrt2/16<0.1$.
This proves positivity of $\ctrho_j$ and the diagonal is unchanged.

By $\binom{m+j}j\le2^{m+j}$, the omitted squared norm satisfies
\[
 \ctW_{\ctT_\nu}(\ctX_\infty-\ctX_j)
 =\sum_{m>j}\binom{m+j}j(1-q)^{j+1}q^m
 \le (4q)^j\le (5\sqrt q)^j B<0.01B .
\]
The contraction proved after Eq.~\eqref{ct:bounds} and the triangle
inequality imply that the environmental and receiver $\ctB$ norms
of the images of $\ctX_j$ are at least $1.9\sqrt B$ and at most
$1.1\sqrt B$, respectively. The relative radius bound passes
to both outputs. Equations~\eqref{ct:identity} and \eqref{ct:bounds},
now with $T=e=\nu$, give
\begin{equation}
 I_c(\ctrho_j,\Phi)-G_\nu
 \ge\frac{\gamma^2B}{2\ln 2}
 \left(\frac{1.9^2}{1.1}-\frac{1.1^2}{0.9}\right)
 >\frac1{256}\left(\frac{\eta q}{4}\right)^j .
 \label{ct:gain}
\end{equation}
The bound is very small but strictly positive throughout the stated
interval. Since Eq.~\eqref{ct:line} includes every one-mode Gaussian
state, $\ctrho_j$ is necessarily non-Gaussian.

\paragraph{A single mode at and above the Gaussian threshold.}
For $0<\nu\le0.0015$ and
$\eta_{\rm g}(\nu,\nu)\le\eta\le0.8+0.19\nu$, the exponential
base in Eq.~\eqref{ct:ratio} exceeds one. Squaring reduces this to
\[
 4-5\eta+4p(2-\eta)\nu+4p^2\nu^2>0 ,
\]
which holds since $4-5\eta\ge-0.95\nu$ and
$4p(2-\eta)>4(0.199)(1.199)>0.95$.
Take even $j$ large enough that the right side of Eq.~\eqref{ct:ratio}
exceeds four and $(4\sqrt q/\eta)^j<0.01$. This is possible since
$4\sqrt q<0.16<\eta$. Using $(4q)^j/B\le(4\sqrt q/\eta)^j$
in the tail estimate gives Eq.~\eqref{ct:gain} for this $j$ and hence
\begin{equation}
 Q_\nu^{(1)}>G_\nu=\ctI(\nu)>0 .
 \label{ct:single}
\end{equation}
In particular the interval contains every fixed
$\eta_\varphi<\eta\le4/5$. Intersecting this noise range with
the high-energy range of Theorem~\ref{thm:exact} proves
Theorem~\ref{thm:contrast}, with the explicit noise cutoff at $\eta=0.8$
from Appendix~\ref{ex:thresholds}.

\subsection{Non-Gaussian advantage below the Gaussian threshold}
\label{ct:active}
Let $0<\nu\le0.001$ and $0.55\le\eta<\eta_{\rm g}(\nu,\nu)$.
Here the Gaussian benchmark itself uses time sharing. We find
a more efficient active state and use the same fraction of active
modes, proving
\begin{equation}
 Q_\nu>G_\nu>\ctI(\nu),\qquad G_\nu>0 .
 \label{ct:allocated}
\end{equation}
This is a block statement at mean energy $\nu$. The individual
active mode has higher energy.

\paragraph{Locating the optimal active energy.}
Since $\mathcal A(e)<0$ on $0<e<\nu$ at the root, the vacuum
ordering gives $\mathcal A(e)<0$ on $0<e\le\nu$ below it.
Thus $R(e)$ increases up to and just beyond $\nu$. We will show
that a global maximizer $e_a$ satisfies
\[
 \nu<e_a<L\nu,\qquad R(e_a)>k\ln2+0.253,\qquad
 L=\begin{cases}100,&0.55\le\eta<0.60,\\30,&0.60\le\eta<\eta_{\rm g}(\nu,\nu).\end{cases}
\]
First test the left endpoint of each interval. For $w=y\nu$ put
\[
 H(y)=ky-(\eta y+p)\ln(\eta y+p)+py\ln(py)+p\ln p .
\]
The bounds $0\le g_{\rm n}(x)-x(1-\ln x)\le x^2/2$,
$c-pw=f-p\nu\le pw\nu$ and concavity give
\[
 R(w)\ge k\ln(1/\nu)+\frac{H(y)}{y}
 -\frac{p^2(y^2+1)\nu}{2y}-p\nu(\beta_{py\nu}+\beta_{p\nu}).
\]
At $(\eta,y,L)=(0.55,10,100)$ and $(0.60,4,30)$ this lower bound
exceeds $0.36$ and $0.95$, respectively. It exceeds $k\beta_{pL\nu}$
by more than $0.04$ and $0.06$, respectively. Both checks reduce
to $\nu=0.001$, since $\nu\beta_{z\nu}$ increases for $z>0$
and $\beta_{pL\nu}-\ln(1/\nu)=\ln[(1+pL\nu)/(pL)]$ increases.
Thus $R(w)>R(e)$ for all $e\ge L\nu$ by the pure-loss bound.
For each such $e$, $R(w)-R(e)=\int_w^e\mathcal A(t)t^{-2}dt$
is nondecreasing in $\eta$, extending the comparison through
the interval. Also $\partial_p c=c(1+c)/(pD_e)$ and
$\partial_p f=f(1+f)/(pD_e)$ are positive at fixed signal and
bath energies. Since $\partial_\eta b=e-\nu$, we have
$\partial_\eta R(10\nu)\ge0.9\beta_{0.01}>2\ln2$ throughout, so the first test alone gives the required
bound on the maximum relative to $k\ln2+0.253$.
Continuity on $[\nu,L\nu]$ now gives $e_a$.

Equation~\eqref{ct:gauss} implies $J(\ctrho)\le R(e_a)T$ for
every Gaussian input. Using $\ctT_{e_a}$ on $\lfloor n\nu/e_a\rfloor$
modes and vacuum on the others attains this bound per use in
the limit, so $(\ln2)G_\nu=\nu R(e_a)$.

\paragraph{Unequal shifts of the two environmental modes.}
Use Eq.~\eqref{ct:shift} at signal energy $e=e_a$ and keep the
bath at $\nu$. Define
$\ctX=(\ctF_{e,j}+\ctF_{e,j}^\dagger)/\sqrt2$.
For the reference outputs $\ctsi_B=\ctT_b$ and
$\ctsi_Z=\ctT_c\otimes\ctT_f$ the squared receiver norm is
$(\eta s_e/s_b)^j F(j\beta_b)$. The environmental term with
shifts $(j-i,-i)$ contributes
\[
 \binom ji\left(\frac{p s_e\cosh^2 r}{s_c}\right)^{j-i}
 \left(\frac{p s_e\sinh^2 r}{s_f}\right)^i
 F(z),\qquad z=(j-i)\beta_c-i\beta_f ,
\]
by the same product rule as in Eq.~\eqref{ct:ratio}. For $z\ge0$,
$F(z)\ge e^{-z/2}$. Using $s_xe^{\beta_x/2}=1+x$ and
$s_xe^{-\beta_x/2}=x$ gives
\begin{align}
 \frac{\ctB_{\ctsi_Z}(\ctZ(\ctX))}{\ctB_{\ctsi_B}(\Phi(\ctX))}
 &\ge\binom ji A_1^{j-i}A_2^i\,\frac{1-e^{-j\beta_b}}{j\beta_b},
 \label{ct:unequal}\\
 A_1&=\frac{d(1+b)\cosh^2 r}{1+c},\qquad
 A_2=\frac{d(1+b)\sinh^2 r}{f} .\nonumber
\end{align}
Here $(1+b)^2-D_e^2=e[k(2+e)-2p\nu]>0$.
The identities $\cosh^2r=(1+c+\nu)/D_e$,
$\sinh^2r=(\nu-f)/D_e$ and $(\nu-f)(1+c+\nu)=\eta\nu(1+\nu)$
therefore imply
\[
 A_1\ge d,\qquad
 A_2=\frac{(1+b)(1+\nu)(1+c)}{(1+e)D_e(1+c+\nu)}
 \ge\frac1{1+e}.
\]
Since $e>\nu$, we have $c>f$ and
$\beta_f-\beta_c\le\ln(c/f)\le\ln[L(1+\nu)]$.
For $L=100$ take $t=i/j=1/4$. Then $c\le0.045045$,
$2\beta_c>6.2>\ln(100.1)$, $A_1>0.66$ and $A_2>0.90$.
For $L=30$ take $t=1/3$. Then $c\le0.012012$,
$\beta_c>4.4>\ln(30.03)$, $A_1>0.44$ and $A_2>0.96$.
In both cases $z\ge0$ and
\[
 \binom ji A_1^{j-i}A_2^i\ge
 \frac{1}{j+1}\left[
 \left(\frac{A_1}{1-t}\right)^{1-t}
 \left(\frac{A_2}{t}\right)^t\right]^j .
\]
Indeed $i$ is a mode of the binomial law with parameters $j,t$.
The bracket raised to the fourth or third power exceeds $2.45$
or $1.25$, respectively. Thus Eq.~\eqref{ct:unequal} exceeds
one for some finite $j$ divisible by the chosen denominator.

Fix such a $j$. Truncating the lower index $m$ in Eq.~\eqref{ct:shift}
at a sufficiently large finite value preserves the strict comparison
by contraction of the $\ctB$ norm and convergence in $\ctW$.
The truncated shift has finite support and zero diagonal, so adding
a sufficiently small multiple to $\ctT_e$ preserves positivity and
energy. Equations~\eqref{ct:bounds} and \eqref{ct:identity} give
a strict gain $\Delta I>0$ in bits over $\ctI(e)$. With the same
fraction of active modes as above, the gain over $G_\nu$ tends
to $(\nu/e_a)\Delta I>0$ bits per use, proving Eq.~\eqref{ct:allocated}.
\endgroup
\section{Optimal Gaussian encoding at low noise}
\label{app:envelope}
\begingroup
We prove Proposition~\ref{prop:envelope}. Fix $1/2<\eta<1$ and put
$p=1-\eta$, $d=p/\eta$ and $k=2\eta-1$. As in
Appendix~\ref{app:contrast}, let $I(e)=(\ln2)I_{\rm th}(e)$
and $J(\hat\rho)=(\ln2)I_c(\hat\rho,\Phi^{\otimes n})$.
We need a noise cutoff independent of the number of modes and the
energy budget. Away from vacuum we compare output relative entropies.
Near vacuum we use the large slope of the thermal rate to control
the energy spent on squeezing.

\subsection{Uniform tangent bound away from vacuum}
Fix $e_0>0$. For all sufficiently small $\nu>0$ depending only on
$\eta,e_0$, we claim that for every $E\ge e_0$ and Gaussian input
of total energy $T$,
\begin{equation}
 J(\hat\rho)\le nI(E)+I'(E)(T-nE).
 \label{ge:tangent}
\end{equation}
It suffices to consider centered inputs. Indeed $I'(E)>0$ throughout
this interval once the claim for centered inputs holds. In that case
the thermal curve is concave there and bounded below at infinity,
so the derivative is nonnegative. The strict comparison below for
distinct thermal states then rules out a vanishing derivative.
Removing a displacement preserves $J$ and reduces the energy.

\paragraph{An integral with a nonnegative integrand.}
Let $V$ be the centered input covariance and put
$H=i\Omega_n$, $v=1+2\nu$, $w=1+2E$ and $S=V-wI_{2n}$.
In the following matrix formulas a scalar added to a matrix
multiplies the identity. For $0\le t<1$ set
\[
 Y_t=vI_{2n}-tH,\qquad
 A_x=wI_{2n}-tH+xY_t,\qquad B_x=A_x+S,\qquad
 u(t)=\frac{1-t^2}{d(v^2-t^2)} .
\]
The determinant reduction in Appendix~\ref{app:contrast} gives
\begin{align}
 2(D_B-D_Z)&=\int_0^1\!\int_d^{u(t)} K_x(t)\,dx\,dt,\label{ge:response}\\
 K_x(t)&=\Tr\!\left[Y_t A_x^{-2}S B_x^{-1} S\right]\ge0 .\nonumber
\end{align}
Here the relative entropies are evaluated against the outputs of
$\hat\tau_E^{\otimes n}$. To see the identity, subtract the entropy
change from its first variation at the reference for each output.
That first variation equals the change in cross entropy. In the
thermal basis of the reference both are the sum of the changes in
mode occupations weighted by $\beta_b$ at the receiver or
$\beta_c,\beta_f$ at the environment, as follows by differentiating
the entropy integral with diagonal reference covariance.
All reference occupations are positive.
After eliminating the bath purifier, the integrand of twice the
relative entropy is therefore
\[
 L_x(t)=\Tr(A_x^{-1}S)-\ln\det B_x+\ln\det A_x ,
\]
at $x=d$ and $x=u(t)$ respectively. Differentiating in $x$ gives
$-\partial_x L_x=K_x$ by
$B_x^{-1}=A_x^{-1}-A_x^{-1}SA_x^{-1}
+A_x^{-1}SB_x^{-1}SA_x^{-1}$. The matrices $Y_t,A_x$ commute,
so the trace in Eq.~\eqref{ge:response} pairs positive matrices.

\paragraph{Controlling the reversed interval.}
Use the scale
\[
 K_0=\frac{\Tr[S(V+I_{2n})^{-1}S]}{(w+1)^2}.
\]
It vanishes only for $V=wI_{2n}$. For $0\le t\le1/2$,
$u(t)\to1/d>d$ uniformly. For small noise the $x$ interval has
length bounded below, $Y_t\succeq I_{2n}/2$,
$A_x\preceq C(w+1)I_{2n}$ and $B_x\preceq C(V+I_{2n})$.
Thus this part of the integral contributes at least $cK_0$, with
$c>0$ independent of $n,E,V$. Here and below constants may depend
on $\eta,e_0$.

The only negative contribution occurs when $u(t)<d$.
For $u(t)\le x\le d<1$, $B_x\succeq xB_1$ by physicality
$V-tH\succeq0$, and $A_x\succeq(w-1)I_{2n}\succeq c(w+1)I_{2n}$.
Consequently
\begin{equation}
 K_x(t)\le\frac{C}{x(w+1)^2}\Tr(Y_t S B_1^{-1}S)
 \le\frac{C'}{x}K_0 .
 \label{ge:cut}
\end{equation}
For the second inequality split the spectrum of
$B_1=V+vI_{2n}-2tH$ at $\delta=\min(e_0,1)$.
On eigenvalues $\lambda\ge\delta$,
$\lambda^{-1}\le(1+2/\delta)/(\lambda+2)$.
Hence this part of $B_1^{-1}$ is at most
$(1+2/\delta)(V+I_{2n})^{-1}$ since $B_1+2I_{2n}\succeq V+I_{2n}$.
Also $\|Y_t\|\le4$ for $\nu\le1$.

For each unit eigenvector $a$ with $\lambda<\delta$,
$a^\dagger Y_t a\le\lambda$ since $B_1\succeq Y_t$.
The identity $Sa=[(\lambda-w+v)I_{2n}-2Y_t]a$ gives
\[
 \frac{\|Y_t^{1/2}Sa\|^2}{\lambda}
 \le C(w+1)^2 .
\]
On the other hand $a^\dagger V a\le\lambda-v+2\le1+\delta$.
By Cauchy--Schwarz,
\[
 a^\dagger S(V+I_{2n})^{-1}Sa
 \ge\frac{|a^\dagger S a|^2}{a^\dagger(V+I_{2n})a}
 \ge E^2/3\ge c(w+1)^2 .
\]
Summing over an orthonormal basis for the small eigenvalues proves
Eq.~\eqref{ge:cut}. This controls the endpoint without imposing a
uniform lower bound on the input symplectic eigenvalues above one.

The inequality $u(t)<d$ forces $1-t\le C\nu$, and
$d/u(t)\le1+C\nu/(1-t)$. The magnitude of the negative part of
Eq.~\eqref{ge:response} is therefore bounded by
\[
 CK_0\int_0^{C\nu}\ln(1+C\nu/s)\,ds=O_{\eta,e_0}(\nu)K_0 .
\]
For sufficiently small noise the positive contribution dominates
whenever $K_0>0$. Equation~\eqref{ct:identity} now proves
Eq.~\eqref{ge:tangent}, with strict inequality for any other
centered Gaussian state. In particular $I$ is strictly concave
on $[e_0,\infty)$.

\subsection{The transition to time sharing}
For a centered Gaussian input let $M$ and $e_i$ be as in
Appendix~\ref{app:contrast}. At fixed $d<1$ the proof of
Eq.~\eqref{ct:gauss} applies for all sufficiently small $\nu$:
$b_u\ge1$ follows from $d(1+2\nu)\le1$, and the bound on the
integrated coefficient of $\Tr M$ there gives, for $\nu\le1$,
\begin{equation}
 J(\hat\rho)\le\sum_i I(e_i)+C_\eta\Tr M,\qquad
 C_\eta=1+\frac{4p^2}{dk},\qquad \sum_i e_i+\Tr M=T .
 \label{ge:cost}
\end{equation}
The constant is independent of $e_0$. We choose $e_0$ small enough
that $I'(e_0)>C_\eta$ for all sufficiently small $\nu$.
Indeed the pure-loss slope $\eta\beta_{\eta e_0}-p\beta_{pe_0}$
diverges as $k\ln(1/e_0)+O_\eta(1)$, and $I'(e_0)$ converges to it.

\paragraph{One change of curvature.}
At $e,\nu\to0^+$, the occupations of
Eq.~\eqref{ct:occupations} satisfy
$c=pe[1+O_\eta(\nu)]$, $c'=p+O_\eta(\nu)$, $f\asymp_\eta\nu$,
$f'=O_\eta(\nu)$ and $c''=f''=O_\eta(\nu)$.
Differentiating $I(e)=g_{\rm n}(\eta e+p\nu)-g_{\rm n}(c)-g_{\rm n}(f)$
therefore gives
\begin{equation}
 eI''(e)=p-\frac{\eta^2e}{\eta e+p\nu}+O_\eta(e+\nu).
 \label{ge:curv}
\end{equation}
In particular the terms involving $c''$ and $f''$ are bounded by
$C e\nu(1+|\ln e|+|\ln\nu|)=O_\eta(e+\nu)$.
For $e=y\nu$ on compact positive $y$ intervals, the error tends to
zero also after one $y$ derivative. This follows from the analytic
square root in Eq.~\eqref{ct:occupations}, since $c/\nu$ and
$f/\nu$ extend smoothly to strictly positive limits there.
The leading term $p-\eta^2y/(\eta y+p)$ decreases from $p$ to $-k$
and has one simple zero at $y=p^2/(\eta k)$.
Decreasing $e_0$ if needed, Eq.~\eqref{ge:curv} fixes the signs
outside a compact neighborhood of this zero for $0<e\le e_0$.
Uniform convergence of the derivative on that neighborhood gives
exactly one sign change. Together with Eq.~\eqref{ge:tangent},
$I$ is strictly convex up to one inflection point and strictly
concave thereafter.

\paragraph{The active energy.}
The function $eI'(e)-I(e)$ is positive up to the inflection point
because $I(0)=0$, then strictly decreases. Put $R=\ln(1/\nu)$.
Using $g_{\rm n}(z)=z(1-\ln z)+O(z^2)$ in the occupation formulas,
uniformly on compact positive $y$ intervals we obtain
\begin{align*}
 I(y\nu)&=\nu[kyR+h(y)]+O_\eta(\nu^2R),\\
 h(y)&=ky-(\eta y+p)\ln(\eta y+p)+py\ln(py)+p\ln p .
\end{align*}
The expansion holds also after one $y$ derivative. Thus
\[
 \frac{(y\nu)I'(y\nu)-I(y\nu)}{\nu}
 =p\ln(1+\eta y/p)-ky+O_\eta(\nu R).
\]
The leading function is strictly concave with positive derivative
at zero and one simple positive root $x_*$. Testing on either side
of the root and using the nonzero slope there gives the unique
maximizer $e_\nu=x_*\nu+O_\eta(\nu^2R)$ of $I(e)/e$.
Its tangent line passes through the origin.

The concave majorant obtained by following this line to $e_\nu$
and then $I$ is nondecreasing. For $E\le e_0$, a supporting line
$a+be$ to this majorant at $E$ has $b\ge I'(e_0)>C_\eta$.
Equation~\eqref{ge:cost} bounds the coherent information of a
Gaussian block of energy at most $nE$ by
$n(a+bE)-(b-C_\eta)\Tr M$. Displacements can only consume more
of the available energy. For $E\ge e_0$ use Eq.~\eqref{ge:tangent}
directly. The bounds are attained by the thermal product at
$E\ge e_\nu$. At smaller budgets use independent thermal modes of
energy $e_\nu$ on a fraction tending to $E/e_\nu$ from below
and vacuum elsewhere. This gives the claimed regularized Gaussian
rate in bits after division by $\ln2$.
\endgroup
\section{Capacity across signal energies}\label{app:weak-energy}
We prove Corollary~\ref{cor:weak-energy}. Fix $1/2<\eta<1$ and write
$p=1-\eta$, $k=2\eta-1$, $R=\log_2(1/\nu)$ and $C_E\in\{Q_E,P_E\}$.
Theorem~\ref{thm:mainlownoise} controls the error on the scale of the
bath occupation. For signals weaker than the bath we need an error
on the scale of the signal itself. We obtain it from the slope of
the amplifier bound at vacuum.

\subsection{An upper bound per photon at positive noise}
Assume $\nu>0$ and $\tau=\eta-p\nu>1/2$. Take $d=d_0$ in
Eq.~\eqref{eq:mainexplicitamp} and use $D,T,H,\kappa,\ell$ from
Eq.~\eqref{eq:explicit-amp-invariants}. By
Eq.~\eqref{eq:explicit-amp-finite-bound}, $C_E\le F_{\rm A}(E)$.
This last function is concave in the budget since it is the capacity
of a fixed degradable extension by Proposition~\ref{prop:mainunifiedconverse}
and one can time share between budgets. Also $F_{\rm A}(0)=0$.

At $E=0$, both pairs of symplectic eigenvalues in
Eq.~\eqref{eq:explicit-amp-finite-spectra} are $(H,1)$, where
$m=(H-1)/2=p\nu+d_0\eta/\tau>0$. The corresponding occupations
are $(m,0)$. Differentiating the sum and product of $r_\pm$ and
the difference and product of $c_\pm$ at zero gives
\begin{equation}
 \frac{r_-'(0)}2=\frac{D-\kappa}{H-1}
 =\frac{H+1-2\kappa}{2H}
 =\frac{T+1-\kappa}{H+1}=\frac{c_-'(0)}2=:\gamma .
 \label{eq:weak-matched}
\end{equation}
The middle equalities use $D+T=H$ and
$H(D-T)=2\kappa-1$ from Eq.~\eqref{eq:explicit-amp-balance}.
Thus the two occupations starting at zero are both
$\gamma E+O_{\eta,\nu}(E^2)$ with $\gamma>0$. Their entropy
difference is $O_{\eta,\nu}(E^2\log_2(1/E))$. The occupations
starting at $m$ have slopes $\kappa-\gamma$ and $\gamma-\ell$,
respectively. Since $\kappa+\ell=1$, the tangent at vacuum gives
\begin{equation}
 \frac{C_E}{E}\le F_{\rm A}'(0+)
 =\frac{2\kappa-1}{H}\log_2\frac{H+1}{H-1}
 \qquad (0<E<\infty).
 \label{eq:weak-tangent}
\end{equation}
This inequality holds before taking any limit in the noise. Now
$d_0=p^2\nu/k+O_\eta(\nu^2)$,
$\kappa=\eta+O_\eta(\nu^2)$ and
$m=p\eta\nu/k+O_\eta(\nu^2)$ by the explicit parameter formulas.
The right side of Eq.~\eqref{eq:weak-tangent} is consequently
$kR+k\log_2[k/(p\eta)]+O_\eta(\nu R)$.

\subsection{Thermal allocation for weak signals}
At signal energy $E$, let $c,f$ denote the environmental occupations
from Eq.~\eqref{ct:occupations}. They satisfy
\begin{equation}
 c=pE+f-p\nu,\qquad c(1+f)=pE(1+\nu),\qquad f(1+c)=p\nu(1+E).
 \label{eq:weak-occ}
\end{equation}
In particular $p\nu\le f\le\nu$, since $f$ increases from $p\nu$
to $\nu$ as $E$ runs from zero to infinity. At $E=x\nu$ for fixed
$x>0$ we have $f=p\nu+O_{\eta,x}(\nu^2)$ and
$c=px\nu+O_{\eta,x}(\nu^2)$. Using
$g(u)=u\log_2(\mathrm e/u)+O(u^2)$ yields
\begin{align}
 I_{\rm th}(x\nu)&=kx\nu R+\nu s_\eta(x)+O_{\eta,x}(\nu^2 R),\nonumber\\
 s_\eta(x)&=kx\log_2\mathrm e-(\eta x+p)\log_2(\eta x+p)
              +px\log_2(px)+p\log_2 p .
 \label{eq:weak-active}
\end{align}
For $E\le x\nu$, use this thermal signal on a fraction $E/(x\nu)$ of
the modes and vacuum elsewhere, taking rational fractions from below.
In particular $x=1$ and Eq.~\eqref{eq:weak-tangent} give
$C_E/E=kR+O_\eta(1)$ uniformly on $0<E\le\nu$.

For a sharper lower bound take $x=x_*$ from Proposition~\ref{prop:envelope}.
It maximizes $s_\eta(x)/x$ since
$xs_\eta'(x)-s_\eta(x)=p\log_2(1+\eta x/p)-kx\log_2\mathrm e$
changes sign from positive to negative there. We obtain
\begin{equation}
 \frac{s_\eta(x_*)}{x_*}-O_\eta(\nu R)
 \le \frac{C_E}{E}-kR
 \le k\log_2\frac{k}{p\eta}+O_\eta(\nu R),
 \qquad 0<E\le x_*\nu .
 \label{eq:weak-constants}
\end{equation}
These bounds leave the constant term for unrestricted coding open.

\paragraph{Sharpness of the uniform gap.}
For $0<y<x_*$ set $E=y\nu$. Subtracting the thermal rate at this
budget from the allocation at $x_*\nu$ in Eq.~\eqref{eq:weak-active} gives
\begin{equation}
 \liminf_{\nu\to0^+}\frac{Q_{y\nu}-I_{\rm th}(y\nu)}{\nu}
 \ge y\left[\frac{s_\eta(x_*)}{x_*}-\frac{s_\eta(y)}{y}\right]>0 .
 \label{eq:methods-sharp}
\end{equation}
The sign follows from the strict increase of $s_\eta(x)/x$ up to $x_*$.
Together with Theorem~\ref{thm:mainlownoise} this proves
Eq.~\eqref{eq:sharp-main}. The thermal rate is positive here for small
noise because the term $ky\nu R$ dominates.

\subsection{Combining the two energy ranges}
For $E\le\nu$, $Q_0(E)=kE\log_2(1/E)+O_\eta(E)$, so the loss
$Q_0(E)-C_E$ is $kE\log_2(\nu/E)+O_\eta(E)$. Replacing
$\log_2(\nu/E)$ by $\log_2(1+\nu/E)$ changes it by at most $kE$.
The term $\alpha_{\eta,E}\nu\log_2(1+E/[\nu(1+E)])$ is $O(E)$
throughout this range.

For $E\ge\nu$, Theorem~\ref{thm:mainlownoise} gives
$C_E=I_{\rm th}(E)+O_\eta(\nu)$. Set $a=\alpha_{\eta,E}$.
By Eq.~\eqref{eq:weak-occ}, replacing $1+c$ by $1+pE$ in the
denominator of $f$ gives
$f=a\nu+O_\eta(\nu^2/(1+E))$, since $0\le c-pE\le\nu$.
Thus $g(f)=a\nu R+O_\eta(\nu)$ uniformly. Taylor expansion of
$g(c)$ and $g(\eta E+p\nu)$ at $pE$ and $\eta E$ gives
\begin{align*}
 Q_0(E)-C_E
 &=a\nu R+\nu\big[(a-p)g'(pE)-p g'(\eta E)\big]+O_\eta(\nu)\\
 &=a\nu\big[R-\log_2(1+1/E)\big]+O_\eta(\nu).
\end{align*}
Indeed $|g''(u)|=(\log_2\mathrm e)/[u(1+u)]$ bounds the quadratic
remainders by $O_\eta(\nu^2/[E(1+E)])$, and $\nu^2g'(pE)=O_\eta(\nu)$.
Both first derivatives differ from $\log_2(1+1/E)$ by bounded amounts.
Also $(a-p)\log_2(1+1/E)$ is bounded because
$a-p=p\eta E/(1+pE)$. Finally the bracket differs from
$\log_2(1+E/[\nu(1+E)])$ by $\log_2(1+\nu+\nu/E)\le\log_2(2+\nu)$,
and $E\log_2(1+\nu/E)\le\nu\log_2\mathrm e$.
This proves the claimed uniform $O_\eta(\min\{E,\nu\})$ error.

\begingroup
\small
\begin{thebibliography}{99}
\raggedright
\setlength{\rightskip}{11pt plus 1fil}
\interlinepenalty=10000
\setlength{\itemsep}{4pt}
\setlength{\parsep}{0pt}
\bibitem{Lloyd} S.~Lloyd, \emph{Capacity of the noisy quantum channel}, Phys. Rev. A \textbf{55}, 1613 (1997), \href{https://doi.org/10.1103/PhysRevA.55.1613}{doi:10.1103/PhysRevA.55.1613}, \href{https://arxiv.org/abs/quant-ph/9604015}{arXiv:quant-ph/9604015}.
\bibitem{Shor} P.~W.~Shor, \emph{The quantum channel capacity and coherent information}, lecture notes, MSRI Workshop on Quantum Computation (2002), \href{https://www.slmath.org/workshops/203/schedules/1181}{lecture record}.
\bibitem{Devetak} I.~Devetak, \emph{The private classical capacity and quantum capacity of a quantum channel}, IEEE Trans. Inf. Theory \textbf{51}, 44--55 (2005), \href{https://doi.org/10.1109/TIT.2004.839515}{doi:10.1109/TIT.2004.839515}, \href{https://arxiv.org/abs/quant-ph/0304127}{arXiv:quant-ph/0304127}.
\bibitem{WQ} M.~M.~Wilde and H.~Qi, \emph{Energy-constrained private and quantum capacities of quantum channels}, IEEE Trans. Inf. Theory \textbf{64}, 7802--7827 (2018), \href{https://arxiv.org/abs/1609.01997}{arXiv:1609.01997}.
\bibitem{WPG} M.~M.~Wolf, D.~P\'erez-Garc\'ia and G.~Giedke, \emph{Quantum capacities of bosonic channels}, Phys. Rev. Lett. \textbf{98}, 130501 (2007), \href{https://arxiv.org/abs/quant-ph/0606132}{arXiv:quant-ph/0606132}.
\bibitem{SWAT} K.~Sharma, M.~M.~Wilde, S.~Adhikari and M.~Takeoka, \emph{Bounding the energy-constrained quantum and private capacities of phase-insensitive bosonic Gaussian channels}, New J. Phys. \textbf{20}, 063025 (2018), \href{https://arxiv.org/abs/1708.07257}{arXiv:1708.07257}.
\bibitem{RMG} M.~Rosati, A.~Mari and V.~Giovannetti, \emph{Narrow bounds for the quantum capacity of thermal attenuators}, Nat. Commun. \textbf{9}, 4339 (2018), \href{https://doi.org/10.1038/s41467-018-06848-0}{doi:10.1038/s41467-018-06848-0}, \href{https://arxiv.org/abs/1801.04731}{arXiv:1801.04731}.
\bibitem{NAJ} K.~Noh, V.~V.~Albert and L.~Jiang, \emph{Improved quantum capacity bounds of Gaussian loss channels and achievable rates with Gottesman--Kitaev--Preskill codes}, IEEE Trans. Inf. Theory \textbf{65}, 2563--2582 (2019), \href{https://arxiv.org/abs/1801.07271}{arXiv:1801.07271}.
\bibitem{Mele} F.~A.~Mele, G.~Catalano, M.~Fanizza, V.~Giovannetti and L.~Lami, \emph{Bosonic Quantum Communication beyond the Thermal Threshold}, \href{https://arxiv.org/abs/2607.27449v2}{arXiv:2607.27449v2} (2026), including Supplementary Data.
\bibitem{MeleVthree} F.~A.~Mele, G.~Catalano, M.~Fanizza, V.~Giovannetti and L.~Lami, \emph{Bosonic quantum communication beyond the thermal threshold}, \href{https://arxiv.org/abs/2607.27449v3}{arXiv:2607.27449v3} (2026), revised December 14.
\bibitem{Pirandola26} S.~Pirandola, \emph{Exact quantum capacities of low-noise bosonic Gaussian channels}, \href{https://arxiv.org/abs/2612.25094v1}{arXiv:2612.25094v1} (2026).
\bibitem{NPJ} K.~Noh, S.~Pirandola and L.~Jiang, \emph{Enhanced energy-constrained quantum communication over bosonic Gaussian channels}, Nat. Commun. \textbf{11}, 457 (2020), \href{https://arxiv.org/abs/1811.06988}{arXiv:1811.06988}.
\bibitem{Ahmed} R.~G.~Ahmed, S.~Bhalerao, S.~Lee, F.~Leditzky, D.~Leung, L.~Schaeffer and G.~Smith, \emph{A depolarizing choir sings in Gaussian harmony}, \href{https://arxiv.org/abs/2609.39747v3}{arXiv:2609.39747v3} (2026).
\bibitem{HW} A.~S.~Holevo and R.~F.~Werner, \emph{Evaluating capacities of Bosonic Gaussian channels}, Phys. Rev. A \textbf{63}, 032312 (2001), \href{https://arxiv.org/abs/quant-ph/9912067}{arXiv:quant-ph/9912067}, especially Sections IV.3 and V.1.
\bibitem{FKG} M.~Fanizza, F.~Kianvash and V.~Giovannetti, \emph{Estimating quantum and private capacities of Gaussian channels via degradable extensions}, Phys. Rev. Lett. \textbf{127}, 210501 (2021), \href{https://arxiv.org/abs/2103.09569}{arXiv:2103.09569}.
\bibitem{PLOB} S.~Pirandola, R.~Laurenza, C.~Ottaviani and L.~Banchi, \emph{Fundamental limits of repeaterless quantum communications}, Nat. Commun. \textbf{8}, 15043 (2017), \href{https://doi.org/10.1038/ncomms15043}{doi:10.1038/ncomms15043}.
\bibitem{Bhalerao26} S.~Bhalerao, L.~Lami, F.~Leditzky, D.~Leung, F.~A.~Mele, G.~Smith and M.~Tomamichel, \emph{Single-letter quantum capacity of low-noise channels}, \href{https://arxiv.org/abs/2612.22841}{arXiv:2612.22841} (2026).
\bibitem{LKAW} L.~Lami, S.~Khatri, G.~Adesso and M.~M.~Wilde, \emph{Extendibility of bosonic Gaussian states}, Phys. Rev. Lett. \textbf{123}, 050501 (2019), \href{https://arxiv.org/abs/1904.02692}{arXiv:1904.02692}.
\bibitem{FreyWiretap} M.~Frey, I.~Bjelakovi\'c, J.~N\"otzel and S.~Sta\'nczak, \emph{Semantic security with infinite-dimensional quantum eavesdropping channel}, IEEE Trans. Inf. Theory \textbf{71}, 2662--2697 (2025), \href{https://arxiv.org/abs/2205.07663}{arXiv:2205.07663}.
\bibitem{WWW2024} K.~Wang, X.~Wang and M.~M.~Wilde, \emph{Quantifying the unextendibility of entanglement}, New J. Phys. \textbf{26}, 033013 (2024), \href{https://arxiv.org/abs/1911.07433v3}{arXiv:1911.07433v3}.
\bibitem{FR} O.~Fawzi and R.~Renner, \emph{Quantum conditional mutual information and approximate Markov chains}, Commun. Math. Phys. \textbf{340}, 575--611 (2015), \href{https://arxiv.org/abs/1410.0664}{arXiv:1410.0664}.
\bibitem{ShirokovRecovery} M.~E.~Shirokov, \emph{Measures of quantum correlations in infinite-dimensional systems}, Sbornik: Mathematics \textbf{207}, 724--768 (2016), \href{https://arxiv.org/abs/1506.06377}{arXiv:1506.06377}, Proposition~13.
\bibitem{LiWinterExtendibility} K.~Li and A.~Winter, \emph{Squashed entanglement, $k$-extendibility, quantum Markov chains, and recovery maps}, Found. Phys. \textbf{48}, 910--924 (2018), \href{https://doi.org/10.1007/s10701-018-0143-6}{doi:10.1007/s10701-018-0143-6}, \href{https://arxiv.org/abs/1410.4184v4}{arXiv:1410.4184v4}.
\bibitem{Lin2026} M.~Lin, \emph{Tighter bounds on the quantum capacity of the additive Gaussian noise channel}, \href{https://arxiv.org/abs/2612.04887v1}{arXiv:2612.04887v1} (2026), Supplementary Section~S5.
\bibitem{Nelson} E.~Nelson, \emph{The free Markoff field}, J. Funct. Anal. \textbf{12}, 211--227 (1973), \href{https://doi.org/10.1016/0022-1236(73)90025-6}{doi:10.1016/0022-1236(73)90025-6}.
\end{thebibliography}
\endgroup
\end{document}